\documentclass[11pt,a4paper]{article}
\usepackage[margin=25mm,top=24mm,bottom=25mm,headheight=15pt]{geometry}
\usepackage[T1]{fontenc}
\usepackage{lmodern}
\usepackage{amsmath,amssymb,amsthm,mathtools,booktabs,tabularx}
\usepackage{microtype}
\usepackage{xcolor}
\definecolor{navy}{HTML}{243643}
\definecolor{teal}{HTML}{176C72}
\definecolor{ochre}{HTML}{A1460C}
\usepackage{tikz}
\usetikzlibrary{arrows.meta}
\usepackage{fancyhdr}
\usepackage{cite}
\usepackage[unicode,bookmarksnumbered,bookmarksdepth=3,colorlinks,linkcolor=navy,citecolor=navy,urlcolor=teal]{hyperref}
\hypersetup{
  pdftitle={A Proof of the Asymmetric Half-Order Noise Stability Conjecture on the Boolean Cube},
  pdfauthor={Vu Khac Ky},
  pdfsubject={Information theory and analysis of Boolean functions},
  pdfkeywords={Boolean functions, binary symmetric channel, noise stability, Renyi divergence, Tsallis mutual information}
}
\newtheorem{theorem}{Theorem}[section]
\newtheorem{lemma}[theorem]{Lemma}
\newtheorem{proposition}[theorem]{Proposition}
\newtheorem{corollary}[theorem]{Corollary}
\theoremstyle{definition}

\numberwithin{equation}{section}
\allowdisplaybreaks[1]
\title{A Proof of the Asymmetric Half-Order\\Noise Stability Conjecture on the Boolean Cube}
\author{Vu Khac Ky\\[3pt]\small FPT University, Hanoi, Vietnam\\[2pt]
  \small\href{mailto:kyvk2@fe.edu.vn}{\texttt{kyvk2@fe.edu.vn}}}
\date{14 December 2026}

\begin{document}
\maketitle

\begin{abstract}
Let a uniform binary word pass through a binary symmetric channel.
Given the output, consider the posterior probability that a Boolean
function of the input takes the value one. Among balanced functions,
we prove that a dictator function minimizes the expected square root
of this posterior. This proves Yu's asymmetric half-order noise
stability conjecture. Equivalently, a dictator maximizes the
order-one-half R\'enyi divergence of each conditional output law
from the unconditional law. For functions of arbitrary mean, we prove
the conjecture of Javanmard, Mirrokni and Woodruff on the expected
decrease in binary Tsallis entropy of order one half. At each
correlation, the Tsallis bound implies the Hellinger inequality
for arbitrary means. This gives another proof of the Hellinger
conjecture and a lower bound on the deficit in terms of the mean
and the variance of the posterior Tsallis entropy. The
Courtade--Kumar inequality follows for every Boolean function.
In each of these inequalities, equality holds precisely for signed
coordinates at crossover probabilities strictly between zero and
one half. The proofs use induction on coordinate restrictions, estimates of entropy production and
finite inequalities certified by integer arithmetic.
\end{abstract}


\section{Introduction}\label{intro}

\subsection{Asymmetric half-order noise stability}\label{intro:balanced}
How much does a noisy observation of a uniform binary word reveal
about a single bit computed from it? We first assume that this bit
is balanced and study the posterior probability of one specified label.
We then allow its prior probability to vary and study the reduction
in binary Tsallis entropy. Both comparisons hold in every finite
dimension. A dictator function is an indicator of one of the two
values of a single input coordinate.

\begin{theorem}[Asymmetric \(1/2\)-noise stability]\label{main}
Let \(n\ge1\) and let \(X\) be uniform on \(\{-1,1\}^n\).
For \(p\in[0,1/2]\), obtain \(Y\) by flipping each coordinate of \(X\)
independently with probability \(p\). Then every
\(f:\{-1,1\}^n\to\{0,1\}\) with \(\Pr\{f(X)=1\}=1/2\) satisfies
\begin{equation}\label{main:ineq}
 \mathbb E\!\left[\sqrt{\Pr\{f(X)=1\mid Y\}}\right]
 \ \ge\ \frac{\sqrt p+\sqrt{1-p}}{2}.
\end{equation}
If \(0<p<1/2\), equality holds if and only if
\(f(x)=(1+x_i)/2\) or \(f(x)=(1-x_i)/2\) for some
\(i\in\{1,\ldots,n\}\). At \(p=0\) and \(p=1/2\), every balanced
Boolean function attains equality.
\end{theorem}

This is the asymmetric inequality in Yu's Conjecture~5.15~\cite{yulocal},
with the equality cases specified.
Write \(\Omega_n=\{-1,1\}^n\), \(q=1-p\), \(\rho=1-2p\), and
\(D_p=(\sqrt p+\sqrt q)/2\). Define the noise operator by
\((T_\rho f)(x)=\mathbb E[f(Y)\mid X=x]\).
The pair \((X,Y)\) is exchangeable, so
\[
 Z:=\Pr\{f(X)=1\mid Y\}=(T_\rho f)(Y).
\]
Thus \eqref{main:ineq} also reads \(\mathbb E\sqrt{T_\rho f}\ge D_p\),
where the expectation on the left is uniform on the cube. For a dictator the posterior has law
\((\delta_p+\delta_q)/2\), including when \(p=q\).

\paragraph{Information in each label.}\label{information}
Set \(B=f(X)\), \(P_b=\mathcal L(Y\mid B=b)\) for \(b\in\{0,1\}\),
and \(Q=\mathcal L(Y)\). We use these conditional laws only for \(0<\Pr(B=1)<1\).
At balance, \(Q=(P_0+P_1)/2\).
Bayes' rule gives \(P_1(y)/Q(y)=2(T_\rho f)(y)\) and
\(P_0(y)/Q(y)=2(1-(T_\rho f)(y))\). Thus the Hellinger affinity
\(\operatorname{Aff}(P,Q)=\sum_y\sqrt{P(y)Q(y)}\) satisfies
\[
 \operatorname{Aff}(P_1,Q)=\sqrt2\,\mathbb E\sqrt Z,\qquad
 \operatorname{Aff}(P_0,Q)=\sqrt2\,\mathbb E\sqrt{1-Z}.
\]
Applying Theorem~\ref{main} to \(f\) and \(1-f\) gives the sharp
conditional R\'enyi divergence bound
\begin{equation}\label{eq:renyi}
 D_{1/2}(P_b\Vert Q)
 \ \le\ -\log\!\left(\frac{1+\sqrt{1-\rho^2}}{2}\right),
 \qquad b\in\{0,1\}.
\end{equation}
Here \(D_{1/2}(P\Vert Q)=-2\log\operatorname{Aff}(P,Q)\)
is the order-\(1/2\) R\'enyi divergence~\cite{Renyi1961,VanErvenHarremoes2014},
and logarithms are natural. Corollary~\ref{power} extends this comparison
through order two. At order one it gives the balanced Courtade--Kumar
inequality.

\subsection{Tsallis mutual information for arbitrary means}\label{contributions}
When \(\mu=\Pr\{B=1\}\) varies, either square-root moment can be
arbitrarily small. To compare functions with different priors, we
measure the reduction in uncertainty about \(B\) upon observing \(Y\).
Following the notation and normalization of
Javanmard, Mirrokni and Woodruff~\cite[Section~3.4]{jmw}, write
\[
 \mathcal S(t)=\sqrt t+\sqrt{1-t}, \qquad
 b(t)=2\bigl(\mathcal S(t)-1\bigr).
\]
Thus \(b(t)=H_{1/2}^{\mathrm{Tsallis}}(t)\) is the binary Tsallis
entropy of order \(1/2\)~\cite{Tsallis1988}.
We use the ordinary expectation of the posterior entropy. The connection
with the two affinities above follows from Bayes' rule. For \(0<\mu<1\)
we have \(Q=\mu P_1+(1-\mu)P_0\) and
\[
 \frac{b(\mu)-\mathbb E b(Z)}{2}
 =\sqrt\mu\,\bigl(1-\operatorname{Aff}(P_1,Q)\bigr)
  +\sqrt{1-\mu}\,\bigl(1-\operatorname{Aff}(P_0,Q)\bigr).
\]
The entropy difference is well defined also for constant functions.

\begin{theorem}[Order-\(1/2\) Tsallis mutual information]\label{ts:theorem}
Let \(n\ge1\), let \(X\) be uniform on \(\Omega_n\), and obtain \(Y\)
by flipping each bit independently with probability \(p\in[0,1/2]\).
For every \(f:\Omega_n\to\{0,1\}\), put \(\mu=\mathbb E f\) and
\(Z=\Pr\{f(X)=1\mid Y\}\). Then
\begin{equation}\label{ts:information}
 b(\mu)-\mathbb E b(Z)
 \ \le\ b(1/2)-b(p).
\end{equation}
For \(0<p<1/2\), equality holds if and only if \(f\) is a dictator.
At \(p=0\) equality holds precisely when \(\mu=1/2\).
At \(p=1/2\) every \(f\) attains equality.
\end{theorem}

Javanmard, Mirrokni and Woodruff proved \eqref{ts:information} for
\(9/10\le |\rho|\le1\) and conjectured it for \(0<|\rho|<9/10\)
\cite[Theorem~3.10 and Conjecture~3.11]{jmw}.
Theorem~\ref{ts:theorem} covers the remaining range since
\(T_{-\rho}f(y)=T_\rho f(-y)\) and \(b(1-p)=b(p)\).
The proof adapts the method of Theorem~\ref{main} to unequal prior
probabilities. Section~\ref{outline:tsallis} explains the changes,
and Appendix~\ref{ts:appendix} contains the complete argument.

Theorem~\ref{ts:theorem} gives an alternative proof of the Hellinger
conjecture of Anantharam, Bogdanov, Chakrabarti, Jayram and
Nair~\cite[Conjecture~2]{ABCN}, previously proved for arbitrary means
by OpenAI~\cite[Theorem~1.1]{OpenAIHellinger}. The implication holds
for each function at the same correlation and gives a quantitative
bound on the deficit.

\begin{corollary}[Hellinger inequality for arbitrary means]\label{cor:hellinger}
Let \(f:\Omega_n\to\{0,1\}\), \(\mu=\mathbb E f\) and
\(Z=T_\rho f(Y)\), where \(Y\) is uniform and \(-1\le\rho\le1\).
Write
\[
 h_{\mathrm H}(t)=2\sqrt{t(1-t)},\qquad
 \Delta_\rho=\sqrt2-\mathcal S\bigl((1-|\rho|)/2\bigr).
\]
Then
\begin{equation}\label{eq:hellinger}
 h_{\mathrm H}(\mu)-\mathbb E h_{\mathrm H}(Z)
 \le 1-\sqrt{1-\rho^2}.
\end{equation}
More precisely,
\begin{equation}\label{eq:hellinger-deficit}
 \begin{aligned}
 &1-\sqrt{1-\rho^2}
   -\bigl[h_{\mathrm H}(\mu)-\mathbb E h_{\mathrm H}(Z)\bigr]\\
 &\quad\ge 2\Delta_\rho\bigl(\sqrt2-\mathcal S(\mu)\bigr)
        +\operatorname{Var}\!\bigl(\mathcal S(Z)\bigr).
 \end{aligned}
\end{equation}
For \(0<|\rho|<1\), equality in either bound holds exactly for
dictators. At \(\rho=0\) every function attains equality, and at
\(|\rho|=1\) precisely the balanced functions do.
\end{corollary}

In particular, \eqref{eq:hellinger} is strict whenever
\(\mu\ne1/2\) and \(\rho\ne0\), even if one uses only the non-strict
Tsallis bound. The proof in Appendix~\ref{app:hellinger} uses
\(\mathcal S(t)^2=1+h_{\mathrm H}(t)\) and Jensen's inequality.
Thus the high-correlation Tsallis bound of~\cite[Theorem~3.10]{jmw}
already implies \eqref{eq:hellinger} for \(9/10\le|\rho|\le1\).

By Proposition~1 of Anantharam et al.~\cite{ABCN},
\eqref{eq:hellinger} in turn implies the Courtade--Kumar inequality
for arbitrary means. Section~\ref{ts:shannon} gives the direct
deduction from Theorem~\ref{ts:theorem} by relative
convexity~\cite[Lemma~3.8]{jmw}.

\subsection{Higher orders for balanced functions}\label{companion}
Returning to the balanced setting of Theorem~\ref{main}, we ask how
far the one-sided comparison extends to higher powers of the posterior.
We quote a theorem from the unpublished companion manuscript
\emph{Higher-Order Noise Stability on the Boolean Cube}~\cite{higher}.
Neither of our two proofs uses this result. Section~\ref{interpolation}
gives the orders through two directly from Theorem~\ref{main}.

\begin{theorem}[Asymmetric higher-order stability, {\cite[Theorem~1.1]{higher}}]
\label{higher:comparison}
Under the assumptions of Theorem~\ref{main}, for every real
\(1<\alpha\le9\) and \(0\le\rho\le1\),
\[
 \mathbb E Z^\alpha\le\frac{p^\alpha+q^\alpha}{2}.
\]
At order one the comparison is
\(\mathbb E[Z\log Z]\le(p\log p+q\log q)/2\), with \(0\log0=0\).
At either endpoint of the correlation interval every balanced indicator
attains equality. For \(0<\rho<1\), equality holds precisely for
dictators. At order nine the deficit also satisfies
\[
 \frac{p^9+q^9}{2}-\mathbb E Z^9
 \ \ge\ \frac{\rho^2(1-\rho)}{400}
 \min_{d}\Pr\{f(X)\ne d(X)\},
\]
where the minimum is over all dictators \(d\).
\end{theorem}

The quoted comparison addresses the asymmetric part of
Yu's conjecture on \([1,9]\)~\cite[Conjecture~1]{yuPhi},
restated in~\cite[Conjecture~1.3]{yulocal}. For an integer \(k\), give \(k\)
observers conditionally independent noisy copies of the same input
and let each apply \(f\). The probability of unanimous one is
\(\mathbb E Z^k\), by conditioning on the common input and using
reversibility. The probability of unanimous zero is
\(\mathbb E(1-Z)^k\). Summing the two bounds recovers the symmetric
agreement comparison for \(2\le k\le9\)~\cite[Corollary~3.6]{jmw}.
For nine observers and \(0<\rho<1\), the deficit estimate shows that
a balanced function whose probability of unanimous one is within
\(\varepsilon\) of the balanced maximum differs from a dictator on
at most a \(400\varepsilon/[\rho^2(1-\rho)]\) fraction of the inputs.

The companion paper~\cite[Theorem~1.2]{higher} also reports an
extension to the real order \(9.8\). Three-bit majority gives an obstruction just above this
range. The counterexample at order ten goes back to Mossel and
O'Donnell~\cite[Proposition~5.2]{MosselODonnell}.
Javanmard, Mirrokni and Woodruff~\cite[Figure~1]{jmw} give \(9.862\)
as an upper bound on the crossing order for the symmetric comparison.
Since three-bit majority is antipodal, its two labelled moments agree.
Appendix~\ref{app:majority-threshold} shows that at a fixed correlation
its moment exceeds the dictator moment for every real
\(\alpha>\alpha_{\rm maj}\), with
\(9.8613499466534<\alpha_{\rm maj}<9.8613499466535\).
This crossing is for the specified correlation. It need not be the
minimum crossing order over correlations.

\subsection{Related work}\label{related}
\setcounter{secnumdepth}{2}

\subsubsection{The most informative Boolean function}
Entropy comparisons for the binary symmetric channel include
the classical inequality of Wyner and Ziv~\cite{WynerZiv1973}.
Courtade and Kumar~\cite{ck} asked which Boolean function of a uniform
input retains the most mutual information with the output of a binary
symmetric channel. Since
\(I(f(X);Y)=h_{\mathrm b}(\mathbb E f)-\mathbb E h_{\mathrm b}(Z)\),
where \(h_{\mathrm b}\) is the binary Shannon entropy~\cite{Shannon1948},
the objective depends on the entire distribution of the posterior.
At balance it asks how small the average binary entropy of \(Z\) can be.
For \(1/3<p<1/2\), Ordentlich, Shayevitz and Weinstein~\cite{OSW}
improved the upper bound of \(\rho^2\) bits for balanced functions.
Samorodnitsky~\cite[Theorem~1.15]{SamorodnitskyHigh}
proved dictator optimality at sufficiently high noise, and
Yu~\cite[Theorem~1.5]{yulocal} established the balanced case through
\(\rho=0.914\). Pichler, Piantanida and Matz~\cite{PPM} proved
dictator optimality in the version in which the channel output is
also quantized to a single bit.

Proofs for all noise levels and arbitrary Boolean functions are
given by Chen et al.~\cite{ChenEtAl}, Ky and Tran~\cite{kt}, and
Mahdavifar and Beirami~\cite{MahdavifarBeirami}.
Kramer and Saglam~\cite[Theorem~1.1]{KramerSaglam} refine the bound
by a quadratic correction for the prior. A contraction inequality
for randomized binary summaries also yields the Boolean
bound~\cite[Corollary~1.2]{OpenAISharp}.
For each fixed \(0<\rho<1\), Ky and Tran~\cite[Theorem~1.1]{KyTranStability}
bound the distance to a dictator in terms of the mutual-information
deficit, independently of the dimension. Here the one-sided bound on \(\mathbb E[Z\log Z]\)
recovers the balanced case by summing over labels.
Section~\ref{ts:shannon} derives the arbitrary-mean comparison from
the Tsallis bound by the convexity argument of
Javanmard, Mirrokni and Woodruff~\cite[Lemma~3.8]{jmw}.

\subsubsection{Posterior moments and noninteractive agreement}
The agreement problem of Mossel and O'Donnell~\cite{MosselODonnell}
leads to integer moments of \(Z\). If several observers receive
conditionally independent noisy copies of one input and use the same
decision rule, the two moments give the probabilities of unanimous
one and unanimous zero. Li and M\'edard~\cite{lm} studied real
orders and conjectured dictator optimality among balanced Boolean
functions for the one-sided power objective when \(1<\alpha<2\).
Barnes and \"Ozg\"ur~\cite[Theorems~1 and~2]{BarnesOzgur}
proved equivalences, for balanced functions, between these families
of power inequalities and their logarithmic limits. The one-sided version corresponds to the single functional
\(\mathbb E[Z\log Z]\), and the symmetric version corresponds to the
mutual-information objective at balance. Yu~\cite{yuPhi}
placed both in the general \(\Phi\)-stability framework and established
the asymmetric comparison on \([2,3]\) and the symmetric comparison
on \([2,5]\).

Below order one, Yu~\cite[Proposition~4]{yu78} proved the asymmetric
order-\(7/8\) comparison for \(0\le\rho\le543/1000\).
For the full range, Theorem~1 of that work assumes its
Proposition~2, a specialization of the kernel estimates
in~\cite[Proposition~3.5 and Table~1]{OpenAIHellinger}.
Under this hypothesis, interpolation gives the comparison for
\(7/8\le\alpha<1\), the logarithmic limit, and the upper bound for
\(1<\alpha<2\).
Theorem~\ref{main} gives the endpoint \(1/2\), and
Corollary~\ref{power} reaches the whole interval down to that endpoint.

\subsubsection{Asymmetric and symmetric half-order stability}
\label{labels}\label{rel:symmetric}
Yu~\cite[Conjectures~5.15 and~5.16]{yulocal} posed the one-sided
and the symmetric half-order inequalities. Chen, Watanabe and
Yu~\cite{cwy} prove the symmetric result using a one-sided kernel
induction and semigroup estimates up to \(\rho=1971/2000\), followed
by a geometric-mean argument. Javanmard, Mirrokni and
Woodruff~\cite{jmw} prove the symmetric inequalities at orders
\(1/2\) and \(9\) and interpolate between them. Their coordinate
restriction argument and auxiliary kernel also enter our
intermediate-correlation proof.

Even at balance, Theorem~\ref{ts:theorem} bounds the sum of the two
square-root moments, whereas Theorem~\ref{main} controls each label.
To compare the two statements, write
\[
 S_\rho=\mathbb E(\sqrt Z+\sqrt{1-Z}),\qquad
 A_\rho=\mathbb E(\sqrt Z-\sqrt{1-Z}).
\]
At balance the symmetric result gives \(S_\rho\ge2D_p\). Theorem~\ref{main}
applied to the two labels is equivalent to
\begin{equation}\label{orientation}
 S_\rho-2D_p\ge |A_\rho|.
\end{equation}
For a signed coordinate permutation \(\sigma\) with
\(f(\sigma x)=1-f(x)\), channel invariance gives \(A_\rho=0\).
Balance alone allows unequal posterior moments.
The four-bit example in Appendix~\ref{sup:examples} has
\(A_\rho>0\) at every interior correlation.

\subsubsection{The role of the prior in the Tsallis comparison}
\label{ts:literature}
In the same notation, Theorem~\ref{ts:theorem} reads
\begin{equation}\label{ts:prior}
 S_\rho-2D_p\ \ge\ -\bigl(\sqrt2-\mathcal S(\mu)\bigr).
\end{equation}
The correction \(\sqrt2-\mathcal S(\mu)\) is half the loss in prior
Tsallis entropy relative to a fair bit. At \(\mu=1/2\),
\eqref{ts:prior} reduces to the symmetric bound \(S_\rho\ge2D_p\).
Away from balance, the cost of the prior determines how far
\(S_\rho\) can fall below \(2D_p\). We use the two-point estimate
of Javanmard, Mirrokni and Woodruff~\cite[Lemma~4.15(2)]{jmw}
to control this loss throughout the coordinate induction.

\subsubsection{Hellinger affinity and the boundary at low noise}\label{rel:hell}
For \(0<\mu<1\), Bayes' rule gives
\[
 \mathbb E h_{\mathrm H}(Z)
 =h_{\mathrm H}(\mu)\operatorname{Aff}(P_0,P_1).
\]
Thus the left side of \eqref{eq:hellinger} is the weighted loss
\(h_{\mathrm H}(\mu)(1-\operatorname{Aff}(P_0,P_1))\).
For constant functions this loss is zero by the entropy formula,
even though one conditional law is undefined.
At balance, Corollary~\ref{cor:hellinger} gives
\[
 \operatorname{Aff}(P_0,P_1)
 \ge 2\sqrt{pq}+\operatorname{Var}\!\bigl(\mathcal S(Z)\bigr).
\]
Here the two conditional laws are compared with each other.
In \eqref{eq:renyi} each is compared with their mixture \(Q\).

Durcik, Fraccaroli and Roos~\cite[Theorem~1.1]{DFR} prove a version
with a one-bit statistic of the channel output.

Ky~\cite[Theorem~1.1]{KyHellinger} proved the Hellinger conjecture
for antipodal Boolean functions. In our notation, if \(f(-x)=1-f(x)\)
for every \(x\), then
\[
 \operatorname{Aff}(P_0,P_1)\ge\sqrt{1-\rho^2}
 \quad(0\le\rho\le1).
\]
The proof uses the Gram matrix of the square
roots of the channel densities. It also yields a sharp bound
for products of independent binary-input channels, which may
differ across coordinates~\cite[Theorem~1.2]{KyHellinger}.
For the binary symmetric channel considered here,
Corollary~\ref{cor:hellinger} requires neither antipodality nor
balance.

Bobkov~\cite[Lemma~1]{Bobkov} derives a cube isoperimetric
inequality by iterating a two-point estimate. Chen and Nair~\cite{ChenNair} connect
small-noise \(\Phi\)-entropies to edge-boundary expressions.
For the square-root moment, the coefficient of \(\sqrt p\)
at fixed dimension is the boundary functional in \eqref{eq:boundary}.
The critical isoperimetric inequality of Durcik, Ivanisvili, Roos
and Xie~\cite{DIRX} gives its sharp lower bound. Section~\ref{nearstart}
uses estimates uniform in the dimension at positive \(p\) to
connect this limiting regime to the intermediate-correlation proof.

\setcounter{secnumdepth}{3}

\section{Proof outline}\label{outline}

\subsection{The one-sided bound at balance}\label{outline:balanced}
For a balanced indicator \(f\), put \(J_p(f)=\mathbb E\sqrt{T_\rho f}\) and \(d_f(p)=J_p(f)-D_p\).
We first prove that \(d_f(p)>0\) for every nondictator in an
intermediate range. From its noisier endpoint we continue the
inequality as more noise is added. The nearly noiseless range
has a separate induction because there the relevant gain is of
order \(\sqrt p\).

\paragraph{Start with a weakly influential coordinate.}
Fix one input bit and let \(u,v\) be the posteriors of the two
restrictions at the same observation of the other bits. Restoring
the split bit gives two parent posteriors, \(qu+pv\) and \(pu+qv\).
A balanced parent can have biased restrictions. After sorting,
the difference between their means equals the influence of the
split coordinate. Choosing the least positive influence keeps
the means close enough to use a common induction bound on both
restrictions. That bound includes a correction for their means.
A product estimate for an auxiliary cost of a posterior and its
complement supplies nonnegative terms when the one-sided
transition is averaged over the other bits.

\paragraph{Continue by ruling out a first zero.}
Fix \(f\) and increase \(p\) from \(1/20\), where the intermediate
estimate gives a positive gap. At a first zero of \(d_f\), the
derivative with respect to \(p\) would be nonpositive. At such a
zero the square root of the posterior has the same first moment
as the dictator's by equality, and the same second moment by
balance. Using these constraints in the Walsh decomposition, we
show that at a zero the half-order entropy production of \(f\)
exceeds the dictator's. Thus \(d_f\) has positive \(p\)-derivative at
every zero with \(1/20\le p<1/2\) for a nondictator. This rules out
an interior first zero. At \(p=1/2\), every balanced function has zero gap.

\paragraph{Near zero noise, split on the strongest coordinate.}
At \(p=0\), every balanced indicator has \(J_0(f)=1/2\).
For a dictator, the observations for which the posterior is
zero at \(p=0\) contribute \(\sqrt p/2\) to the increase.
We therefore divide the increase by
\(\sqrt p+\sqrt{1-p}-1\) and track the mean and the largest
influence. A large influence gives a lower bound directly
from the two restrictions. When all influences are small,
a lower bound on entropy production controls the growth of
the square-root moment as noise is added. We combine this
with bounds from one and two successive restrictions to
close the induction.

\begin{table}[!htbp]
\centering
\caption{Proof of Theorem~\ref{main} by crossover probability.
Here \(p_*=(4473/100000)^2\).}
\label{tab:proof-ranges}
\begin{tabularx}{\linewidth}{@{}p{.24\linewidth}>{\raggedright\arraybackslash}X l@{}}
\toprule
Crossover \(p\) & Estimate and its role & Proof \\
\midrule
\(\dfrac1{500}\le p\le\dfrac1{20}\) &
Induct using a coordinate of least positive influence. A bound at
biased means and a product estimate control the averaged split. &
Section~\ref{middle}, Appendix~\ref{sup:middle} \\[6pt]
\(\dfrac1{20}\le p<\dfrac12\) &
Start with the positive gap at \(p=1/20\). Comparing entropy
production at a zero gives a positive gap derivative there. &
Section~\ref{contact:section}, Appendix~\ref{sup:contact} \\[6pt]
\(0<p\le p_*\) &
Normalize by the dictator's gain scale. Combine bounds using the
largest influence with an entropy production estimate. &
Section~\ref{nearstart}, Appendix~\ref{sup:near} \\
\bottomrule
\end{tabularx}
\end{table}

The near-noiseless estimate overlaps the intermediate range since
\(p_*>1/500\). Section~\ref{assembly} joins the ranges and checks
equality at \(p=0\) and \(p=1/2\).

\subsection{The entropy drop for arbitrary means}\label{outline:tsallis}

The proof of Theorem~\ref{ts:theorem} follows the coordinate-restriction
induction and entropy-production continuation used for
Theorem~\ref{main}. We modify the induction profiles and continuation
bounds to account for the unequal probabilities of the two labels.
In both steps, the dependence on the prior mean must be retained.
A related induction and differential comparison for a different
functional appear in~\cite[Sections~3--4]{OpenAIHellinger}.

By Lemma~\ref{sort}, both proofs may start with an increasing
indicator \(f\). If \(m=2\mu-1\) is its signed mean, splitting on a
coordinate of influence \(x\) gives restrictions with signed means
\(m-x\) and \(m+x\).
For Theorem~\ref{main} we need a sharp conclusion only when the
parent has \(m=0\). For Theorem~\ref{ts:theorem} we need to recover
the prior entropy at every parent mean.

\paragraph{Retaining the prior in the induction.}
Write \(c=\mathcal S(p)-1\). In Appendix~\ref{ts:profiles} we use
an asymmetric kernel and a polynomial \(B\) chosen for each interval
of \(c\). Applying the induction to \(f\) and its dual
\(y\mapsto 1-f(-y)\) and averaging gives
\[
 \mathbb E\mathcal S(Z)\ \ge\
 1+c\,\frac{B(m)+B(-m)}{2}.
\]
The identity \(B(0)=1\) gives the required symmetric bound at balance.
For an arbitrary mean we also control how fast the even part of \(B\)
decreases relative to \(\mathcal S(\mu)\).
This proves the comparison for \(16/25\le\rho\le9/10\), adjoining
the interval covered by~\cite[Theorem~3.10]{jmw}.

\paragraph{Continuing from a stronger inequality.}
Let \(D_f(\rho)=\mathcal S(\mu)-\mathbb E\mathcal S(Z)\) and let
\(\Delta_\rho=\sqrt2-\mathcal S(p)\) be its value for a dictator.
At \(\rho_0=16/25\) the induction gives
\[
 D_f(\rho_0)\le (1-P(m))\Delta_{\rho_0},
 \qquad P(m)=.04m^2+.10m^8+.30m^{16}.
\]
As \(\rho\) decreases, we retain the correction \(m^2/1000\) and
multiply the rest of \(P(m)\) by \((\rho/\rho_0)^4\) for
\(.07\le |m|\le .90\). At a contact with this comparison curve,
a bound on the first Walsh level forces the derivative of the
entropy drop to exceed the derivative of the curve. This rules out
a last contact to the left of \(\rho_0\).
For \(|m|\le .07\), contact with the dictator bound at a point
where \(D_f'(\rho)\le\Delta_\rho'\) forces a first-level Fourier
coefficient of \(2f-1\) to have magnitude greater than \(.95\).
Hypercontractivity then excludes equality away from dictators.
For \(|m|\ge .90\) we apply reverse hypercontractivity directly
to the rarer label. Appendix~\ref{ts:assembly} combines the cases.

\section{Preliminaries and cube reductions}\label{cube}
Conditioning on an input coordinate can change the prior probability of the
event. For this reason the reductions below allow an indicator \(f\) of
arbitrary mean. Its signed representation is \(g=2f-1\), with
mean \(m=\mathbb E g\). We refer to \(m\) as the signed mean of \(f\).
The influence of coordinate \(i\) is the probability that flipping
that coordinate changes \(f\).
Writing \(X^{(i)}\) for the resulting input, we have
\[
 \operatorname{Inf}_i(f)=\Pr\{f(X)\ne f(X^{(i)})\}.
\]
We call coordinate \(i\) \emph{active} if its influence is positive.
At zero influence, \(f\) agrees at both ends of every edge in direction
\(i\), since every word has positive probability. The channel weights
in that direction sum to \(p+q=1\), so we may delete the coordinate
without changing the posterior law. We may also append inactive
coordinates when applying a result in a fixed dimension.

\subsection{Coordinate sorting and left shifts}
Two operations reduce the minimization of \(\mathbb E\Psi(T_\rho f)\)
for concave \(\Psi\) to increasing, shifted functions.
\emph{Coordinate sorting} in direction \(i\) puts the larger of the two
function values at \(x_i=+1\) for each choice of the other coordinates. This is the
polarization of~\cite[Lemma~4.4]{jmw}. A \emph{left shift} at \(i<j\) puts the
larger value at \((+,-)\) and the smaller at \((-,+)\), leaving
\((-,-)\) and \((+,+)\) unchanged. Coordinate sorting in every direction leaves precisely the
coordinatewise increasing functions fixed. We call a function
\emph{shifted} if every left shift leaves it fixed. We call an increasing,
shifted function \emph{sorted}. For related compression and shifting
arguments see~\cite[Propositions~2 and~3]{ABCN}.

\begin{lemma}\label{sort}
Each operation preserves the mean and cannot increase
\(\mathbb E\Psi(T_\rho f)\) for any continuous concave
\(\Psi:[0,1]\to\mathbb R\). A finite sequence produces an increasing
shifted function. For \(0<\rho<1\) and strictly concave \(\Psi\),
equality of the initial and final expectations implies that the two
functions differ only by permutations and reflections of coordinates.
\end{lemma}
\begin{proof}
The two slices to be ordered are functions of the remaining coordinates.
Write \(\Delta\) for their difference, in the preferred order, and
let \(T'\) be the noise operator on the remaining coordinates. The sum of
the slices is fixed, and the difference becomes \(|\Delta|\).
Fix the observation on the remaining coordinates. The sum of the two
paired posteriors is unchanged, while their difference changes from
\(\rho T'\Delta\) to \(\rho T'|\Delta|\). For coordinate sorting the
factor is \(q-p\). For a left shift it is \(q^2-p^2\), also \(\rho\).
In the latter case the two other posteriors are unchanged because
both paired slices enter with weight \(pq\).

For a pair of fixed sum, concavity makes the total cost nonincreasing
as the distance between the entries increases. The triangle inequality
\(|T'\Delta|\le T'|\Delta|\) therefore gives the comparison at each
observation of the remaining coordinates, and hence after averaging. If \(\Delta\) takes both signs and
\(0<\rho<1\), every entry of the kernel of \(T'\) is positive, so
the triangle inequality is strict. For strictly concave \(\Psi\),
equality therefore requires one ordering of the two slices everywhere.
The operation is then the identity or a global reflection or
transposition, including at ties.

Each operation that changes the function strictly increases the
bounded integer
\[
 \sum_{x:f(x)=1}\ \sum_{i:x_i=1}(n+1-i).
\]
Continuing while a change is possible must terminate. If the final
expectation equals the initial one, equality holds at every step and
the symmetries compose.
\end{proof}

For increasing \(f\), conditioning on the other coordinates gives
\(\operatorname{Inf}_i(f)=\mathbb E[g(X)X_i]\). Indeed, half the
difference of the two \(g\)-values is exactly the indicator of a
change. For a shifted increasing function the influences are
nonincreasing in the index, since
\(\mathbb E[g(X)(X_i-X_j)]\ge0\) for \(i<j\) by pairing the two
orientations. Fixing one coordinate preserves the order of the remaining coordinates. If
the chosen coordinate has influence \(x\), the lower and upper restrictions
have signed means \(m-x\) and \(m+x\). Indeed, the average of these
means is \(m\), and their half-difference is the influence identity
above. Splitting at a coordinate of smallest positive influence thus
minimizes the displacement of the two means among active coordinates. We will need a bound on
this displacement that depends only on the mean and the number of
active coordinates. The next lemma extends the four-coordinate
bound of~\cite[Lemma~4.5]{jmw} to any number of active coordinates.

\begin{lemma}\label{cap}
If an increasing indicator has at least \(k\ge1\) active coordinates, its
smallest positive influence \(x\) satisfies
\begin{equation}\label{eq:c8}
 x\le C_k(m):=\min_{0\le j\le\lfloor k/2\rfloor} C_{k,j}(m),
\end{equation}
where
\[
 C_{k,j}(m)=(1-2j/k)(1-|m|)
   +\frac4{k2^k}\sum_{i=0}^{j-1}(j-i)\binom ki .
\]
\end{lemma}
\begin{proof}
Replacing \(f(x)\) by \(1-f(-x)\) if necessary makes \(m\le0\)
and preserves all influences. Let \(S\) be the average of any \(k\)
active coordinates. Then \(x\le\mathbb E[gS]=2\mathbb E[fS]\).
For any real \(a\), \(fS\le af+(S-a)_+\), where \(u_+=\max(u,0)\).
Set \(a=1-2j/k\). With exactly \(i\) negative signs among the \(k\),
the positive part is \(2(j-i)_+/k\). Taking expectations and using
\(2\mathbb E f=1-|m|\) gives the stated bound for every \(j\).
\end{proof}

\subsection{The second-moment deficit}\label{spectral}
Among balanced indicators, a dictator function maximizes the
second moment of the posterior.
To compute the deficit for a balanced function, we use the standard
Walsh--Fourier decomposition~\cite[Chapters~1--2]{ODonnell2014}.
For \(A\subseteq\{1,\dots,n\}\) put
\(\chi_A(x)=\prod_{i\in A}x_i\), with \(\chi_\varnothing=1\).
These Walsh characters form an orthonormal basis for real functions
on the cube. Orthogonality follows by averaging any sign in exactly
one of two distinct sets, and there are \(2^n\) characters. We use
the inner product \(\langle u,v\rangle=\mathbb E[uv]\),
the norm \(\|u\|_2^2=\mathbb E u^2\), and the expansion
\[
 g=\sum_{j=0}^n\Pi_j g,\qquad
 \Pi_j g=\sum_{|A|=j}\widehat g(A)\chi_A .
\]
Here \(\widehat g(A)=\langle g,\chi_A\rangle\). For each sign, \(\mathbb E[Y_i\mid X_i]=\rho X_i\).
Conditional independence across coordinates then gives
\(T_\rho\chi_A=\rho^{|A|}\chi_A\). For balanced \(g=2f-1\), the
constant coefficient vanishes and \(\|g\|_2^2=1\). By orthogonality,
\begin{equation}\label{eq:deficit}
 \mathcal D_\rho:=\rho^2-\|T_\rho g\|_2^2
 =\sum_{j\ge2}(\rho^2-\rho^{2j})\|\Pi_jg\|_2^2\ge0 .
\end{equation}
Here \(\|\Pi_jg\|_2^2\) is the degree-\(j\) Fourier weight of \(g\). Since \(Z=(1+T_\rho g(Y))/2\), the difference
\(\mathbb E Z_*^2-\mathbb E Z^2\) in Corollary~\ref{power} is
\(\mathcal D_\rho/4\), where \(Z_*\) is the posterior for a dictator function.

For \(0<\rho<1\), vanishing of \(\mathcal D_\rho\) forces
\(g(x)=\sum_i a_i x_i\). Comparing coefficients in \(g^2=1\) gives
\(\sum_i a_i^2=1\) and \(2a_i a_j=0\) for \(i\ne j\). It follows that \(g(x)=\pm x_i\) for some \(i\),
so \(f\) is a dictator function. Every other balanced indicator therefore has a
strictly positive second-moment deficit at interior correlations. We use
this fact in the interpolation and in the derivative
estimate of Section~\ref{contact:section}.

\subsection{Conditioning on one coordinate}\label{ts:split}
Let \(u,v\) be the two posteriors for the restrictions to a fixed
coordinate, evaluated at the same observation on the remaining
coordinates. The two parent posteriors are \(qu+pv\) and \(pu+qv\),
each with conditional probability \(1/2\). Define the gain
\[
 G_p(u,v)=
 \frac{\sqrt{qu+pv}+\sqrt{pu+qv}-\sqrt u-\sqrt v}{2}.
\]
Concavity gives \(G_p\ge0\). For
\(\mathcal E_p(f)=\mathbb E\sqrt{T_\rho f}-\mathbb E f\), averaging
gives
\[
 \mathcal E_p(f)=\tfrac12\bigl(\mathcal E_p(f_-)+\mathcal E_p(f_+)\bigr)
 +\mathbb E G_p(u,v).
\]
If \(f\) is increasing, \(v-u\ge0\) and \(\mathbb E(v-u)\) is the
influence of the split coordinate. The expectation alone does not
determine the gain. At fixed distinct positive \(u,v\) the gain is
of order \(p\) as \(p\downarrow0\), whereas
\(G_p(0,v)=(\sqrt p+\sqrt q-1)\sqrt v/2\).
The two induction arguments keep the relevant dependence on \(u,v\).

\section{A one-sided induction at intermediate correlations}\label{middle}
If a balanced indicator is increasing, fixing a coordinate of positive
influence gives two restrictions with different means. The half-order comparison at balance
alone therefore gives no induction hypothesis for either restriction.
We prove a bound that depends on the signed mean \(m=2\mathbb E f-1\)
and on the posterior probability \(1-T_\rho f\) of output zero. At
balance, applying this bound to the complementary event will give
Theorem~\ref{main} on the intermediate range of correlations.

Throughout this section and Appendix~\ref{sup:middle}, assume
\(0.9\le \rho\le0.996\), equivalently \(0.002\le p\le0.05\), and write
\[
 h=\frac{\sqrt p+\sqrt q-1}{2}.
\]
In particular \(h>0\). The normalization by \(h\) makes the target at balance independent of
\(p\). Indeed, if \(Z\) is a posterior of mean \(1/2\), then
\(\mathbb E[\sqrt Z(1-\sqrt Z)]=\mathbb E\sqrt Z-1/2\), and the value for
a dictator is \(h\). At other means, two polynomial corrections account for the change
under restriction. One depends only on the signed mean and the other
also depends on the posterior.

All file names in this section and Appendix~\ref{sup:middle} are
relative to \texttt{anc/balanced/}. Choose a row of Table~\ref{bands}
whose interval contains \(p\).
At a shared endpoint either row will do. Use the same row at every
restriction, since conditioning on an input sign preserves the noise
level on the remaining coordinates.

\begin{table}[ht]
\centering
\caption{Polynomials for the one-sided estimate. For sorted seven-dimensional indicators with \(33\) to \(95\) accepted words, excluding the dictator, the verified lower bound is \(\lambda\) (Appendix~\ref{bern}).}\label{bands}
\begin{tabular}{@{}clcc@{}}
\toprule
Band & File in \texttt{models/} & \(p\) & \(4096\lambda\)\\
\midrule
1 &\texttt{up513.txt}& \([.002,.005]\)&11\\
2 &\texttt{up1210.txt}&\([.005,.0125]\)&6\\
3 &\texttt{up25b.txt}&\([.0125,.025]\)&4\\
4 &\texttt{up50b.txt}&\([.025,.05]\)&4\\
\bottomrule
\end{tabular}
\end{table}

For each band the indicated file specifies a \(23\)-by-\(10\) integer array.
Let \(a_{ij}\) be its entries divided by \(10^9\), with indices starting at zero.
For \(0\le r\le1\) define
\[
 \begin{aligned}
 \beta(m)&=\sum_{i=0}^{22}a_{i0}m^i,\\
 Q_m(r)&=\sum_{i=1}^7\sum_{j=1}^9 a_{ij}m^i r^j,\\
 P_m(r)&=\frac{r(1-r)}h+\beta(m)+Q_m(r).
 \end{aligned}
\]
The routine \texttt{load} in \texttt{base/check.py} checks
\(\beta(0)=-1,\ \beta(\pm1)=0,\ Q_0=0\),
and \(Q_m(0)=Q_m(1)=0\). Entries omitted from the formula all vanish.
We evaluate \(P_m\) at the square root of the complementary posterior.
We call this argument the radius. At \(m=0\), the corrections
reduce to the constant \(-1\). Away from balance they allow the same
bound to be applied recursively at the two new means.

\begin{proposition}\label{inductive}
For every indicator on a finite cube with \(m=2\mathbb E f-1\in[-.83,1]\),
\[
 \mathbb E P_m(\sqrt{1-T_\rho f})\ge0.
\]
If \(m=0\), equality implies that \(f\) is a dictator function.
\end{proposition}
To see the implication at balance, apply the proposition to \(1-f\).
The radius in that application is \(r=\sqrt{T_\rho f}\), so
\[
 \mathbb E P_0(r)
  =\frac{\mathbb E\sqrt{T_\rho f}-1/2}{h}-1
  =\frac{d_f(p)}h .
\]
If \(1-f\) is a dictator function, so is \(f\).

\subsection{Conditioning on a coordinate of small influence}
The induction has two parts. First we identify the cases in which
we can stop and check that both restrictions otherwise stay within the
allowed range of means. We then derive the inequality that propagates
the bound from the restrictions to the parent. The estimates needed
for these steps are proved in Appendix~\ref{sup:middle}.

\paragraph{Sorting and stopping.}
The curvature test of Appendix~\ref{bern} verifies \(P'_m-rP''_m>0\)
for all \((m,r)\in[-.83,1]\times[0,1]\), where primes indicate derivatives
in the radius. For \(r=\sqrt{1-u}\) and \(0<u<1\),
\[
 \frac{d^2}{du^2}P_m(\sqrt{1-u})=\frac{rP''_m(r)-P'_m(r)}{4r^3}<0.
\]
The function extends continuously to both endpoints and is strictly concave.
By Lemma~\ref{sort} we may first sort the indicator and delete all inactive
coordinates. We induct on the ambient dimension, so both restrictions have smaller
dimension even if we sort them again before invoking the induction hypothesis.

The only constant in the allowed range is \(f\equiv1\). Its radius
is zero and the endpoint identities give \(P_1(0)=0\), which covers
dimension zero. For a dictator function the average is also zero because its two radii
\(\sqrt p,\sqrt q\) have equal probability. With at most seven active coordinates,
Appendix~\ref{bern} proves strict positivity for all remaining sorted
indicators in the allowed range. For \(-.83\le m\le-.635\), regardless of
the number of coordinates, Lemma~\ref{height} and \eqref{transferK} give the
required estimate. The second stopping criterion prevents a child mean
from falling below \(-.83\).

\paragraph{The conditional laws.}
In the remaining case at least eight coordinates are active. Split on one of
smallest positive influence \(x\). By Lemma~\ref{cap},
\[
 -.635\le m\le1,\qquad 0<x\le C_8(m)\le35/128.
\]
In particular, the choices \(j=0,3\) in \eqref{eq:c8} bound \(x\)
by \(1-|m|\) and \((1-|m|)/4+47/512\), respectively. Since
\(1-|m|\le1+m\), we obtain
\[
 \begin{aligned}
 m+x&\le1,\\
 m-x&\ge m-(1+m)/4-47/512\\
    &\ge-.818046875>-.83 .
 \end{aligned}
\]
Both signed means therefore lie in the induction range. Denote the restrictions
by \(f_-,f_+\) and the noise operator on the remaining coordinates by \(T'\).
For a given output on the remaining coordinates, write
\(U=T'f_-\) and \(V=T'f_+\) for the two posterior probabilities.
Monotonicity gives \(U\le V\). With the observed sign equal to \(-\) or
\(+\), the parent posterior is respectively \(qU+pV\) or \(pU+qV\).

Define the radii of the two children, their ratio and the corresponding
noise factors by
\[
 \begin{gathered}
 r=\sqrt{1-U},\quad v=\sqrt{1-V},\quad t=v/r,\\
 A=\sqrt{q+pt^2},\quad B=\sqrt{p+qt^2}.
 \end{gathered}
\]
As \(x>0\), the lower slice cannot be identically one. Full support of the
kernel gives \(r>0\). Thus \(0\le t\le1\), and the parent radii are \(rA,rB\).
The noise operator preserves expectations, so
\(\mathbb E U=(1+m-x)/2\) and \(\mathbb E V=(1+m+x)/2\).
Although \(V-U\) has mean \(x\), its ratio to \(x\) can be large at an
individual observation. We keep track of this variation through the variable
\[
 z=\frac{h(1-t^2)}{x},\qquad r^2z=h\frac{V-U}{x}.
\]
Averaging over the remaining coordinates gives
\begin{equation}\label{mom}
 \begin{gathered}
 \mathbb E[(r^2+v^2)/2]=(1-m)/2,\\
 \mathbb E(r^2z)=h,\qquad \mathbb E(V-U)=x .
 \end{gathered}
\end{equation}

\subsection{A product constraint on the posteriors}\label{ts:oldkernel}
The identities in \eqref{mom} constrain expectations over the remaining
coordinates. To compare the parent with its restrictions we also need a
constraint that couples nonlinear costs for the two output labels.
Lemma~\ref{prod} gives such a bound for an event of any mean. We state
it here and prove it in Appendix~\ref{product}.

We use the auxiliary kernel of Javanmard, Mirrokni and
Woodruff~\cite[eqs.~(49)--(50)]{jmw}. Recall the binary Tsallis
entropy \(b\) of Section~\ref{contributions}. For \(y\in[0,1]\) put
\[
 b(y)=2(\sqrt y+\sqrt{1-y}-1),\quad
 \lambda_0(u)=.672-.174u+.197u^2,
\]
\[
 G(y)=b(y)\left(1+\frac{2y-1}{1+b(y)\lambda_0(b(y))}\right).
\]
The two costs sum to \(G(y)+G(1-y)=2b(y)\). Retaining
them separately will let us assign different weights to the two
labels. The lower bound for their geometric mean depends on the
prior through a symmetric concave function \(S\), normalized by
\(S(0)=0\) and \(S(1/2)=1\). A dictator function gives equality at
balance, so the shape of \(S\) near \(1/2\) matters in the induction.
We use a function that is linear near zero and piecewise cubic on
the rest of the left half, so the required bounds can be checked
algebraically.

On the left half the knots, in increasing order, are
\[
 \{(1+i/8)2^{-j}:0\le i<8,\ j=8,\ldots,2\}\cup\{1/2\},
\]
where \(i\) is an integer. The file \texttt{models/spline.txt} gives \(S,S'\) at these 57 points, scaled by \(2^{58}\).
Between consecutive knots use the unique polynomial of degree at most
three matching the two values and the two first derivatives. This is the
cubic Hermite interpolant. Continue the tangent from \(1/256\) to zero and
set \(S(c)=S(1-c)\) on the right half.
The polynomial checks in Appendix~\ref{arith} verify continuous differentiability, concavity, the endpoint values and bounds on the curvature.

\begin{lemma}[Product estimate]\label{prod}
For any indicator with mean \(c=\mathbb E f\) and posterior \(Z=T_\rho f\),
and any \(p\) in Table~\ref{bands},
\[
 \sqrt{\mathbb E G(Z)\,\mathbb E G(1-Z)}\ \ge\ 4h S(c).
\]
\end{lemma}
The argument of \(S\) here is an ordinary probability, whereas \(m\)
is the signed mean. Apply the lemma either to the parent (\(i=0\)) or to
the upper child (\(i=1\)). For a fixed output on the other coordinates, \(Z_0\) takes the values
\(1-r^2A^2,1-r^2 B^2\) with equal probabilities, and \(Z_1=1-v^2\).
Consequently \(\mathbb E Z_i=(1+m+ix)/2\). Let \(\mathbb E_*\) denote the
conditional average over the observed value of the chosen coordinate. It fixes \(Z_1\).

To use the symmetric product estimate in our one-sided induction,
we take a weighted sum of the two costs in Lemma~\ref{prod}. For \(a_i,b_i,e_i\ge0\) with \(a_i b_i\ge e_i^2\)
and any lower bound \(S_i\le S((1+m+ix)/2)\), all fixed
independently of the observation, put
\[
 J_i=\frac{\mathbb E_*[a_i G(Z_i)+b_i G(1-Z_i)]}{8h}-e_i S_i.
\]
Since \(G\ge0\), the arithmetic--geometric mean inequality gives
\[
 \mathbb E J_i\ge
 \frac{e_i}{4h}\sqrt{\mathbb E G(Z_i)\,\mathbb E G(1-Z_i)}
       -e_i S_i
 \ge 0 .
\]
This bound holds after averaging over the remaining coordinates. The value of
\(J_i\) at a particular observation may be negative.

\subsection{From a pointwise inequality to the induction}
The inductive hypothesis bounds expectations, whereas the finite
calculation gives a pointwise inequality for each observation of the remaining coordinates. To pass between
them, we subtract two kinds of terms from the parent-minus-children
difference. The centered terms in \eqref{mom} have zero expectation
and may have coefficients of either sign. Each \(J_i\) has nonnegative
expectation. A pointwise lower bound for the resulting difference
will therefore give the required lower bound after averaging.

The tables in Appendix~\ref{treeprefix} supply \(d,c,\ell,g_0\) and one
triple \((a_i,b_i,e_i)\). Set the unused triple and its \(S_i\) to zero.
Here \(c\) is a coefficient, distinct from the probability used in
Lemma~\ref{prod}. The choices depend only on \(m,x,p\), so the same
coefficients apply to every observation of the remaining coordinates.
For a univariate polynomial \(L\) put
\[
 \begin{aligned}
 M_L&=\frac{L(m+x)+L(m-x)}2,\\
 D_L&=\frac{L(m+x)-L(m-x)}{2x},\\
 E_L&=\frac{M_L-L(m)}{x^2}.
 \end{aligned}
\]
These are the average, the centered first difference and the normalized
second difference. Define
\begin{equation}\label{eq:prices}
\begin{aligned}
 \alpha_\pm&=\tfrac12\mp dx-cx^2,\\
 \gamma&=g_0+E_\beta-2(dD_\beta+cM_\beta)\\
 &\quad-\ell(1-m)/2-\sum_{i=0}^1e_iS_i.
\end{aligned}
\end{equation}
The weights \(\alpha_\pm\) perturb the two equal weights by opposite
terms of order \(x\) and a common term of order \(x^2\). In the normalized difference below, the part from \(\beta\)
is \(h(-E_\beta+2dD_\beta+2cM_\beta)\). We choose \(\gamma\)
so that this and the constant terms from the constraints sum to \(hg_0\). Proposition~\ref{trees:strict}
verifies \(\alpha_\pm\ge0\) and the following strict inequality at every
admissible observation.
\begin{equation}\label{eq:v7}
\begin{aligned}
 h\mathcal D={}&\frac{h}{x^2}\biggl\{\frac{P_m(rA)+P_m(rB)}2\\
 &\qquad-\alpha_-P_{m-x}(r)-\alpha_+P_{m+x}(v)\biggr\}\\
 &-h\ell\left(\frac{r^2+v^2}2-\frac{1-m}2\right)\\
 &-\gamma(r^2z-h)-h\sum_{i=0}^1J_i>0 .
\end{aligned}
\end{equation}
Take expectations, use \eqref{mom} and multiply by \(x^2/h>0\). With \(Z_0=T_\rho f\) this gives
\[
 \begin{aligned}
 \mathbb E P_m(\sqrt{1-Z_0})>{}&
 \alpha_- \mathbb E P_{m-x}(r)+\alpha_+ \mathbb E P_{m+x}(v)\\
 &+x^2\sum_{i=0}^1\mathbb E J_i\ \ge\ 0
 \end{aligned}
\]
by the induction hypotheses on \(f_-,f_+\) and the preceding bound on
\(\mathbb E J_i\). Finiteness of the cube makes pointwise strictness
sufficient even without a uniform margin. This proves
Proposition~\ref{inductive} for the sorted function. At zero mean the negative-mean stopping rule is inapplicable.
The enumeration is strict except for a dictator function, and every
nonterminal split is strict. Lemma~\ref{sort} transfers this equality
characterization to the original indicator.

The verifier factors the parent and child differences before
dividing by \(x^2\). It keeps \(z=h(1-t^2)/x\) as an independent
nonnegative variable so that the test includes arbitrarily small
positive influences. Appendix~\ref{sup:cancel} gives the
factorization, and Appendix~\ref{treeprefix} proves the uniform
inequality on the bounded and unbounded parts of the domain.

\section{Continuation to smaller correlations}\label{contact:section}

By Proposition~\ref{inductive} applied to \(1-f\), the gap is
strictly positive at \(\rho=9/10\) for every balanced indicator
other than a dictator. Fix such an indicator. We adapt the
semigroup continuation argument used for Hellinger contraction
in~\cite[Lemma~4.1]{OpenAIHellinger} and for symmetric half-order
stability in~\cite[Section~4.3]{jmw}. As \(\rho\) decreases, the
first zero in \((0,9/10)\), if one exists, must have a nonnegative
derivative with respect to \(\rho\).
Write \(g=2f-1\) and set
\[
 \begin{aligned}
 U&=\sqrt{1+T_\rho g},\\
 L&=\tfrac12\bigl(\sqrt{1+\rho}+\sqrt{1-\rho}\bigr),\\
 F(\rho)&=\mathbb E U-L=\sqrt2\,d_f((1-\rho)/2).
 \end{aligned}
\]
Thus \(U\) is the square root of twice the posterior, and \(L\) is
its mean when the indicator is a dictator function. At interior correlations the channel
assigns positive probability to every input given any output. Since
both values of \(f\) occur, \(0<U<\sqrt2\) at every vertex. Each
\(T_\rho f(x)\) is a polynomial in \(\rho\), so the square roots in
\(F\) are differentiable on \((0,1)\).

\begin{lemma}\label{contact:lemma}
Let \(g:\Omega_n\to\{-1,1\}\) have mean zero and assume
that \(g\) is not a signed coordinate. If
\(0<\rho\le9/10\) and \(F(\rho)=0\), then \(F'(\rho)<0\).
\end{lemma}

\begin{corollary}\label{contact:transfer}
For such a \(g\), strict positivity of \(F(9/10)\) implies strict positivity of
\(F\) on \((0,9/10]\).
\end{corollary}
\begin{proof}
If \(F(a)\le0\) at any \(a\in(0,9/10)\), the compact set
\(\{b\in[a,9/10]: F(b)\le0\}\) has a largest element \(b<9/10\).
Continuity rules out \(F(b)<0\), since such a value would persist
on some interval to the right of \(b\). Consequently \(F(b)=0\) and
\(F(b+\varepsilon)>0\) for every \(0<\varepsilon\le9/10-b\).
The right difference quotients give \(F'(b)\ge0\), contrary to
Lemma~\ref{contact:lemma}. In particular, this excludes a zero at
which \(F\) merely touches the axis.
\end{proof}

\subsection{Entropy production at a zero}
Suppose \(F(\rho)=0\). Put \(R=\sqrt{1-\rho^2}\),
\(D=(1-L^2)/L^2\), \(\psi=U/L-1\), and \(V=\psi^2-D\).
Then \(\mathbb E\psi=0\), \(\mathbb E\psi^2=D\), and
\(T_\rho g=L^2(2\psi+V)\). Parseval's identity gives
\begin{equation}\label{eq:contact-parseval}
 4\mathbb E\psi^3+\|V\|_2^2
 +\sum_{i\ge2}(\rho^{2-2i}-1)\|\Pi_i(2\psi+V)\|_2^2=0.
\end{equation}
Indeed, \(\|2\psi+V\|_2^2=4D+4\mathbb E\psi^3+\|V\|_2^2\)
and \(\sum_{i\ge1}\rho^{2-2i}\|\Pi_i(2\psi+V)\|_2^2=4D\)
because \(\|g\|_2=1\). The higher-degree sum in
\eqref{eq:contact-parseval} equals \(\mathcal D_\rho/L^4\),
which is positive for a nondictator.

For \(\Phi(a)=-\sqrt a\) and positive \(u\), write the
\(\Phi\)-entropy as in~\cite{Chafai2004},
\(\operatorname{Ent}_\Phi(u)=\mathbb E\Phi(u)-\Phi(\mathbb E u)\).
For \(t=-\log\rho>0\), the mean is fixed and the
half-order entropy production is
\begin{equation}\label{eq:half-entropy-production}
 -\frac{d}{dt}\operatorname{Ent}_\Phi(T_{e^{-t}}f)
 =\frac{d}{dt}\mathbb E\sqrt{T_{e^{-t}}f}
 =\frac{1}{\sqrt2}\mathbb E\frac{|\nabla U|^2}{U}.
\end{equation}
Here \(\nabla=(\partial_j)_j\), where \(\partial_j\) is the
half-difference across a coordinate edge. The last identity
follows by differentiating the noise operator and averaging
over the edge endpoints, as in Appendix~\ref{sup:contact}.
At a zero of \(F\), we compare this production with the
dictator's. Since \(2L^2-1=R\), it follows that
\[
 -\frac{\rho R}{L^3}F'(\rho)
 = (1-D)\mathbb E\frac{|\nabla\psi|^2}{1+\psi}-D.
\]
The proof of Lemma~\ref{contact:lemma} in
Appendix~\ref{sup:contact} centers the gradient at its
dictator value and adds a positive multiple of the relaxed
constraint \eqref{eq:contact-parseval}, with \(\rho\) replaced
by a larger parameter in the spectral weights alone. The
resulting lower bound consists of a pointwise term and quadratic
forms in pairs of Walsh projections. Lemma~\ref{contact:finite}
certifies a nonnegative pointwise term, a positive-definite block
on degrees two through six and the two starting bounds for the
higher-degree tail. The resulting quadratic form is nonnegative
in every dimension. Since \(\mathcal D_\rho>0\), decreasing the
spectral weights makes the relaxed constraint strictly negative.
Thus \(F'(\rho)<0\) at every zero in \((0,9/10]\).
Equivalently, \(d_f'(p)=-\sqrt2 F'(\rho)>0\) there.

\section{The near-noiseless regime}\label{nearstart}

\begin{proposition}\label{near:result}
If \(0<\sqrt p\le4473/100000\) and \(f\) is balanced, then
\(d_f(p)\ge0\). Equality holds precisely for dictator functions.
\end{proposition}

At small crossover probability the gain for a dictator function is of
order \(\sqrt p\). We draw on two ideas from the high-correlation
proof of Javanmard, Mirrokni and Woodruff~\cite[Section~4.5]{jmw}.
We normalize at the dictator's gain scale and prove an inductive
bound for restrictions of arbitrary mean. For the one-sided
comparison, we
sort the indicator as in Lemma~\ref{sort} and condition on a coordinate
of largest influence. For the increasing indicator, this influence is the difference between the conditional means on the two slices. A large
difference gives a gain from noise in this one coordinate. When even
the largest difference is small, we bound the gain by differentiating
as noise is added to all coordinates. Both estimates depend on the
mean of the restriction and its largest influence. These will be the
two variables in the induction.

\paragraph{Normalization.}
By Lemma~\ref{sort} we can first work with increasing, left-shifted
indicators \(h\). Restrictions need not be balanced, so we allow
arbitrary means. For a dictator function, the expected square root increases from
\(1/2\) at \(p=0\) to \((\sqrt p+\sqrt{1-p})/2\). We use
\(z=\sqrt p\) and divide the increase for any indicator by twice the
increase for a dictator. In this section and Appendix~\ref{sup:near},
\(Z=4473/100000\) denotes the upper bound on \(z\). Write
\[
 \begin{gathered}
 q=1-z^2,\quad Q=1-Z^2,\quad \xi=z/Z,\\
 s=z+\sqrt q-1=z d,\qquad d=1-\frac z{1+\sqrt q}.
 \end{gathered}
\]
We will bound
\[
 W(h)=\frac{\mathbb E\sqrt{T_\rho h}-\mathbb E h}{s}.
\]
The state variables are
\(m=2\mathbb E h-1\) and \(x=\max_i\operatorname{Inf}_i(h)\),
with \(x=0\) in dimension zero. Thus
\[
 d_h(p)=s\bigl(W(h)-\tfrac12\bigr)\qquad\text{at balance}.
\]
The normalization is well defined for \(0<z\le Z\). Since
\(\sqrt a\ge a\) on \([0,1]\) and \(T_\rho\) preserves the mean, we
have \(W(h)\ge0\). A dictator function has state \((m,x)=(0,1)\) and \(W=1/2\).
We will show that every other balanced state gives \(W>1/2\).
For this purpose the induction must also bound \(W\) at the biased
states reached by conditioning.

\subsection{The state of a restriction and the induction claim}

Left shifting lets us identify a coordinate of largest influence without
making a new choice on each restriction. For an increasing indicator,
the influence of coordinate \(i\) equals the mean at \(X_i=+1\) minus
the mean at \(X_i=-1\). For \(i<j\), subtracting the two influences
gives the mean of \(h_{+-}-h_{-+}\) in the remaining coordinates. This is
nonnegative pointwise by left shifting, even after any other coordinates
are fixed. Hence the first free coordinate has largest influence on
every restriction. We may append dummy coordinates at the end if
needed. Monotonicity preserves the shifting order for such a coordinate,
and neither \(W\) nor \(x\) changes. By connectedness of the cube,
\(x=0\) holds exactly for constant indicators.

Write \(h_-,h_+\) for the restrictions obtained by setting the first
coordinate to \(-1,+1\), respectively. Their signed means are
\(m-x,m+x\) because their ordinary means average to \((1+m)/2\)
and differ by \(x\). Thus \(|m|+x\le1\).
Let \(u,v\) denote their largest influences. The same coordinate,
the original second one, attains both maxima. Its influence in \(h\)
is therefore \((u+v)/2\), which is at most \(x\). Applying the
mean constraint also to the two restrictions gives
\begin{equation}\label{near:domain}
 \begin{gathered}
 |m|+x\le1,\quad u,v\ge0,\quad u+v\le2x,\\
 |m-x|+u\le1,\quad |m+x|+v\le1 .
 \end{gathered}
\end{equation}
Call these restrictions the children of \(h\). Fixing both of the
first two coordinates gives the four grandchildren \(h_0,h_1,h_2,h_3\)
in the order \((--),(-+),(+-),(++)\). Their signed means are
\[
 m-x-u,\quad m-x+u,\quad m+x-v,\quad m+x+v.
\]
Write \(y_j\) for their respective largest influences. In each case the
third coordinate attains the maximum. Fixing the first coordinate and
then, separately, fixing the second gives
\begin{equation}\label{near:grand}
 \begin{aligned}
 y_0+y_1&\le2u,& y_2+y_3&\le2v,\\
 y_0+y_2&\le2x+u-v,& y_1+y_3&\le2x-u+v.
 \end{aligned}
\end{equation}
For example, with the second sign fixed to \(-1\), the influence of
the first coordinate is half the difference of the signed means of \(h_2\)
and \(h_0\), namely \(x+(u-v)/2\). The third sign has influence
\((y_0+y_2)/2\), so the ordering gives the first inequality in the
second line. Fixing the second sign to \(+1\) gives the other one.

\paragraph{A small correction depending on noise.}
We seek lower bounds for \(W(h)\) that depend only on \((m,x)\)
and remain valid after the first sign is restored. To use the same
tables throughout \(0<z\le Z\), we subtract a correction
\(\xi J(m)\) from \(W(h)\). Its linear dependence on \(\xi\) will
enter the interpolation in noise, and \(J(0)=0\) preserves the
comparison at balance.
Let \(D_{\rm tab}=2^{44}\) and define \(J\) by linear
interpolation on the grid of spacing \(1/96\), with knot values
\[
 J(m)=\frac{16}{D_{\rm tab}}
 \left\lfloor\frac{D_{\rm tab}}{16}\frac{19993}{20000}
 Z(1-m^2)\frac{7m^2-14m}{20}\right\rfloor
 .
\]
The formula applies at \(96m\in\mathbb Z\). In particular \(J(0)=J(\pm1)=0\) and \(|J|<1\).

\paragraph{The tables.}
For \(l=0,\ldots,3\) let \(N=96\cdot 2^l\) and let \(b_l=96\) at
\(l=0\), \(b_l=16\) otherwise. At
\[
 \begin{gathered}
 (m,x)=(i/N,j/N),\\
 -N\le i\le N,\qquad 0\le j\le \min(b_l,N-|i|),
 \end{gathered}
\]
define \(F_l\) by the integers in \texttt{near/data/F}\(N\), divided by
\(D_{\rm tab}\). Rows are in order of increasing \(i\), columns in order of
increasing \(j\). The verifier checks that rows are nonincreasing and
nonnegative, with value zero at \(m=\pm1\). The following table lists
the range of influences on which each bound is defined. The finest
grid is concentrated near \(x=0\), where the separation of child means
alone gives little information.
\[
\begin{array}{c|r|r|c}
 l & N & b_l & \text{domain in }x\text{ subject to }|m|+x\le1\\ \hline
 0& 96 &96 & [0,1]\\
 1&192 &16 & [0,1/12]\\
 2&384 &16 & [0,1/24]\\
 3&768 &16 & [0,1/48]
\end{array}
\]

Between grid points we need a bound that is concave on each cell.
For a point in a full square, take the maximum of the weighted corner
heights over all barycentric representations of the point. On a boundary half-square use only the three corners in the domain. For local coordinates \((r,t)\) in a full square, the weights
in order \(00,10,01,11\) are
\[
 \begin{gathered}
 (1-r-t+w,r-w,t-w,w),\\
 \max(0,r+t-1)\le w\le\min(r,t).
 \end{gathered}
\]
The interpolated expression is affine in \(w\), with slope equal to
the sum of the heights at \(00,11\) minus the sum at \(10,01\).
Maximizing over the two endpoints therefore amounts to splitting
the square along the diagonal whose endpoints have the larger sum
of heights, with either choice valid for a tie. The resulting function
is affine on each triangle and continuous across grid edges, since
on any edge only its two endpoints can have positive weight. It is
concave on each square, since mixing two maximizing representations
gives an admissible representation of the corresponding mixture of
points. It is nonincreasing in \(x\), since the slope in that
direction agrees with the slope on a vertical side of the triangle.
We use this concavity only within a single cell.

Our induction claim is the simultaneous family
\begin{equation}\label{near:ind}
 W_*(h):=W(h)-\xi J(m)\ \ge F_l(m,x)
 \qquad (Nx\le b_l).
\end{equation}
We induct on the number of original coordinates. In each
dimension we prove the four bounds from finest to coarsest.
Thus all levels are available for a child, and every finer level
already proved is available at the parent. Constants, including the
zero-dimensional case, satisfy the claim with equality. A restriction of a nonconstant function used below
has fewer original coordinates or is constant, even if dummy coordinates
were appended to write the formulas.

\paragraph{Compatibility across resolutions.}
For each \(l<3\) the verifier checks \(F_l\le F_{l+1}\) at every
fine-grid vertex with \(Nx\le8\), where \(N\) is the coarser
denominator. The finer denominator is \(2N\), so this is precisely
the range \(2Nx\le16\) of the finer grid. Each fine square lies in
a coarse square. A coarse diagonal, if it cuts the fine square, runs along a fine
diagonal. All vertices after cutting are fine-grid vertices. On each
piece the coarse function is affine and the fine one concave, which
proves the comparison throughout. Thus at level \(l\) the direct
verification is needed only on
\begin{equation}\label{near:bands}
 \begin{gathered}
 a_l\le Nx\le b_l,\quad |m|+x\le1,\\
 a_3=0,\qquad a_0=a_1=a_2=8 .
 \end{gathered}
\end{equation}

\subsection{Inductive estimates and equality}
The fine table dominates the coarse table on their overlap as
described above. When an admissible child lies outside a fine
grid, a lower bound for it comes from the next coarser grid.
Appendix~\ref{sup:near} constructs the resulting interpolants
and proves three estimates for the normalized gain.
For the differential bound, let
\(P(p)=\mathbb E[\sqrt{T_\rho h}-T_\rho h]=sW(h)\).
Since \(T_\rho\) preserves the mean, \(dP/dt\) is the
half-order entropy production in semigroup time \(t=-\log\rho\),
as in \eqref{eq:half-entropy-production}. The Dirichlet form and
a tensorized isoperimetric inequality give a lower bound on
\(\rho\,d(P^2)/dp=4P\,dP/dt\) (Lemma~\ref{near:diss}).
Integrating from \(P(0)=0\)
yields lower bounds on \(W\) at a fixed state even when
the restriction gains are small. The two other estimates
condition on one and two coordinates, respectively.
Their nonnegative coefficients allow us to insert
lower-dimensional bounds for the restrictions with
influences constrained by \eqref{near:domain}
and \eqref{near:grand}.
\begin{lemma}[Table verification]\label{near:certificate}
Let \(h\) be an increasing, shifted indicator. At each level,
throughout~\eqref{near:bands} and \(0<\xi\le1\), the differential
inequality and the bounds from one and two coordinates imply
\eqref{near:ind} from its lower-dimensional instances. The statement
holds for all child influences satisfying~\eqref{near:domain} and all
grandchild influences satisfying~\eqref{near:grand} and the individual
mean--influence bounds.
\end{lemma}

The verification triangulates the \((m,x)\) domain, then tests
the admissible polytopes in the two child influences.
It fixes each supporting direction before bounding any spatial
polytope, and uses Bernstein coefficients~\cite{Garloff1986}
to bound the dependence on \(\xi\). The proof, including common weights
when several estimates are combined, is given in
Appendix~\ref{near:finite}.

One special case of the single-coordinate estimate is
\begin{equation}\label{near:baseline}
 2W(h)\ge W(h_+)+x .
\end{equation}
To see this, write the child posteriors as \(r^2,u^2\), where
\(0\le r\le u\le1\). If \(u>0\), put \(y=r/u\). The sum of the
parent square roots, divided by \(u\), is
\(\sqrt{qy^2+p}+\sqrt{q+py^2}\).
By concavity in \(y^2\), this is at least
\(1+s+(1-s)y^2\). Multiplying by \(u\), subtracting \(r^2+u^2\),
gives a lower bound of
\(u-u^2+s(u^2-r^2)\): after subtracting that expression,
the remaining lower bound is
\(su(1-u)+(1-s)u(1-u)y^2\ge0\).
The inequality also holds at \(u=0\).
Averaging and dividing by \(s\) yields \eqref{near:baseline}.
\begin{proof}[Proof of Proposition~\ref{near:result}]
Let \(h\) be the sorted indicator obtained from \(f\) by
Lemma~\ref{sort}. By induction on dimension,
Lemma~\ref{near:certificate} on the bands and the comparison across
resolutions on their complements prove~\eqref{near:ind} for \(h\).
At balance the correction vanishes because \(J(0)=0\).
The remaining argument reads strictness from the coarse table.
If \(x\le94/96\), monotonicity in \(x\) gives
\[
 W(h)\ge F_0(0,94/96)=\frac{8800694108177}{17592186044416}>\frac12 .
\]
Near \(x=1\) we use a bound that retains a positive multiple of the
distance \(1-x\). For \(x\ge94/96\), the positive child has signed
mean \(x\), so its
influence is at most \(1-x\). At \(m=i/96,\ i=94,95,96\), the checker
verifies
\[
 F_0(m,1-m)+\min(0,J(m))\ge(103/100)(1-m).
\]
Between consecutive nodes on this boundary, \(F_0(m,1-m)\)
and \(J(m)\) are both affine. Taking the minimum of \(J\) and zero
gives a concave function, so the inequality holds on both full
segments. By the induction claim for \(h_+\), monotonicity in the
influence, and \(0<\xi\le1\),
\[
 W(h_+)\ge F_0(x,1-x)+\min(0,J(x))\ge(103/100)(1-x).
\]
Substitution into~\eqref{near:baseline} yields
\(2W(h)\ge x+(103/100)(1-x)=1+.03(1-x)\).

It follows that \(W(h)\ge1/2\), and equality requires \(x=1\).
In that case the means of the two restrictions obtained by fixing the
first coordinate differ by \(1\). As each lies in \([0,1]\), the slices are identically
zero and one, respectively. Hence \(h(X)=(1+X_1)/2\).

Finally, sorting preserves balance and can only decrease the
square-root functional. Thus \(d_f(p)\ge d_h(p)\ge0\), and equality
for \(f\) forces equality at every sorting step as well as for \(h\).
The equality assertion of Lemma~\ref{sort}, applied in reverse order,
gives \(f(x)=(1\pm x_i)/2\) for some \(i\). Conversely, for any
dictator function the posterior takes the two values \(p,q\) with equal
probabilities, giving equality.
\end{proof}

\section{Proof assembly and consequences}\label{assembly}

\begin{proof}[Proof of Theorem~\ref{main}]
For \(9/10\le\rho\le249/250\), apply
Proposition~\ref{inductive} to \(1-f\).
Strictness at \(\rho=9/10\) and Corollary~\ref{contact:transfer}
give strictness for every nondictator on \(0<\rho\le9/10\).
Proposition~\ref{near:result} covers the remaining interior
correlations. Its range overlaps the intermediate interval
because \(p=1/500\) at \(\rho=249/250\) and
\[
 (4473/100000)^2=20007729/10^{10}>1/500.
\]
Every dictator attains the claimed value. At \(\rho=0\) the
posterior is constant \(1/2\). At \(\rho=1\) it equals \(f(Y)\).
Both endpoints give equality for every balanced function.
\end{proof}

\subsection{Interpolation and conditional divergence}\label{interpolation}
The second-moment comparison \eqref{eq:deficit} and
Theorem~\ref{main} give the two endpoints for Hermite interpolation.
The transfer of optimality to higher exponents below two is
stated in~\cite[Proposition~1]{yu78}. We give a direct interpolation
argument that also determines the equality cases.
\begin{corollary}\label{power}
Under the assumptions of Theorem~\ref{main}, put
\(M_\alpha=(p^\alpha+q^\alpha)/2\). Then
\[
 \begin{aligned}
 \mathbb E Z^\alpha&\ge M_\alpha && (1/2\le\alpha<1),\\
 \mathbb E Z^\alpha&\le M_\alpha && (1<\alpha\le2),\\
 \mathbb E[Z\log Z]&\le (p\log p+q\log q)/2 .
 \end{aligned}
\]
Here \(0\log 0=0\). In each inequality the equality cases are
those of Theorem~\ref{main}.
\end{corollary}

\begin{proof}[Proof of Corollary~\ref{power}]
Let \(Z_*\) take the values \(p,q\) with equal probabilities and
write \(\Delta K=\mathbb E K(Z)-\mathbb E K(Z_*)\). Use \(z\) for
the argument of a function, so that \(\Delta z=0\).
Theorem~\ref{main} gives \(\Delta\sqrt z\ge0\).
Equation~\eqref{eq:deficit} gives \(\Delta z^2\le0\), strictly at interior
correlations unless \(f\) is a dictator. At either endpoint
\(Z\) has the law of \(Z_*\), so assume \(0<p<q<1\).

It remains to compare the intermediate orders. We orient their test
functions so that the required conclusion is always \(\Delta J\ge0\).
For \(1/2<\alpha<2\), take \(J(z)=z^\alpha\) if \(\alpha<1\),
\(J(z)=-z^\alpha\) if \(\alpha>1\), and \(J(z)=-z\log z\) if
\(\alpha=1\). Choose \(a,b,c,d\) so that
\[
 H(z)=a+b\sqrt z+cz+dz^2+J(z)
\]
satisfies \(H(p)=H'(p)=H(q)=H'(q)=0\). The four linear conditions
determine the coefficients uniquely. Indeed, in the homogeneous
system the polynomial \(a+bt+ct^2+dt^4\) would have double roots
at \(\sqrt p,\sqrt q\). A nonzero such polynomial would have a
nonzero cubic coefficient, since it would be a nonzero multiple of
\((t-\sqrt p)^2(t-\sqrt q)^2\).

Rolle's theorem gives a third zero of \(H'\) between \(p\) and \(q\)
and hence two distinct zeros of \(H''\) there. In the variable
\(r=z^{3/2}\),
\[
 z^{3/2}H''(z)=-b/4+2dr-Cr^\theta,
\]
where \(\theta=(2\alpha-1)/3\) and
\(C=\alpha|\alpha-1|\) for \(\alpha\ne1\), with \(C=1\)
for \(\alpha=1\).
Since \(0<\theta<1\), the line \(-b/4+2dr\) is a secant to a strictly
concave increasing power at two positive arguments. Its slope and
intercept are positive, so \(b<0\) and \(d>0\). The line lies
strictly above the power outside the two intersections and below it
between them. The two intersections lie strictly between \(p^{3/2}\) and
\(q^{3/2}\). Hence \(H''\) has exactly two zeros and is positive at
both contacts. Since \(H'\) vanishes there, \(p\) and \(q\) are
strict local minima of \(H\). An additional zero of \(H\)
in \((0,1]\) would give at least four distinct zeros of \(H'\) and
three of \(H''\). We conclude that \(H\ge0\) on \([0,1]\) by
continuity. Since \(H(Z_*)=0\),
\[
 \Delta J=\mathbb E H(Z)-b\,\Delta\sqrt z-d\,\Delta z^2\ge0.
\]
The strict second-moment inequality and \(d>0\) give strictness for
every balanced indicator other than a dictator.
\end{proof}

For \(1/2\le\alpha\le2\), Corollary~\ref{power} is equivalent
to the sharp bound
\[
 D_\alpha(P_b\Vert Q)\le
 \log 2 - H_\alpha(\operatorname{Bernoulli}(p)),\qquad b=0,1,
\]
where
\(H_\alpha(\operatorname{Bernoulli}(p))=
\log(p^\alpha+q^\alpha)/(1-\alpha)\) for \(\alpha\ne1\).
At \(\alpha=1\) we use Shannon entropy.
Indeed, for \(\alpha\ne1\) and \(b=1\), the likelihood ratio
gives \(D_\alpha(P_1\Vert Q)=(\alpha\log 2+\log\mathbb E Z^\alpha)/(\alpha-1)\).
For \(b=0\), replace \(Z\) by \(1-Z\).
At order one, \(D(P_1\Vert Q)=\log 2+2\mathbb E[Z\log Z]\).
Thus averaging the two order-one bounds gives
\[
 I(B;Y)=\tfrac12\bigl(D(P_0\Vert Q)+D(P_1\Vert Q)\bigr)
 \le \log 2-h_{\rm b}(p),
\]
where \(h_{\rm b}(p)=-p\log p-q\log q\). This is the
balanced Courtade--Kumar inequality~\cite{ck}.

\subsection{The Shannon bound for arbitrary means}\label{ts:shannon}
The two conditional divergences above were bounded separately at
balance. With an arbitrary prior we can instead pass directly from the
drop in Tsallis entropy to the drop in Shannon entropy. We record the
argument of~\cite[Lemma~3.8]{jmw}, measuring Shannon entropy in
nats instead of bits.

\begin{corollary}[Courtade--Kumar inequality]\label{ts:ck}
For any \(f:\Omega_n\to\{0,1\}\) in the channel of
Theorem~\ref{ts:theorem},
\[
 I(f(X);Y)\le \log 2-h_{\rm b}(p).
\]
For \(0<p<1/2\) equality holds precisely for dictators.
At \(p=0\) it holds precisely at balance, and at \(p=1/2\)
it holds for every \(f\).
\end{corollary}
\begin{proof}
Write \(h_{\rm b}(t)=\Phi(\mathcal S(t))\), which defines a
continuous function on \([1,\sqrt2]\) by symmetry.
It is increasing and convex~\cite[Lemma~3.8]{jmw}. Indeed, with
\(u=|1-2t|\), \(v=\sqrt{1-u^2}\) and \(s=\sqrt{1+v}\), we have
for \(0<u<1\)
\[
 \Phi'(s)=2s\,\frac{v\,\operatorname{arctanh}u}{u},\qquad
 \frac{d}{du}\frac{v\,\operatorname{arctanh}u}{u}
 =\frac{u-\operatorname{arctanh}u}{u^2v}<0 .
\]
Since \(s\) decreases with \(u\), \(\Phi'\) is positive and
strictly increasing in \(s\).
Set \(a=\mathcal S(\mu)\), \(M=\sqrt2\), and
\(d=a-\mathbb E\mathcal S(Z)\). Concavity of \(\mathcal S\) and
Theorem~\ref{ts:theorem} give \(0\le d\le M-\mathcal S(p)\).
Since \(a-d=\mathbb E\mathcal S(Z)\ge1\), both \(a-d\) and
\(M-d\) lie in the domain of \(\Phi\). For fixed \(d\ge0\), convexity
makes \(\Phi(x)-\Phi(x-d)\) nondecreasing in \(x\). Applying Jensen's
inequality to \(\Phi(\mathcal S(Z))\) therefore gives
\[
 \begin{aligned}
 I(f(X);Y)&\le \Phi(a)-\Phi(a-d)\\
           &\le \Phi(M)-\Phi(M-d)
            \le \log 2-h_{\rm b}(p).
 \end{aligned}
\]
Equality in the last step forces \(d=M-\mathcal S(p)\).
Theorem~\ref{ts:theorem} now gives the necessary conditions.
Direct substitution shows that they suffice.
\end{proof}

\section{Reproducibility}\label{reproduction}

The source archive includes the inputs, code and instructions.
Paths in Appendices~\ref{sup:middle}--\ref{sup:near} are relative to
\texttt{anc/balanced/} and those in Appendix~\ref{ts:appendix} to
\texttt{anc/tsallis/}. The programs treat terminating decimals as exact
rationals and use interval arithmetic with outward
rounding~\cite[Chapters~2--5]{Moore2009}. Run both drivers from the
source root with Python assertions enabled.

\paragraph{The one-sided bound at balance.}
The code checks arbitrarily small positive influences in
Appendix~\ref{treeprefix}. The contact check in
Appendix~\ref{sup:contact} uses two finite tail tests, which the
argument extends to every higher Walsh degree.

\begin{table}[htbp]
\centering
\caption{Finite verification for Theorem~\ref{main}.}
\label{tab:verify}
\begin{tabularx}{\textwidth}{@{}l l >{\raggedright\arraybackslash}X@{}}
\toprule
Program & Appendix & Finite estimates \\
\midrule
\texttt{contact} & \ref{sup:contact} &
 Pointwise and spectral bounds at a zero.\\
\texttt{base} & \ref{stop} &
 Curvature, stopping rules and transfer.\\
\texttt{product} & \ref{product} and \ref{arith} &
 Two-point bound, cubic profile and product induction.\\
\texttt{near} & \ref{sup:near} &
 Differential bounds and four triangular grids.\\
\texttt{trees} & \ref{sup:cancel} and \ref{treeprefix} &
 Strict gain over all admissible transitions.\\
\bottomrule
\end{tabularx}
\end{table}

Table~\ref{tab:verify} lists the checks for
Proposition~\ref{inductive}, Lemmas~\ref{prod} and~\ref{contact:lemma},
and Proposition~\ref{near:result}. The certificates appear in
Proposition~\ref{trees:strict} and Lemmas~\ref{contact:finite}
and~\ref{near:certificate}.

On 64-bit little-endian Linux, use Python 3.11 or later and GNU C++20
with signed 128-bit integers and the undefined-behavior sanitizer.
The first command below checks inputs and interval joins, reconstructs
the transition cells and runs all five stages offline.

\paragraph{Tsallis mutual information.}
The second command runs five checks for Theorem~\ref{ts:theorem}
using only the Python standard library. Each driver verifies the
finite inequalities for its own theorem.
\begin{center}
\begin{tabular}{@{}l@{}}
\verb|python3 -B anc/balanced/verify.py --jobs 2|\\
\verb|python3 -B anc/tsallis/run.py --integrity|
\end{tabular}
\end{center}
For the second command, \verb|--cross| adds six Python checks and
\verb|--pair| checks the two-point estimate in C++20 on the four cells
of Appendix~\ref{ts:profiles}. Appendix~\ref{ts:checks} details the
arithmetic. The high-correlation case uses~\cite[Theorem~3.10]{jmw}.
For Appendix~\ref{sup:examples}, run \verb|python3 -B anc/majority.py|.

\paragraph{Partial formalization in Lean.}
As of 14 December 2026, the formalization in Lean~4.19.0~\cite{Lean4}
establishes Theorem~\ref{main}, including its equality cases, for
all \(\rho\in[0,1]\) when \(f\) depends on at most twelve coordinates
in any dimension. More generally, it suffices that a set of at most
twelve coordinates meets every \(A\) with \(\widehat g(A)\ne0\),
where \(g=2f-1\). For all balanced functions, Lean verifies the bound
when \(0\le\rho\le1/4\) or \(0<p\le(4473/100000)^2\).

Lean has verified 449 of the \(1{,}144\) cases in the induction step
of Appendix~\ref{treeprefix} (286 per noise band). The reduction
retains the other 695 cases as hypotheses. These counts refer only to
this step. The Lean development does not yet cover Theorems~\ref{main}
and~\ref{ts:theorem} or Corollary~\ref{cor:hellinger} in full generality.

The twelve-coordinate theorem and its local imports comprise
\(22{,}750\) modules with \(1{,}062{,}858\) lines.
An earlier inventory of the wider project counted \(64{,}671\) Lean
files and \(11{,}529{,}398\) lines. Both counts include generated
certificates, comments and blank lines, and exclude Mathlib.
The kernel check reused compiled dependencies. The proofs here do not
rely on Lean.

\section*{Acknowledgment}
The author used ChatGPT to explore proof strategies and to draft
and revise mathematical arguments in Sections~\ref{outline}--\ref{assembly}
and Appendices~\ref{sup:examples}--\ref{app:hellinger}.
ChatGPT also assisted with the exposition, the Python and C++
verification programs and the partial Lean formalization described
in Section~\ref{reproduction}. The author takes responsibility
for the statements, proofs, code and results.

\appendix

\section{Examples of posterior laws}\label{sup:examples}

The following examples distinguish the two labelled posterior moments
and illustrate what can be inferred from the first two moments alone.

\paragraph{A four-bit example with unequal moments.}
Use the alphabet \(\{0,1\}\) and divide the four bits into two pairs.
Set \(f=1\) if at least one pair is \(11\) or the input is \(0000\).
This gives \(f=1\) on \(4+4-1+1=8\) of the \(16\) inputs. For every
\(0<\rho<1\), this balanced function satisfies
\[
 \mathbb E\sqrt Z>\mathbb E\sqrt{1-Z}.
\]

Let \(i,j\) be the numbers of observed ones in the two pairs.
Each count takes the values \(0,1,2\) with probabilities
\((1,2,1)/4\), independently of the other count.
For a pair with \(i\) observed ones, the conditional probabilities of
the input pairs \(11\) and \(00\) are \(u_i=p^{2-i}q^i\) and
\(u_{2-i}\), respectively. Conditional independence gives
\[
 Z=u_i+u_j-u_iu_j+u_{2-i}u_{2-j}.
\]
Setting \(a=\rho^2\), \(b=\rho(1-\rho^2)\) and
\(c=\rho(1+\rho^2)/2\), substitution yields
\begin{equation}\label{four:matrix}
 \bigl(2Z-1\bigr)_{i,j=0}^2=
 \begin{pmatrix}
   a-b&-c&a\\
   -c&-a&c\\
   a&c&a+b
 \end{pmatrix}.
\end{equation}

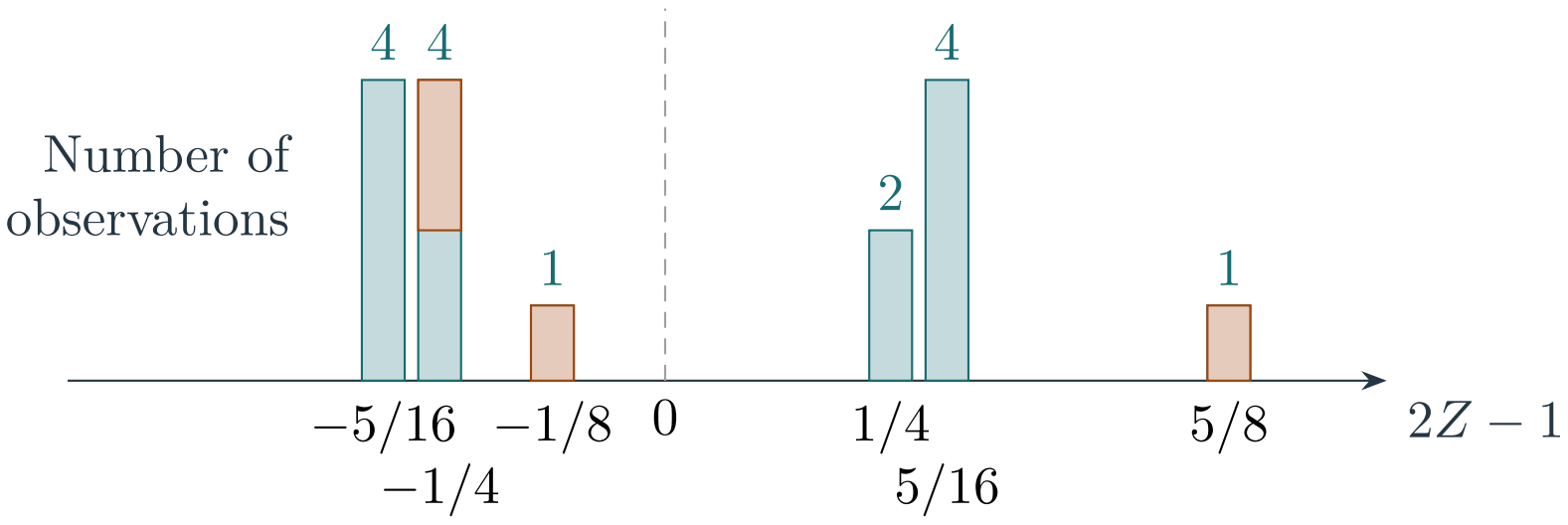
\begin{figure}[htbp]
\centering
\begin{tikzpicture}[x=.75cm,y=.50cm,>=Stealth,font=\small]
 \draw[->,navy] (-5.3,0)--(6.4,0) node[below right]{\(2Z-1\)};
 \draw[gray!75,densely dashed] (0,0)--(0,4.95);
 \foreach \i/\n/\lab in {-2.5/4/{-5/16},-2/4/{-1/4},-1/1/{-1/8},2/2/{1/4},2.5/4/{5/16},5/1/{5/8}}{
  \draw[fill=teal!25,draw=teal] (\i-.19,0) rectangle (\i+.19,\n);
  \node[above,teal] at (\i,\n) {\(\n\)};}
 \foreach \i/\lab in {-2.5/{-5/16},-1/{-1/8},2/{1/4},5/{5/8}}{
  \node[below] at (\i,0){\(\lab\)};}
 \foreach \i/\lab in {-2/{-1/4},2.5/{5/16}}{
  \node[below] at (\i,-.83){\(\lab\)};}
 \node[below] at (0,0){\(0\)};
 \draw[fill=ochre!28,draw=ochre] (-2.19,2) rectangle (-1.81,4);
 \draw[fill=ochre!28,draw=ochre] (-1.19,0) rectangle (-.81,1);
 \draw[fill=ochre!28,draw=ochre] (4.81,0) rectangle (5.19,1);
 \node[align=right,anchor=east,navy] at (-3.15,2.6){Number of\\observations};
\end{tikzpicture}
\caption{The four-bit example at \(p=1/4\). Each of the \(16\) observations
has the same probability. Pairing equal magnitudes of opposite sign
leaves the four highlighted observations. One at \(5/8\) balances
two at \(-1/4\) and one at \(-1/8\) in the first moment. Their
contributions to the difference of the square roots do not cancel.}\label{fig:labels}
\end{figure}

Figure~\ref{fig:labels} illustrates the cancellation at \(p=1/4\).
To determine the sign for every \(0<\rho<1\), let \(H(t)=\sqrt{1+t}-\sqrt{1-t}\).
Since \(H\) is odd, the entries \(\pm c\) in~\eqref{four:matrix}
cancel in the weighted sum. The two off-diagonal entries labelled
\(a\) have combined weight \(2/16\), and the central entry labelled
\(-a\) has weight \(4/16\). These weights refer to positions, even
when different entries coincide. Consequently
\[
\begin{aligned}
 16\sqrt2\, A_\rho(f)
 &=H(a+b)+H(a-b)-2H(a)\\
 &=\int_0^b \bigl[H'(a+s)-H'(a-s)\bigr]\,ds>0.
\end{aligned}
\]
Indeed \(a,b>0\), \(1-a-b=(1-\rho)(1-\rho^2)>0\), and
\(H'(t)=\tfrac12((1+t)^{-1/2}+(1-t)^{-1/2})\) is even and strictly
increasing in \(|t|\). For \(0<s\le b\), we have \(|a+s|>|a-s|\), so the integrand is
strictly positive.

\subsection{Why the distribution of the posterior matters}\label{motivation}
\begin{figure}[ht]
\centering
\begin{tikzpicture}[x=10.3cm,y=3.85cm,font=\small,>=Stealth]
 \draw[->,gray] (-.018,0)--(1.065,0) node[below,black] {\(z\)};
 \draw[->,gray] (0,-.025)--(0,1.08) node[above,black]{\(\sqrt z\)};
 \draw[navy,line width=.85pt,domain=0:1,samples=90,variable=\t] plot ({\t*\t},{\t});
 \draw[gray,dotted] (.5,0)--(.5,.707107);
 \foreach \j/\v in {.1/{p},.18/{2pq},.9/{q}}{
  \draw[gray!75,densely dotted] (\j,0)--(\j,{sqrt(\j)});
  \node[below] at (\j,0) {\(\v\)};}
 \draw[gray!75,densely dotted] (.82,0)--(.82,{sqrt(.82)});
 \node[below,xshift=-6pt] at (.82,0) {\(1-2pq\)};
 \node[below] at (.5,0) {\(1/2\)};
 \node[below] at (0,0) {\(0\)};
 \node[below] at (1,0) {\(1\)};
 \draw[teal,line width=1pt] (.1,{sqrt(.1)})--(.9,{sqrt(.9)}) coordinate[pos=.5] (a);
 \draw[ochre,dashed,line width=1pt] (.18,{sqrt(.18)})--(.82,{sqrt(.82)}) coordinate[pos=.5] (b);
 \foreach \j in {.1,.9}{\fill[teal] (\j,{sqrt(\j)}) circle (1.8pt);}
 \foreach \j in {.18,.82}{\fill[ochre] (\j,{sqrt(\j)}) ++(-1.5pt,-1.5pt) rectangle ++(3pt,3pt);}
 \fill[teal] (a) circle (2pt);
 \fill[ochre] (b) ++(-1.8pt,-1.8pt) rectangle ++(3.6pt,3.6pt);
 \draw[teal] (a)--(.59,.40)--(.63,.40) node[right]{Dictator};
 \draw[ochre] (b)--(.4,.93)--(.36,.93) node[left]{Two-bit parity};
\end{tikzpicture}
\caption{Posterior probabilities for \(p=1/10\). Each chord joins the
two possible posterior values on the graph of the square root. The
height of its midpoint is the expected square root.}
\label{fig:posterior}
\end{figure}
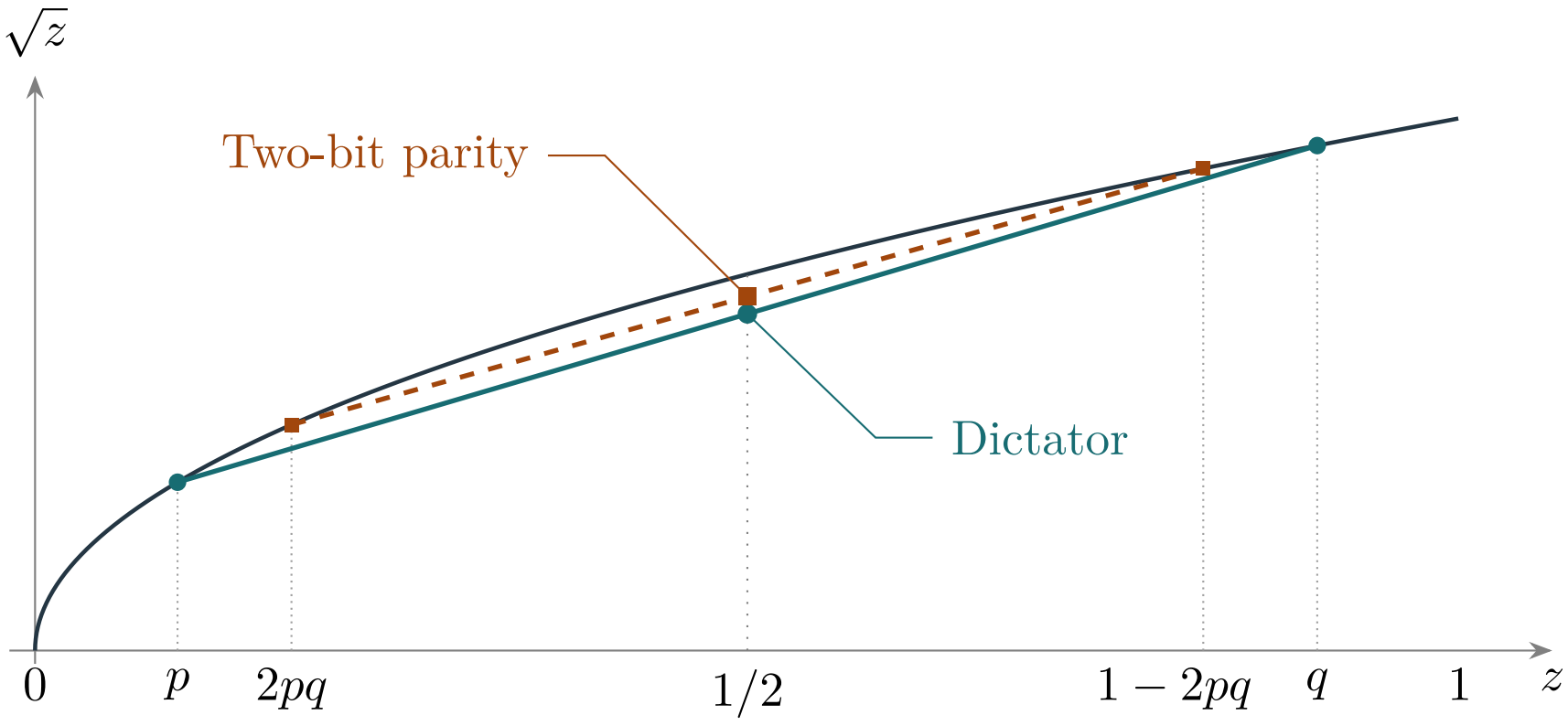

Consider the two-bit parity function
\(f(x)=(1+x_1x_2)/2\). An error in the parity occurs if exactly one
of the two input bits is flipped. Thus \(Z\) takes the values \(2pq\)
and \(1-2pq\), which lie strictly between \(p\) and \(q\) at interior
correlations. The parity and dictator posterior laws both have mean \(1/2\). The chord of \(\sqrt z\)
over the shorter interval therefore has a higher midpoint
(Figure~\ref{fig:posterior}). For other events, \(Z\) can take values outside
\([p,q]\). For example, for majority on three bits the posterior at
\((-1,-1,-1)\) is \(3p^2-2p^3<p\) when \(0<p<1/2\). A comparison
based only on the range of the posterior would therefore fail.

Among arbitrary laws on \([0,1]\), the first two moments do not determine the direction of the
square-root comparison. Take \(p=1/4\) and a random variable \(R\) with probabilities \(1/5,4/5\) at \(0,5/8\). It has
the same first and second moments as the posterior for a dictator, yet
\[
 \mathbb E R=\tfrac12,\qquad \mathbb E R^2=\tfrac5{16},\qquad
 \mathbb E\sqrt R=\sqrt{2/5}<\frac{1+\sqrt3}{4}.
\]
Mixing this law with a sufficiently small mass at \(1/2\) even makes
the second moment strictly smaller while preserving the last strict
inequality. At an interior noise level every input word has positive likelihood
given every output. A nonempty event therefore has positive posterior
everywhere, which rules out both laws. The proof uses additional
structure from the channel by conditioning on one input coordinate at a time.

\subsection{A majority counterexample at higher orders}
\label{app:majority-threshold}

Barnes and \"Ozg\"ur~\cite[Section~IV]{BarnesOzgur} analyze the
real-order moment gap for three-bit majority. To certify a crossing
near the upper bound reported in~\cite[Figure~1]{jmw}, take
\(f(x)=\mathbf 1_{\{x_1+x_2+x_3>0\}}\) and fix the rational
correlation \(\rho_0=0.49870052\). The signed majority has Walsh
expansion \(2f-1=(x_1+x_2+x_3-x_1x_2x_3)/2\). It follows that
the posterior takes values \(A,B,1-B,1-A\) with probabilities
\(1/8,3/8,3/8,1/8\), where
\[
 A=\frac{2+3\rho_0-\rho_0^3}{4},
 \qquad B=\frac{2+\rho_0+\rho_0^3}{4}.
\]
Write \(p=(1-\rho_0)/2\), \(q=1-p\), and set
\[
 u=\frac Aq,\qquad v=\frac Bq,\qquad
 w=\frac{1-B}q,\qquad z=\frac{1-A}q,\qquad t=\frac pq.
\]
Multiplying the majority-minus-dictator moment gap by \(8/q^\alpha\)
gives
\begin{equation}\label{eq:majority-crossing}
 H(\alpha)=u^\alpha+3v^\alpha+3w^\alpha+z^\alpha-4-4t^\alpha.
\end{equation}

The function \(H\) is strictly increasing on \([9,\infty)\).
Indeed, \(u>1\), while \(0<v,w,z,t<1\). Since
\(\log x\ge 1-1/x\) for \(x>0\), for every \(\alpha\ge9\) we have
\[
 H'(\alpha)\ge
 u^8(u-1)-3v^8(1-v)-3w^8(1-w)-z^8(1-z)>\frac9{50}.
\]
Here the term \(-4t^\alpha\log t\) is positive, and the other
terms have been bounded using \(x^\alpha\log x\ge x^{\alpha-1}(x-1)\).
The last comparison uses only the rational bases above. Exact
rational arithmetic also gives \(H(9)<0<H(10)\).
There is thus a unique crossing \(\alpha_{\rm maj}\in(9,10)\).
At the crossing the moments are equal, and at every real
\(\alpha>\alpha_{\rm maj}\) majority has the larger moment.

For the decimal location, directed rational bounds give
\[
 \begin{aligned}
 H(9.8613499466534)&\in(-1.3,-1.2)\cdot10^{-15},\\
 H(9.8613499466535)&\in(2.5,2.6)\cdot10^{-14}.
 \end{aligned}
\]
These bounds can be obtained by writing \(\eta=(x-1)/(x+1)\)
for each base \(x\) in \eqref{eq:majority-crossing}. Sum
\(2\sum_{j=0}^{63}\eta^{2j+1}/(2j+1)\) for \(\log x\) with
error at most \(2|\eta|^{129}/[129(1-\eta^2)]\).
For each endpoint of the resulting interval for
\(\alpha\log(x)/16\), sum the exponential series through degree
40 with error at most \(3/41!\). All the arguments have absolute
value below one. Raise the positive endpoints to the sixteenth
power to enclose \(x^\alpha\). Rounding outward on the
\(10^{-40}\) grid at these steps suffices for the displayed signs.
The script \texttt{anc/majority.py} verifies both enclosures,
the derivative bound, the signs at nine and ten, and the histogram
in Figure~\ref{fig:labels} using rational arithmetic.

\section{The intermediate-correlation certificates}\label{sup:middle}

Proposition~\ref{inductive} uses two stopping rules and a strict
transition inequality. We first establish the stopping rules and the
product bound of Lemma~\ref{prod}. The final two parts factor the
transition from Section~\ref{middle} and verify it on the full
admissible domain.

\subsection{Two stopping criteria for the induction}\label{stop}
Proposition~\ref{inductive} uses two stopping criteria. If at most
seven coordinates are active, we can enumerate the sorted indicators and
bound the cost of each over a whole noise band. If
\(-.83\le m\le-.635\), the lower restriction can leave the allowed
mean range. Here we first prove an auxiliary inequality by induction
over all means, then transfer its bound to \(P_m\) on the required
interval.

\subsubsection{Bernstein certificates and the low-dimensional cases}\label{bern}
\paragraph{Polynomial bounds.}
We use Bernstein coefficients to enclose polynomial ranges on
rectangles~\cite{Garloff1986}.
The code \texttt{base/check.py} manipulates bivariate polynomials over
\(\mathbb Q\). On a rectangle, rescale the two coordinates separately to
\([0,1]\) and use tensor products of the Bernstein basis functions
\[
 B_{i,n}(t)=\binom ni t^i(1-t)^{n-i}\qquad (0\le i\le n).
\]
For instance, the coefficient of \(B_{i,n}\) in the expansion of
\((a+(b-a)t)^j\), \(j\le n\), is
\[
 \sum_{k=0}^j\frac{\binom ik\binom{n-i}{j-k}}{\binom nj}a^{j-k}b^k.
\]
Indeed, write each linear factor as \(a(1-t)+bt\), multiply by
\(((1-t)+t)^{n-j}\), and group terms by the number of factors \(t\).
This initially gives the weight
\(\binom jk\binom{n-j}{i-k}/\binom ni\), which equals the displayed
weight by cancellation. Impossible binomial coefficients vanish. The
basis functions are nonnegative and sum to one, so the value at any point
is a convex combination of the coefficients. Positive coefficients
therefore certify strict positivity. When necessary the program bisects
the rectangle in alternating directions. Averaging adjacent coefficients
successively gives the Bernstein coefficients on the two halves by the
binomial expansion (de Casteljau subdivision). A common positive factor
is cleared at each step.

The test \texttt{polynomial} proves \(P'_m-rP''_m>0\) using
\[
 \kappa+\sum_{i,j\ge1} j(2-j)a_{ij}m^ir^{j-1},\qquad \kappa=1/h,
\]
using the lower bound on \(\kappa\) at the right endpoint of the
noise interval. Indeed, \(h\) increases with \(p<1/2\), so
\(\kappa=1/h\) decreases. The verifier encloses the two endpoint
values of \(\kappa\) using integer square roots on a grid of mesh
\(10^{-23}\).

\paragraph{Enumeration in seven dimensions.}
After sorting by Lemma~\ref{sort}, append inactive coordinates until
there are seven coordinates. Identify a word with the set of its positive
coordinates. Call a word \emph{accepted} if the indicator is one there.
Adding a positive sign or moving one to a vacant earlier position gives
a word that must also be accepted. Call each word obtained
by one such operation a successor. Process words in decreasing order of the weight in
Lemma~\ref{sort}. If any successor was rejected, reject this
word. Otherwise try both choices. All successors have higher weight, so
these decisions enumerate each admissible set exactly once, as
implemented in \texttt{base/seven.cpp}.
The enumeration gives \(44\,315\) sets. The zero function lies outside the allowed range.
The one function and \(f(x)=(1+x_1)/2\), the only increasing shifted
dictator, were treated directly in Section~\ref{middle}.
Of the remaining sets, \(34\) have signed mean below \(-.83\).
The program checks all \(44\,278\) admissible sets that remain on
each of the four noise intervals.

\paragraph{Bounds on a noise interval.}
A table with \(j\) ones has \(m=(j-64)/64\). At a fixed observation
let \(c_i\) count the accepted words at Hamming distance \(i\). Every
such word has conditional probability \(p^i(1-p)^{7-i}\), so
\(U=T_\rho f=\sum_i c_i p^i(1-p)^{7-i}\) there. On \(p\in[l,u]\)
compute \(d_i\le l^i(1-u)^{7-i}\) by multiplication rounded down.
Counting accepted and rejected words separately gives
\[
 \sum_i\left(\binom7i-c_i\right)d_i\le1-U\le1-\sum_i c_i d_i.
\]
The two endpoints give an outward enclosure of \(r=\sqrt{1-U}\). Equal histograms have identical posteriors and are grouped with multiplicity. Write
\[
 P_m(r)=\beta(m)+r(1-r)(\kappa+W(m,r)),\qquad
 W(m,r)=\sum_{i=1}^7 m^i\sum_{j=0}^7 r^j\sum_{k=1}^{j+1}a_{ik}.
\]
This follows by telescoping, since \(\sum_{j\ge1}a_{ij}=0\).
Since \(r(1-r)\ge0\), replacing \(\kappa\) by its smallest value
\(\kappa(u)\) gives a lower bound. At that exact value the curvature
test above ensures concavity of \(r(1-r)(\kappa(u)+W(m,r))\) in
\(r^2\). Its minimum over the enclosure occurs at an endpoint. Its
values at \(0,1\) are both zero, so it is nonnegative throughout
\([0,1]\). These conclusions concern the polynomial before rounding its
coefficients.
For the evaluation, bound \(2h(u)=\sqrt u+\sqrt{1-u}-1\) above by
first rounding \(u,1-u\) up to multiples of \(2^{-48}\), adding one
unit also at exact grid points. Take the square roots, round them up
by the same rule and subtract one from their sum. Divide 2 by this
positive upper bound and round down to bound \(\kappa(u)\) from below.
The program \texttt{base/seven.cpp} rounds \(\beta\) and the eight power
coefficients of \(W(m,\cdot)\) down to \(2^{-48}\mathbb Z\). Horner
evaluation at either enclosed endpoint rounds down, which preserves
the lower bound even for negative coefficients since \(r\ge0\). If
the computed lower bound on \(\kappa+W\) is negative, the preceding
nonnegativity argument permits using zero for the radial term.
Otherwise the program multiplies by a lower bound on \(r(1-r)\).
The \(128\) observations have equal probability, so a positive total
lower bound after adding \(128\beta\) proves strict positivity of
the expectation. For \(33\le j\le95\) the program also requires the average to exceed the entry in the last column of Table~\ref{bands} divided by \(4096\). This extra margin is unused in the qualitative proof.
At \(j=32,96\) the threshold is zero. If a test is inconclusive, bisect in \(p\) and require success on both closed halves.
The four boundary counts \(j=32,33,95,96\) are respectively \(218,238,238,218\).

\subsubsection{An auxiliary estimate at all means}
For the second stopping criterion we need a lower bound that remains
valid even when a restriction has signed mean below \(-.83\).
Write \(\tau=4h\). The leading term of \(P_m\) is \(K(u)/\tau\),
where \(r=\sqrt{1-u}\) and \(K(u)=4r(1-r)\). Mixing the two child
posteriors increases the average of this concave kernel. To use that
gain at unequal child means we introduce a correction built from
\(w^{3/2}\), where \(w=1-r\). Near \(w=0\) we replace the power by
a quadratic to keep its second derivative in \(w\) bounded. With
\(f_c=b^3/4\) and \(N=1-f_c\), put
\[
 F_b(u)=\frac1N\begin{cases}3w^2/(4b)&w\le b^2,\\w^{3/2}-f_c&w\ge b^2,\end{cases}
 \qquad R(u)=u-F_b(u)-\beta_0 K(u),\quad \beta_0=3/8.
\]
The values and first derivatives of the two expressions for \(F_b\)
agree at \(w=b^2\), and \(F_b(0)=0,\ F_b(1)=1\). Use the following
parameters, one row per band in the order of Table~\ref{bands}.
\[
\begin{array}{c|ccccc|c}
 &b&\ell&\alpha&\Lambda&\mu_0&[\tau_0,\tau_1]\\\hline
 1&.30&3.4&.77&.93&.848&[.087,.137]\\
 2&.30&3.4&.75&.95&.880&[.136,.212]\\
 3&.30&3.4&.73&1&.920&[.211,.292]\\
 4&.35&3.0&.71&1&.960&[.291,.397]
\end{array}
\]
For each row \(H\) is the degree-ten polynomial whose ascending coefficients are the last eleven integers of the corresponding row of \texttt{heights} in \texttt{base/check.py}, divided by \(10^7\). Its endpoint values are zero. We verify \(H>0\) on \([-.83,-.635]\) by Section~\ref{bern}. The same code verifies the indicated outer intervals for \(\tau\).
\begin{lemma}\label{height}
For every increasing Boolean function, with posterior \(U\) and signed mean \(m\),
\[
 Y-tV\ge H(m),\qquad Y=\mathbb E K(U)/\tau,\quad V=\mathbb E R(U)/\tau,\quad t=\ell\tau m.
\]
\end{lemma}

\paragraph{Gain from mixing two posteriors.}
For any real-valued function \(L\) on \([0,1]\), denote by \(D_L\)
the change of its average when we apply the binary channel to the two
arguments. In this subsection this means
\[
 D_L=\tfrac12\big(L(qu+pv)+L(pu+qv)-L(u)-L(v)\big),\qquad 0\le u\le v\le1.
\]
Concavity gives \(D_L\ge0\) by averaging the two Jensen inequalities.
For \(K\) we need to control how far apart the two posteriors are as
measured by \(F(u)=w^{3/2}\). The required estimate is
\begin{equation}\label{contrastK}
 D_K\big((1-\alpha)K(u)+\alpha K(v)+\Lambda D_K\big)
 \ge \mu_0\tau^2(F(v)-F(u))^2.
\end{equation}
Equality is immediate for \(u=v\). Otherwise put
\[
 a=\sqrt{1-u},\quad z=\sqrt{1-v}/a,\quad
 k=\sqrt{(1-a)/(1-az)},\quad A=\sqrt{q+pz^2},\quad B_1=\sqrt{p+qz^2}.
\]
Two rationalizations give
\[
 G_0=\frac{A+B_1-1-z}{(1-z)^2}
 =\frac{2pq(1+z)^2}{(AB_1+z)(A+B_1+1+z)},\quad
 Z=\frac{8G_0}{\tau^2},\quad \eta=\Lambda(1-z)G_0/2.
\]
Here \(D_K=2aG_0(1-z)^2\) and \(a(1-z)=(1-az)(1-k^2)\). Also
\(F(v)-F(u)=(1-az)^{3/2}(1-k^3)\). Substituting and canceling common
factors, using
\((1-k^3)^2/(1-k^2)^2=1+k^2+k^2/(1+k)^2\), gives the following
ratio of the left side of \eqref{contrastK} to
\(\tau^2(F(v)-F(u))^2\).
\[
 \frac{Z(\alpha z+\eta+(1-\alpha-z\eta)k^2)}{1+k^2+k^2/(1+k)^2}.
\]
The routine \texttt{contrast} in \texttt{base/stop.cpp} covers \(0\le z\le1\) and the given \(p\)-band. It encloses \(Z\) using
\(\tau^2=4p(1-\sqrt p/(1+\sqrt q))^2\).
For fixed \(z,k\), the coefficient of \(\eta\) contains the
nonnegative factor \(1-zk^2\), so its lower endpoint suffices.
On each box the resulting numerator is bounded below by
\(d+e k^2\) with \(d>0,e\ge0\). The remaining minimization over
\(0\le k\le1\) is analytic. The derivative of the resulting quotient is
\[
 \frac{2k(1+k)}{(1+k+k^2)^3}\big((2e-d)k+e-2d\big).
\]
For \(e\le d\) the factor in parentheses is nonpositive at both
endpoints and the minimum occurs at \(k=1\). For \(e\ge2d\) it is
nonnegative and the minimum occurs at \(k=0\). Otherwise the minimum
occurs at \(k=(2d-e)/(2e-d)\). The corresponding values are
\(4(d+e)/9,\ d,\ (d+e)^3/[9(d^2-de+e^2)]\), respectively.
The routine checks a strict lower bound \(\mu_0\) in each case by
multiplication, splitting the box if needed. This proves \eqref{contrastK}.

On the smoothed piece, \(w/b\le\sqrt w\). Thus
\(0\le F_b'\le F'/N\) on \(0<u<1\), with equality in the upper
bound outside that piece. By integration and continuity at the
endpoints, \eqref{contrastK} holds for \(F_b\) with \(\mu=\mu_0N^2\).
We also have
\[
 0\le R\le B K,\qquad 0\le D_R\le C D_K,\qquad
 B=1/8,\quad C=3/(8bN)-3/8 .
\]
Indeed \(R=(w+w^2)/2-F_b\) and \(K''(u)=-1/r^3\). The ratio
\(R''/K''\) equals \(C\) on the first piece and
\(3(\sqrt w+1/\sqrt w)/(16N)-3/8\) on the second. On the latter piece
\(b\le\sqrt w\le1\), so the ratio lies in \([0,C]\). The first
derivatives match at the join. Thus \(R\) and \(CK-R\) are concave
with zero endpoints, giving \(R\ge0\) and the bounds on \(D_R\).
The sharper pointwise upper bound \(R\le BK\) is equivalent to
\(F_b\ge w^2\). On the second piece this follows from
\(4y^3\ge b^3(1+y+y^2+y^3)\) for \(b\le y=\sqrt w\le1\), and on
the first from \(3\ge4bN\).

\begin{proof}[Proof of Lemma~\ref{height}]
Induct on the ambient dimension. Suppose that at least five coordinates are
active and split on a coordinate of smallest positive influence \(x\). Write
\(U_-\le U_+\) for the posterior probabilities of the two restrictions given the same output on the remaining coordinates.
Their mean difference is \(x\). Put
\[
 \Delta=Y-(Y_-+Y_+)/2,\qquad \delta=V-(V_-+V_+)/2.
\]
These are respectively \(\mathbb E D_K/\tau\) and \(\mathbb E D_R/\tau\)
for the pair \(U_-,U_+\). In particular, \(0\le\delta\le C\Delta\).

\emph{From pointwise to averaged gains.}
Apply \eqref{contrastK} with \(F_b,\mu\) in place of \(F,\mu_0\) and
set \(B_*=(1-\alpha)K(U_-)+\alpha K(U_+)\). Taking square roots,
averaging, and then applying Cauchy--Schwarz gives
\[
 \sqrt\mu\,\tau\,\mathbb E[F_b(U_+)-F_b(U_-)]
 \le \mathbb E\sqrt{D_K(B_*+\Lambda D_K)}
 \le \sqrt{(\mathbb E D_K)\,\mathbb E(B_*+\Lambda D_K)} .
\]
The left side is nonnegative because \(F_b\) is increasing and
\(U_-\le U_+\). Express the difference using
\(F_b(u)=u-\beta_0 K(u)-R(u)\) and the identity
\(\mathbb E(U_+-U_-)=x\). Squaring and dividing by \(\tau^2\) gives
\[
 \Delta(Q+\Lambda\Delta)\ge\mu v^2,\quad Q=(1-\alpha)Y_-+\alpha Y_+,\quad
 v=x-\tau\beta_0(Y_+-Y_-)-\tau(V_+-V_-).
\]
\emph{A linear lower bound by projection.}
For any nonnegative \(\Delta,Q\) satisfying this quadratic inequality,
completing the square gives
\[
 (Q+2\Lambda\Delta)^2\ge Q^2+4\Lambda\mu v^2.
\]
For \(0\le u_0\le1\) the projection of
\((Q,2\sqrt{\Lambda\mu}\,v)\) onto the unit vector
\((\sqrt{1-u_0^2},u_0)\) is at most its norm. Rearranging gives
\[
 \Delta\ge\sqrt{\mu/\Lambda}\,u_0 v-\frac{1-\sqrt{1-u_0^2}}{2\Lambda}Q.
\]
The projection parameter can now be chosen so that the child
coefficients match the induction hypothesis to first order in \(x\).
Specifically, choose
\[
 d=1-C\max(t,0),\quad a=\frac{\ell}{2(1+\beta_0t)},\quad
 u_0=\frac{ax}{d}\sqrt{\frac{\Lambda}{\mu}},\qquad
 K_0=\frac{a^2}{2d\mu(1+\sqrt{1-u_0^2})}.
\]
We check feasibility below. Set \(t_\pm=t\pm\ell\tau x\), \(\alpha_+=\alpha,\ \alpha_-=1-\alpha\).
Using \(\Delta-t\delta\ge d\Delta\) gives
\[
 Y-tV\ge ax^2+\sum_{\pm}(A_\pm Y_\pm+E_\pm V_\pm),\qquad
 A_\pm=\tfrac12\mp ax\tau\beta_0-K_0\alpha_\pm x^2,\quad E_\pm=-t/2\mp ax\tau.
\]
Regroup each summand as \(A_\pm(Y_\pm-t_\pm V_\pm)+(A_\pm t_\pm+E_\pm)V_\pm\).
The terms linear in \(x\) in the last coefficient vanish because
\(a(1+\beta_0t)=\ell/2\). The remaining coefficient is
\(-x^2(a\beta_0\ell\tau^2+K_0\alpha_\pm t_\pm)\).
Replace \(t_\pm\) in this coefficient by \(\max(t_\pm,0)\).
The coefficient decreases and \(V_\pm\ge0\), so this gives a lower
bound. The new coefficient is nonpositive. The pointwise bound
\(R\le BK\) gives \(V_\pm\le BY_\pm\), hence
\(V_\pm\le B(Y_\pm-t_\pm V_\pm)/(1-Bt_\pm)\) whenever the
denominator is positive, as verified below. Substitution yields
\begin{align*}
 Y-tV&\ge ax^2+\sum_{\pm}\omega_\pm(Y_\pm-t_\pm V_\pm),\\
 \omega_\pm&=\tfrac12\mp ax\tau\beta_0-c_\pm x^2,\qquad
 c_\pm=K_0\alpha_\pm+
 \frac{B(a\beta_0\ell\tau^2+K_0\alpha_\pm\max(t_\pm,0))}{1-Bt_\pm}.
\end{align*}
This calculation also covers \(Y_\pm=0\) since then \(V_\pm=0\).

\emph{Verifying the scalar recurrence.}
Lemma~\ref{cap} gives \(x\le C_5(m)\), the minimum of
\(2z,6z/5+1/40,2z/5+7/40\) with \(z=(1-|m|)/2\). The routine
\texttt{recurrence} covers \([-1,1]\times[0,3/8]\times[\tau_0,\tau_1]\)
by \(128\cdot12\) initial boxes, restricting the range of \(x\)
using this minimum. It verifies positive denominators,
\(0\le u_0<1,\ \omega_\pm\ge0\), and
\[
 a+E_H-2a\tau\beta_0 D_H-c_+H(m+x)-c_-H(m-x)>0.
\]
Here \(M_H=(H(m+x)+H(m-x))/2,\ D_H=(H(m+x)-H(m-x))/(2x)\), and \(E_H=(M_H-H(m))/x^2\).
They extend polynomially to \(x=0\). In Horner evaluation the step \(P(y)\mapsto yP(y)+b_0\) sends
\((M,D,E)\) to \((mM+x^2D+b_0,mD+M,mE+D)\).
Multiplying the verified inequality by \(x^2\) proves
\(ax^2+\sum_\pm\omega_\pm H(m\pm x)\ge H(m)\). Since
\(t_\pm=\ell\tau(m\pm x)\), the inductive bounds on
\(Y_\pm-t_\pm V_\pm\) now imply the result.

\emph{Base cases.}
For at most four active variables, pad to four. The routine
\texttt{enumerate4} tests all \(2^{16}-2\) nonconstant truth tables
and retains exactly the 166 increasing ones by testing all edges.
For each table, \texttt{four} encloses \(U\) and \(1-U\) by Hamming
counts on each interval of \(p\). It uses \(r=\sqrt{1-U}\),
\(w=U/(1+r)\), the monotone endpoint bounds for \(F_b\) (both
expressions if the join is uncertain), and \(0\le R\le K/8\).
It sums the resulting lower bounds for \(K/\tau-\ell m R\),
bisecting until each average exceeds \(H(m)\). Both constants
give zero on either side. This completes the induction.
\end{proof}

\subsubsection{Transfer to the range of negative means}
To use Lemma~\ref{height}, factor \(r(1-r)\) out of the correction
\(R\), as we did for \(P_m-\beta(m)\) in Section~\ref{bern}.
For \(0<r<1\), put \(J=R(u)/(r(1-r))\).
Cancellation gives the following formulas, which also define the two endpoint limits.
\[
 J=\begin{cases}
 (1-3(1-r)/(4bN))/r-1/2,&r\ge1-b^2,\\[2pt]
 (1/(1+y)+f_c/y^2)/N-1/2,&y=\sqrt{1-r}\ge b.
 \end{cases}
\]
With \(\tau=4h\) and \(t=\ell\tau m\), Lemma~\ref{height}
now reads \(\mathbb E r(1-r)(\kappa-\ell mJ)\ge H(m)\). To
obtain a lower bound on the expectation of \(P_m\), we compare its
radial factor \(\kappa+W\) with \(\kappa-\ell mJ\).
On \(-.83\le m\le-.635\) the routine \texttt{polynomial} verifies
\begin{equation}\label{transferK}
 (\kappa+W)H+\beta(m)(\kappa-\ell m J)>0.
\end{equation}
The left side is affine in \(\kappa\), so it suffices to check both
endpoints of its enclosure. On the first piece clear the denominator
by multiplying by \(4bNr\). On the second, substitute \(r=1-y^2\)
and multiply by \(N(1+y)y^2\). Both factors are strictly positive.
The two endpoints and two pieces give four polynomial tests of the
type in Section~\ref{bern}.
If \(\beta(m)\ge0\), concavity and the two endpoint values
\(P_m(0)=P_m(1)=\beta(m)\) give the desired inequality. Otherwise
multiply \eqref{transferK} by \(r(1-r)\) and average. Since
\(-\beta(m)>0\), the bound from Lemma~\ref{height} gives
\[
 \begin{aligned}
 H(m)\,\mathbb E\big[r(1-r)(\kappa+W)\big]
 &\ge -\beta(m)\,\mathbb E\big[r(1-r)(\kappa-\ell mJ)\big]\\
 &\ge -\beta(m)H(m).
 \end{aligned}
\]
Dividing by \(H(m)>0\) gives \(\mathbb E P_m(r)\ge0\), as required.

\subsection{A product bound for the two output probabilities}\label{product}
Lemma~\ref{prod} bounds the geometric mean of two expectations, one for
each output label. The proof uses the kernel \(G\) of Javanmard, Mirrokni
and Woodruff and adapts their geometric-mean induction~\cite[Theorem~4.23]{jmw}
to the cubic profile \(S\) of Section~\ref{middle}. The induction must
account for the change in both expectations when a single input sign is
observed. We first bound this change for two fixed posterior probabilities.
We then average over the other coordinates and combine the bounds for the two
labels by Cauchy--Schwarz. What remains is an inequality for \(S\) at the
parent mean and the two child means.

Throughout this section write
\(\tau=b(p)=4h\), \(L=.672\), and \(F(y)=y-G(y)/(4L)\).

\subsubsection{A concave kernel and a two-point inequality}
We need strict concavity of \(G\) and monotonicity of \(F\). A common
parametrization of the two square roots reduces both properties to signs
of polynomials. For \(v>0\) let
\[
 D=1+2v+2v^2,\quad E=D-1,\quad H=4v,\quad y=(E/D)^2.
\]
Then \(y\) increases from 0 to 1, \(\sqrt{1-y}=(1+2v)/D\), and \(b(y)=H/D\). Put
\begin{align*}
 P&=1000D^3+672HD^2-174H^2D+197H^3,\\
 A&=H\{P+1000D(2E^2-D^2)\},\qquad B=DP,\\
 N_0&=D(A'B-AB'),\qquad M_0=P^2ED'.
\end{align*}
Then \(G=A/B\) and, since \(dy/dv=2ED'/D^3>0\),
\(G'(y)=N_0/(2M_0)\), where polynomial primes are in \(v\).
The routine \texttt{curvature} in \texttt{product/check.py} expands
\(P\) and \(M_0'N_0-M_0N_0'\). The first has positive coefficients
and the second has nonnegative coefficients, of which 29 are positive.
Thus \(M_0>0\) and \(G''(y)<0\). Since \(G(0)=G(1)=0\), this proves
\(G\ge0\). Also \(G'(0+)=4L\) by the formula for \(N\) below, so
\(F'(y)=1-G'(y)/(4L)\ge0\) in the interior.

For \(0\le u\le v\le1\), set \(\delta=v-u\) and
\[
 D_G=\tfrac12\{G(u+p\delta)+G(v-p\delta)-G(u)-G(v)\},\quad
 B_G=(1-\alpha)G(u)+\alpha G(v).
\]
Here \(D_G\) is the gain from mixing the two posterior values through
one binary channel use. The weighted average \(B_G\) keeps track of
their orientation. As in \eqref{contrastK}, we need a lower bound in
terms of the change in the increasing function \(F\). We use the
form of the two-point estimate in~\cite[Theorem~4.20]{jmw}.
The eight intervals and constants below differ from the nineteen
in that theorem, so we verify the estimate here. Specifically,
\begin{equation}\label{pair}
 D_G(B_G+\Lambda D_G)\ge\mu\tau^2(F(v)-F(u))^2 .
\end{equation}
Each row gives constants for which \eqref{pair} holds on the indicated
closed interval of \(p\). Multiply the first column by \(10^{-3}\) and the
remaining entries by \(10^{-4}\). The last two columns enclose \(\tau\)
throughout the interval, by monotonicity and the two endpoint checks.
\[
\begin{array}{c|rrr|rr}
10^3p&\alpha&\mu&\Lambda&\tau_0&\tau_1\\\hline
{}[2,5]&7600&8380&8950&870&1365\\
{}[5,12]&7250&8570&9700&1360&2075\\
{}[12,20]&7150&8840&9900&2060&2635\\
{}[20,28]&7000&9100&9800&2620&3065\\
{}[28,37]&6800&9280&9900&3050&3475\\
{}[37,42]&6800&9410&9900&3470&3680\\
{}[42,46]&6800&9540&9900&3660&3835\\
{}[46,50]&6800&9650&9900&3820&3967
\end{array}
\]
For \(\delta=0\) both sides vanish. For \(\delta>0\) let \(K=4pq/\tau^2=(1+\sqrt p+\sqrt q)^2/4\).
A direct interval evaluation of \eqref{pair} would have to resolve a
quantity that vanishes on the diagonal \(u=v\). Moreover, derivatives
of \(G\) with respect to the probability can be singular near the
endpoints. To remove both difficulties, introduce the functions
\begin{align*}
 T(x)&=2\left(1-\frac{x}{1+\sqrt{1-x^2}}\right),\\
 N(x)&=\frac{T(x)(2x+T(x)\lambda_0(xT(x)))}{1+xT(x)\lambda_0(xT(x))},
 &M(x)&=N(x)+\frac4{1+\sqrt{1-x^2}} .
\end{align*}
Indeed \(b(x^2)=xT(x)\), so
\(G(x^2)=x^2N(x)\) and \(G(1-x^2)=4x-x^2M(x)\). In particular,
\(N(0)=4L\). We will use the first representation when both probabilities
are close to zero and the second when both are close to one. The remaining
pairs are separated by a fixed positive distance. The routines for all
three regions are in \texttt{product/inequalities.cpp}.

\paragraph{Two radial parametrizations.}
For a function \(J\), write
\[
 J[u,v]=\frac{J(u)-J(v)}{u-v},\qquad
 J[u,w,v]=\frac{J[u,w]-J[w,v]}{u-v}.
\]
Use limits at coincident nodes whenever they exist. We also write
\([u,v]J\) and \([u,w,v]J\) for the same divided differences. Let
\(\langle\cdot\rangle\) denote averaging over the two mixtures
\(w=u+p\delta,\ v-p\delta\). Subtract the chord of \(G\) between
\(u\) and \(v\). Its average at the two mixtures is
\((G(u)+G(v))/2\), and the interpolation error at each mixture is
\((w-u)(w-v)G[u,w,v]\). Thus
\[
 D_G=-pq\delta^2\langle G[u,w,v]\rangle .
\]
We pass to square roots of probabilities or of their complements. In
either case write the larger radius as \(x\), the smaller as \(y=xt\),
\(0\le t\le1\). The two mixed radii have the form \(a=x\xi\), where
\(\xi=\sqrt{q+pt^2},\sqrt{p+qt^2}\). For \(J(z)=z^2 N(z)\),
\[
 (a+y)J[x,a,y]-J[a,y]=(xa+xy+ay)N[a,y]+(a+y)x^2N[x,a,y].
\]
Dividing the last identity by \((x+a)(a+y)(x+y)\) gives the second
divided difference of \(w\mapsto J(\sqrt w)\) at \(x^2,a^2,y^2\).
Indeed, its first divided differences on the two adjacent pairs are
\(J[x,a]/(x+a)\) and \(J[a,y]/(a+y)\).

For \(0<x=\sqrt v\le7/8,\ y=\sqrt u\), define
\begin{align*}
 R&=-\left\langle\frac{(1+\xi t/(\xi+t))N[a,y]+xN[x,a,y]}{(1+\xi)(1+t)}\right\rangle,\\
 C&=\alpha N(x)+(1-\alpha)t^2 N(y),\qquad D_N=tN[0,y]+N[x,y]/(1+t).
\end{align*}
Then \(R=-x\langle G[u,w,v]\rangle,\ B_G=x^2C\). Since \(N(0)=4L\),
\[
 G[u,v]=N(y)+xN[x,y]/(1+t)=4L+xD_N.
\]
Canceling \(\tau^2\delta^2 x\), the first branch of \texttt{test} checks
\[
 KR\{C+\Lambda pq x(1-t^2)^2 R\}/4>\mu x(D_N/(4L))^2.
\]
On boxes with \(x\) bounded away from zero the code multiplies by
\(x\) and uses \(xD_N=G[u,v]-4L\). Elsewhere it uses \(N[0,y]\)
directly.

For \(0<x=\sqrt{1-u}\le5/8,\ y=\sqrt{1-v}\), use \(4z-z^2M(z)\)
instead. With
\begin{align*}
 R&=\left\langle\frac{4+x^2\{(\xi+t+\xi t)M[a,y]+x(\xi+t)M[x,a,y]\}}
 {(1+t)(1+\xi)(t+\xi)}\right\rangle,\\
 C&=(1-\alpha)(4-xM(x))+\alpha t(4-yM(y)),\\
 W&=4-x((1+t)M(y)+xM[x,y]),
\end{align*}
we have \(R=-x^3\langle G[u,w,v]\rangle,\ B_G=xC\).
Now \(F(v)-F(u)=x(1-t)((1+t)x+W/(4L))\). The second branch checks
\[
 K(1+t)^2R\{C+\Lambda pq(1-t^2)^2R\}/4>\mu((1+t)x+W/(4L))^2 .
\]
Both tests include the limiting faces \(x=0\) and \(t=1\). The program bisects boxes in \(x,t,\sqrt p\) starting with the stated intervals.

\paragraph{Separated arguments.}
Outside the preceding two regions, \(1-u\ge25/64\) and
\(v\ge49/64\). Thus \(u\le39/64,\ v\ge49/64>3/4\), and we may
use the weaker separation \(\delta\ge9/64\). Use
\[
 x=\sqrt u,\quad X=\sqrt{1-v+p\delta},\quad y=tX=\sqrt{1-v},\quad
 j=\sqrt{x^2+X^2(1-t^2)} .
\]
Here \(x\le25/32,\ y\le1/2,\ 0\le t\le1\), and \(1/128\le X\le9/16\) because
\(9/(64\cdot500)\le X^2\le1/4+.05\).
The checker subdivides this box in \(x,t,X\). A box can be discarded
only if it violates \(y\le1/2\) or cannot satisfy
\(p\delta=X^2(1-t^2)\) with \(p\) in the current row, where
\(\delta=1-x^2-y^2\). Once the enclosure for \(\delta\) has a positive
lower endpoint, division in this identity gives an enclosure for \(p\),
which we intersect with the row. Put
\begin{align*}
 H_1&=N(j)+x^2N[x,j]/(x+j),\qquad H_2=4-X((1+t)M(y)+X M[X,y]),\\
 E&=X(1+t)H_1+H_2,\qquad W=4-yM(y).
\end{align*}
Thus \(H_1=G[u,u+p\delta],\ H_2=-X(1+t)G[v-p\delta,v]\), and
\(D_G=p\delta E/(2X(1+t))\). The final branch checks
\[
 \frac Kq E\left(\alpha tW+(1-\alpha)\frac{G(u)}X+\frac{\Lambda(1-t)E}2\right)
 >8(1+t)\delta\mu\left(1-\frac{yW-G(u)}{4L\delta}\right)^2.
\]
This is \eqref{pair} after multiplying by \(8(1+t)/(\tau^2\delta)\).
In each of the three regions the lower bound for the displayed
difference is positive throughout each retained leaf. Together these
regions cover all pairs with \(u<v\), which proves \eqref{pair}.

\paragraph{Evaluation at coincident nodes.}
The type \texttt{DD} stores three values, three first divided
differences and the second divided difference.
Products use \((AB)[x,y,z]=A(x)B[x,y,z]+A[x,y]B[y,z]+A[x,y,z]B(z)\). Division solves the product rules successively by order. For \(R(x)=\sqrt{1-x^2}\), applying them to \(R^2=1-x^2\) gives
\[
 R[x,y]=-\frac{x+y}{R(x)+R(y)},\qquad
 R[x,y,z]=-\frac{1+R[x,y]R[y,z]}{R(x)+R(z)} .
\]
Thus repeated arguments require no division by a vanishing difference.
With arguments \(0,y,y,\texttt{false}\), the \texttt{a} field returned by \texttt{kernel}
encloses \(N[0,y]\), including at \(y=0\).
On \([0,7/8]\) the square root above stays positive. Also,
\(1+b(x^2)\lambda_0(b(x^2))\ge1\) since \(\lambda_0>0\). All divided differences of \(N\) used here therefore extend continuously.

\subsubsection{From the two-point estimate to the product}
Sorting can only decrease each factor in Lemma~\ref{prod}, since both
\(G(u)\) and \(G(1-u)\) are concave (Lemma~\ref{sort}). We may therefore
induct on the number of active coordinates of an increasing shifted function.
If its mean exceeds \(1/2\), use \(1-f(-X)\). This function is again
increasing and shifted. The transformation interchanges the two factors
and replaces \(c\) by \(1-c\), with \(S(1-c)=S(c)\).

\paragraph{Base cases.}
When at most five coordinates are active, append dummy coordinates to obtain a
function on five bits. Its minimal accepted words determine the entire
increasing set. They form an
\emph{antichain}, meaning that no two are comparable by inclusion.
The program \texttt{product/five.py} adds minimal accepted words in
increasing binary order, each time adjoining all supersets and skipping
words already accepted. A later word cannot be a proper subset of an
earlier one, so this lists every antichain once. Of the \(7581\)
increasing sets, \(119\) pass all adjacent shifts. These shifts suffice
since every move to a vacant earlier position is a sequence of
adjacent moves. The constants and the first sign give equality by the
endpoint values of \(G,S\) and \(G(p)+G(q)=2\tau\).

At one observation let \(h_k\) count accepted words at distance \(k\). For \(p\in[l,u]\) the degree-five Bernstein coefficient of \(U=T_\rho f\) at index \(j\) is
\[
 \sum_{k=0}^5 \frac{h_k}{\binom5k}
 [z^k](1-l+lz)^{5-j}(1-u+uz)^j .
\]
Here \([z^k]\) denotes coefficient extraction. To see the formula,
choose the crossover probability of each trial independently, taking
\(u\) with probability \((p-l)/(u-l)\) and \(l\) otherwise. The
unconditional channel flips the five bits independently with
probability \(p\). The probability that \(j\) trials receive \(u\) is
the \(j\)-th Bernstein basis function. Conditional on this count,
the generating function of the number of flips is the product in
the display. Given \(k\) flips their positions are uniform by
exchangeability, so the acceptance probability is \(h_k/\binom5k\).
Thus the displayed coefficients are the conditional acceptance
probabilities, and \(U\) is their Bernstein average. The smallest and
largest coefficients enclose \(U\) over the whole noise interval. Each
of the two concave functions \(G(U),G(1-U)\) is bounded below by the
smaller of its values at the endpoints of this enclosure.

At each endpoint \(v\) write \(b_v=b(v)\) and
\(D=b_v\lambda_0(b_v)\). The program encloses \(b_v\) by integer
square roots at scale \(2^{110}\), using floors and their successors
and clipping below at zero. It bounds \(D\) by interval multiplication,
taking account of the negative linear coefficient of \(\lambda_0\).
In \(b_v(2v+D)/(1+D)\) and its reflection it uses the lower numerator
and upper denominator, rounding down at the same scale.
The value \(S(c)\) is rational and is evaluated exactly. Sum the two
sets of lower bounds separately over all \(32\) observations. The program
bisects \([1/500,1/20]\) until, on every closed interval \([l,u]\), the
product of the sums exceeds \((32b(u)S(c))^2\), with
\(b(u)\) rounded upwards. Monotonicity gives
\(\tau=b(p)\le b(u)\), so averaging proves the desired
strict inequality in the remaining \(116\) cases.

\paragraph{The induction step.}
With at least six active coordinates, split on one of smallest positive influence
\(x\). Write \(U\) for the parent posterior, and \(U_-\le U_+\) for
the two posterior probabilities given the same output on the remaining coordinates. Set
\[
 y=\mathbb E G(U)/\tau,\qquad z=\mathbb E G(1-U)/\tau
\]
and define \(y_\pm,z_\pm\) by substitution of \(U_\pm\). The desired
conclusion is \(\sqrt{yz}\ge S(c)\). For the pair \(U_-,U_+\) we have
\[
 \Delta=y-\tfrac12(y_-+y_+)=\mathbb E D_G/\tau,\qquad
 Q=(1-\alpha)y_-+\alpha y_+=\mathbb E B_G/\tau.
\]
In particular \(\Delta\ge0\). Also
\(\mathbb E[F(U_+)-F(U_-)]=x-\tau(y_+-y_-)/(4L)\), since
\(\mathbb E(U_+-U_-)=x\). Taking square roots in \eqref{pair},
averaging and applying Cauchy--Schwarz as in Lemma~\ref{height} gives
\[
 \Delta(Q+\Lambda\Delta)\ge\mu\big(x-\tau(y_+-y_-)/(4L)\big)^2.
\]
Use the projection argument of Lemma~\ref{height}. For \(0\le u\le1\) let
\[
 a_0=\frac{\alpha}{2\Lambda},\quad b_0=\frac{1-\alpha}{2\Lambda},\quad
 \ell=\sqrt{\mu/\Lambda},\quad e=\tau\ell/(4L),
\]
\[
 \begin{aligned}
 a_\ast(u)&=1/2-a_0(1-\sqrt{1-u^2})-eu,\\
 b_\ast(u)&=1/2-b_0(1-\sqrt{1-u^2})+eu .
 \end{aligned}
\]
The projection bound gives the first inequality below. Applying it
to the complement, whose ordered posteriors are \(1-U_+,1-U_-\),
gives the second, with a possibly different projection parameter.
\[
 \begin{aligned}
 y&\ge a_\ast(u_1)y_++b_\ast(u_1)y_-+\ell u_1x,\\
 z&\ge b_\ast(u_2)z_++a_\ast(u_2)z_-+\ell u_2x.
 \end{aligned}
\]
Choose \(u_1,u_2\) so that all four coefficients are nonnegative.
As in~\cite[Lemma~4.21]{jmw}, apply Cauchy--Schwarz to the
vectors of square roots of the three summands on the right. We obtain
\[
 \sqrt{yz}\ge
 \sqrt{a_\ast(u_1)b_\ast(u_2)}\,\sqrt{y_+z_+}
 +\sqrt{b_\ast(u_1)a_\ast(u_2)}\,\sqrt{y_-z_-}
 +\ell\sqrt{u_1u_2}\,x.
\]
The functions on the two restrictions have means \(c\pm x/2\).
The induction hypotheses bound their geometric means by \(S(c\pm x/2)\)
from below. It therefore suffices to find a pair \(u_1,u_2\) for which
\begin{equation}\label{control}
 A S_++B S_-+\ell\sqrt{u_1u_2}\,x\ge S(c),
\end{equation}
where \(S_\pm=S(c\pm x/2),\ A=\sqrt{a_\ast(u_1)b_\ast(u_2)},\ B=\sqrt{b_\ast(u_1)a_\ast(u_2)}\).
For each fixed \(c,x\), one pair of parameters suffices
throughout a given noise interval. For fixed
\(u_1,u_2,c,x\), the factors in \(A,B\) are affine in \(\tau\), so their
nonnegativity at \(\tau_0,\tau_1\) implies nonnegativity throughout.
The geometric mean is concave on the nonnegative quadrant and
\(S_\pm\ge0\). The left side of \eqref{control} is therefore concave in
\(\tau\), and its two endpoint values suffice.
For \(c\le1/512\), use \(u_1=u_2=0\). Since \(x\le2c\), both child
means lie in \([0,1/256]\), where \(S\) is linear.

\subsubsection{The normalized profile test}
The choice \(u_1=u_2=0\) elsewhere loses an amount of order \(x^2\)
from the curvature of \(S\). To see whether the projection terms can
compensate for this loss even at small \(x\), normalize by the same
power of \(x\). For \(1/512\le c\le1/2\) define
\[
 d=\frac{x}{2c},\quad X=\frac{x}{S(c)},\quad
 H=\frac{S(c)(S(c)-(S_++S_-)/2)}{x^2},\qquad V=\frac{S_+-S_-}{2x}.
\]
Concavity gives \(H\ge0\). Symmetry and concavity imply that the
value of \(S\) decreases with distance from \(1/2\). As
\(c\le1/2\), this gives \(S_+\ge S_-\), so \(V\ge0\).
By Lemma~\ref{cap}, \(d\le1-j/3+b_j/(192c)\) for \(j=0,1,2,3\), with \((b_j)=(0,1,8,30)\). In particular \(c+x/2\le1/2+30/192<3/4\).
The routine \texttt{op} covers the \(c\)-axis in groups of four consecutive grid intervals from Section~\ref{arith}. It starts with \(0\le d\le1\), cutting the upper endpoint by the displayed bounds at the left endpoint of each \(c\)-interval. It bisects if a trial is inconclusive.

To balance a loss quadratic in \(x\), choose the projection parameters
proportional to \(X\). In this calculation \(y,z\) denote two dyadic
multipliers proposed by \texttt{choose} for the entire box.
Set \(u_1=yX\), \(u_2=zX\). The routine \texttt{control} verifies
\(0<y\le z\), \(u_2<1\) and strict positivity of all four coefficients
throughout the box. Put \(a_i=a_\ast(u_i),\ b_i=b_\ast(u_i)\),
\[
 P=\frac{y^2}{1+\sqrt{1-u_1^2}},\qquad Q=\frac{z^2}{1+\sqrt{1-u_2^2}},\qquad
 O=\tfrac12(a_0+b_0)(P+Q).
\]
Direct multiplication and rationalization give
\begin{align*}
 C&=\tfrac12\left(\frac{(X(a_0P-b_0Q)+e(y+z))^2}{(\sqrt{a_1}+\sqrt{b_2})^2}
 +\frac{(X(a_0Q-b_0P)+e(y+z))^2}{(\sqrt{a_2}+\sqrt{b_1})^2}\right),\\
 J&=A+B=1-X^2(O+C),\\
 R&=(A^2-B^2)/X=\tfrac12(a_0-b_0)X(Q-P)+e(z-y)+e(a_0+b_0)X^2(yQ-zP).
\end{align*}
For \(J\), use \(2\sqrt{rs}=r+s-(r-s)^2/(\sqrt r+\sqrt s)^2\).
Each term in \(R\) is nonnegative since \(a_0\ge b_0,\ Q/z\ge P/y\).
Now \(A-B=XR/J\), \(S_\pm=S(c)(1-X^2H\pm XV)\).
Subtracting \(S(c)\) from the left side of \eqref{control} and dividing
by \(S(c)X^2\) therefore gives
\[
 \ell\sqrt{yz}-O-C-JH+RV/J.
\]
For a box, let \(H_{\rm hi}\) be an upper bound on \(H\) and
\(V_{\rm lo}\) a lower bound on \(V\). At each of the two endpoints
of the \(\tau\)-interval we check
\[
 J>0,\qquad \ell\sqrt{yz}-O-C-JH_{\rm hi}+RV_{\rm lo}/J>0.
\]
The bounds below hold uniformly for every positive \(x\) in the
box, even if its closure meets \(x=0\). At \(x=0\) the choice
\(u_1=u_2=0\) gives equality in \eqref{control} directly. No joint
continuity of \(H\) at a spline knot on this face is needed.

\paragraph{Bounds on a box.}
Let the endpoints be \(c_l,c_h,d_l,d_h\).
Concavity makes \(c/S(c)\) nondecreasing, so \(X=2dc/S(c)\) is bounded by endpoints.
For \(V\), write
\[
 V=\tfrac14\int_0^1\{S'(c(1-dt))+S'(c(1+dt))\}\,dt .
\]
The derivative decreases, so the first term can use \(c_h,d_l\) and the second \(c_h,d_h\) for a lower bound. The integrals are secant slopes, also bounded below by the derivative at the right endpoint. Use the latter alone for very short intervals. The final lower bound can be increased to zero.

To bound the loss from curvature, put \(K(u)=-S(u)S''(u)/8\) away from
the knots. Apply Taylor's formula with integral remainder to each piece.
Continuity of \(S'\) cancels the boundary terms at the intervening knots,
giving
\[
 H=\sum_{\pm}\int_0^1(1-t)K(c(1\pm dt))\,
                    \frac{S(c)}{S(c(1\pm dt))}\,dt .
\]
Use zero on a linear piece, including at argument zero. Section~\ref{arith} proves \(K<.792304\) everywhere it is defined, with the sharper bound \(.786461\) in the central half.

The routine \texttt{curvature} splits the integral into \(n=32\) equal intervals.
On \([t_0,t_1]=[(j-1)/n,j/n]\) omit a sign if the largest argument is at most \(1/256\). Use the sharper curvature bound when the smallest argument is at least \(1/4\), since \(c+x/2<3/4\) for all actual points. At a fixed \(t\), upper-bound the numerator by \(S(c_h)\). For the minus sign lower-bound the denominator by \(S(c_l(1-d_ht))\). If this last argument at \(t_1\) is below \(1/256\), use \(S(1/256)\) throughout the active portion instead. For the plus sign use the smaller of \(S(c_l(1+d_lt))\) and \(S(c_h(1+d_ht))\). These lower bounds follow from monotonicity on the left half and concavity. At \(t=0\) the ratio is exactly one.

For fixed \(c,d\), each ratio is convex in \(t\) where the denominator
is positive, since the reciprocal is convex and decreasing and its
argument is concave. Thus upper bounds at the two endpoints give an
upper chord except on the crossing interval just treated by a constant.
The weights after integration against \(1-t\) are
\((3(n-j)+2)/(6n^2)\) and \((3(n-j)+1)/(6n^2)\).
For the minus sign, the argument decreases with \(t\). Once it reaches
the linear part, the remaining integrand vanishes. For the plus sign,
the program updates the endpoint bound even on skipped intervals.
These bounds on \(H\) and \(V\) close the test on every admissible box.
This proves \eqref{control} and completes the induction for Lemma~\ref{prod}.

\subsection{Arithmetic for the two auxiliary inductions}\label{arith}
The auxiliary inductions use two kinds of finite bounds. The profile
and its derivatives can be checked by polynomial arithmetic on each
knot interval. The remaining expressions also contain square roots and
quotients, which we enclose on boxes. Each lower and upper bound holds
throughout its box. They may thus be combined even when two expressions
share variables, although the resulting enclosure may be wider than
their exact range. The programs round the lower endpoints down and
the upper endpoints up. Floating point may suggest parameters or a
subdivision axis. Integer comparisons certify every inequality.

\subsubsection{Polynomial verification of the profile}
On a knot interval \([l,l+w]\), let \((a,u)\) be the proposed value
and slope at the left endpoint, and \((b,v)\) those at the right.
The checker \texttt{product/profile.py} forms
\[
 S(l+wt)=A(t)=a+wut+(3(b-a)-w(2u+v))t^2+(2(a-b)+w(u+v))t^3 .
\]
This polynomial has the prescribed endpoint data after rescaling by
\(w\). At the first knot the value is the slope divided by \(256\), with
slope in \((0,8)\). At \(1/2\) the value and slope are \((1,0)\).
Consequently, the linear extension to zero and the reflection across
\(1/2\) both preserve continuous differentiability. As in Section~\ref{bern}, conversion to Bernstein coefficients on \([0,1]\) verifies
\[
 A'\ge0,\qquad A''<0,\qquad
 -\frac{AA''}{8w^2}<
 \begin{cases}
 .792304,&l<1/4,\\
 .786461,&l\ge1/4 .
 \end{cases}
\]
These checks on all 56 intervals prove the asserted curvature bounds and concavity. In particular \(|S'|<8\) by symmetry and monotonicity of \(S'\).

The product program generates enclosures of \(S,S'\) on a finer grid at
\(c=(128+i)2^{-j}\), \(0\le i<128,\ j=16,15,\ldots,9\), and at
\(1/2\). Each pair is evaluated by exact rational substitution and
rounded outwards. Between nodes, concavity gives a lower chord and
an upper tangent for \(S\), and the two bracketing derivatives give
bounds on \(S'\). The program uses the linear formula near zero,
with linear extension for interval endpoints that fall slightly
below zero. Since \(|S'|<8\), an enclosure of \(S\) at the dyadic
center of an interval, widened by eight times its width, suffices
for the whole interval. The transition in Section~\ref{treeprefix}
evaluates the cubic profile directly at its own rational arguments.

\subsubsection{Integer enclosures}
\paragraph{Fixed-point intervals.}
The auxiliary C++ programs using \texttt{interval.hpp} represent
\([l,u]2^{-46}\) with \(-2^{61}<l\le u<2^{61}\). Thus sums fit
signed 64-bit integers. Products of endpoints have magnitude below
\(2^{122}\) and use signed 128-bit integers. For a product of two
intervals take the extreme cross products, then rescale by arithmetic
right shift for the floor and its sign-reversed counterpart for the
ceiling.

For division the denominator interval must have positive lower
endpoint. For a lower bound on the quotient take the lower numerator
endpoint, and pair it with the smaller denominator if the numerator
is negative and the larger one otherwise. For an upper bound take
the upper numerator endpoint and reverse the denominator choice.
Multiply the numerator by \(2^{46}\), divide towards zero and
correct according to the sign of the remainder.

For a nonnegative quantity, the square root uses a range-checked
floating-point seed and the exact inequalities
\(t^2\le 2^{46}l<(t+1)^2\) for a lower endpoint, and similarly for
an upper endpoint. An interval may be intersected with a known
domain, for example by replacing a negative lower bound on a square
by zero. An invalid enclosure or nonpositive divisor leads to a retry
on smaller boxes or termination with failure.

\paragraph{The seven-dimensional calculation.}
The enumeration in seven dimensions in Section~\ref{bern} uses its own
fixed-point scale, \(2^{48}\). Each input
numerator has magnitude at most \(2^{72}\). Horner's eight terms give
an accumulator of magnitude below \(2^{76}\), so products by a
unit-interval numerator fit signed 128 bits. The denominator of
the \(p\)-interval is at most \(10^{12}2^{20}<2^{60}\), and the
program checks the depth before doubling. The scaled sum over 128
observations stays below \(2^{85}\) in magnitude. All shifts of masks
are unsigned, with indices from 0 through 127. The program checks
the table counts and the identity that the number of nodes in the
forest is twice the number of leaves minus the number of roots.
This identity follows by counting the edges of the binary
subdivision trees in two ways.

\subsection{Factorization of the one-sided transition}\label{sup:cancel}

The factor \(x^{-2}\) in \eqref{eq:v7} creates a problem for interval
evaluation. Bounding the parent and child terms separately can conceal a
cancellation of order \(x^2\). We factor the differences before
taking interval bounds. In doing so we retain \(z=h(1-t^2)/x\) as a variable,
with no prescribed upper bound independent of \(x\).

On each cell of the \((m,x,p)\) domain, expand
\(Q_m(y)=\sum_{i=0}^7 u^i Q_i^*(y)\) about a fixed mean \(m_0\), where
\(u=m-m_0\). Let \(M_i,D_i,E_i\) be \(M_L,D_L,E_L\) from
Section~\ref{middle} for \(L(s)=(s-m_0)^i\). Substituting the values at \(u\pm x\) gives
\[
 M_0=1,\quad D_0=E_0=0,\quad
 E_{i+1}=uE_i+D_i,\quad D_{i+1}=uD_i+M_i,\quad M_{i+1}=u^{i+1}+x^2E_{i+1}.
\]
These are polynomial identities, valid even at \(x=0\). The analogous Horner recursion is used for \(\beta\).

Set \(a=rA,\ \widehat b=rB,\ T=(1+t)^{-1},\ R=\rho/(A+B),\ L=(T+R)/(B+t)\).
For a polynomial \(Q\), the divided differences of
Section~\ref{product} are symmetric polynomials in the nodes, as
one sees by applying the definition to monomials. They therefore
extend to repeated arguments, with \([a,a]Q=Q'(a)\). In the difference
\([a,r]Q-[\widehat b,v]Q\), add and subtract \([a,v]Q\). This gives
\begin{align*}
 Q(a)+Q(\widehat b)-Q(r)-Q(v)
 &=(a+\widehat b-r-v)[\widehat b,v]Q\\
 &\quad +(a-r)\big((a-\widehat b)[\widehat b,a,v]Q+(r-v)[a,v,r]Q\big).
\end{align*}
In addition, writing \(\xi=1-t^2\), we have
\[
 A-B=\xi R,\qquad A-1=-p\xi/(1+A),\qquad
 A+B-1-t=\frac{p\xi^2 L}{1+A}
 =\frac{2pq\xi^2}{(AB+t)(A+B+1+t)} .
\]
The first form of the last equality follows by adding \(A-1\) and \(B-t\), and the second uses \((AB)^2-t^2=pq\xi^2\).
Let
\[
 H_i=-E_i/2+dD_i+cM_i,\quad I_i=cxD_i,\quad L_i=D_i/2-dM_i.
\]
The coefficients remaining at \(r,v\) after subtracting the weighted child terms from the half-sum at mean \(m\) are
\(\pm xL_i+x^2(H_i\mp I_i)\), respectively. Define
\begin{align*}
 R_a&=\sum_i u^i\{L[\widehat b,v]-r(R[\widehat b,a,v]+T[a,v,r])\}Q_i^*,\\
 R_b&=\sum_i L_i[r,v]Q_i^*,\\
 R_c&=\sum_i\big((H_i-I_i)Q_i^*(r)+(H_i+I_i)Q_i^*(v)\big),\\
 \mathcal G&=\tfrac18\sum_{i=0}^1\mathbb E_*[a_iG(Z_i)+b_iG(1-Z_i)] .
\end{align*}
To identify these terms, the divided-difference identity gives
\[
 Q_m(a)+Q_m(\widehat b)-Q_m(r)-Q_m(v)=\frac{rp\xi^2}{1+A}R_a.
\]
Also, \(r-v=r\xi T\), so the contribution from the terms
\(\pm xL_i\) before normalization is \(xr\xi T R_b\), and the other
terms give \(x^2R_c\). Thus the normalized differences involve only
\(\xi/x=z/h\) and its square. Substitution in \eqref{eq:v7}, using
\(pq=4h^2(1+h)^2\) and \(p=2pq/(1+\rho)\), gives
\begin{equation}\label{eq:ABC}
\begin{aligned}
 h\mathcal D&=C+r z(B_0+A_0z),\\
 A_0&=\frac{4(1+h)^2}{(AB+t)(A+B+1+t)}
       +\frac{4h(1+h)^2R_a}{(1+\rho)(1+A)},\\
 B_0&=T\{R_b-(d/h)(1-r-v)\}-\gamma r,\\
 C&=c\{r(1-r)+v(1-v)\}+h\{R_c-\ell(r^2+v^2)/2+g_0\}-\mathcal G.
\end{aligned}
\end{equation}
In fact the bias contributes \(h(-E_\beta+2dD_\beta+2cM_\beta)\). The constant parts of the remaining constraints reduce this to \(hg_0\) by \eqref{eq:prices}. For the leading kernel the quadratic terms cancel by \(A^2+B^2=1+t^2\), and the difference of its values at \(r,v\) uses \(r-v=r\xi T\).

For well-separated arguments the checker may replace the expression in braces in \(R_a\) by
\(L[\widehat b,v]+([\widehat b,v]-[a,r])/(1-t^2)\), directly from the same identity.
Every \(Q_i^*\) vanishes at zero. For \(Q(y)=y\widetilde Q(y)\) we have
\([r,v]Q=(\widetilde Q(r)-t\widetilde Q(v))/(1-t)\) in this branch,
which is used only for \(t<.92\).
For small \(r\), \((C-hg_0)/r\) can be evaluated without dividing an interval by \(r\), by using these polynomial quotients and
\[
 \frac{b((rw)^2)}r=2\left(w-\frac{rw^2}{1+\sqrt{1-(rw)^2}}\right),
 \qquad w\in\{A,B,t\}.
\]
At larger radii concavity allows an upper tangent to \(G\) or its reflection in the subtracted term \(\mathcal G\). The tangents give a lower bound for the test. There is no restriction on how \(x,r,1-t\) approach zero together. Sections~\ref{stop}--\ref{arith} establish the stopping and product estimates. Section~\ref{treeprefix} uses \eqref{eq:ABC} to verify the strict inequality required in \eqref{eq:v7}.

\subsection{Verification of the one-sided induction step}\label{treeprefix}

We can now finish the induction in Section~\ref{middle}. Its only
remaining hypothesis is the strict pointwise inequality~\eqref{eq:v7}.
The order of choices matters. The mean \(m\), the smallest positive influence
\(x\) and the channel parameter \(h\) determine the weights for the two
restrictions in~\eqref{eq:prices}. For those fixed weights the inequality must
hold for every observation on the remaining coordinates. It depends on that observation through the two radii
\(r\) and \(v=rt\). For each of the four noise bands, a table in
\texttt{trees/} specifies the coefficients as functions of \(m,x,h\)
alone (see Table~\ref{bands}). The checker constructs the five-dimensional
parameter domain and all its subdivisions from these data.

\begin{proposition}\label{trees:strict}
Fix a band in Table~\ref{bands}. Suppose a sorted indicator has at least eight active coordinates and signed mean \(m\in[-127/200,1]\). Let \(x\) be its smallest positive influence. For each \(p\) in the band the tables specify a choice of coefficients depending only on \(m,x,p\) such that \(\alpha_\pm\ge0\) and \eqref{eq:v7} holds strictly for every output on the remaining coordinates.
\end{proposition}

\subsubsection{Covering the mean and influence domain}
The mean grid consists of the numbers
\[
 \{-127/200\}\ \cup\ \{i/32:-20\le i\le32\}\
 \cup\ \{-35/128,35/128,91/128,119/128,127/128\}.
\]
Here \(i\) runs over integers. The extra knots include the intersections
where the affine function attaining the minimum in \(C_8\) changes.
The routine \texttt{geometry} verifies affinity of \(C_8\) on each
successive closed interval \([m_L,m_R]\) without locating those
intersections symbolically. It evaluates \(C_8\) at the endpoints and
midpoint by exact rational arithmetic. A concave function that agrees
with its chord at an interior point agrees with it on the whole
interval. The routine also checks at the endpoints that
\[
 0\le C_8(m)\le35/128,\qquad
 m-C_8(m)\ge-.83,\qquad m+C_8(m)\le1.
\]
These checks justify the domains of both children.

For a fixed mean with \(C_8(m)>0\), the ratio \(x/C_8(m)\) lies
in \([0,1]\). Subdivide this ratio interval at
\(1/64,1/16,1/4,1/2\), except on the last mean interval
\([127/128,1]\), where we keep \([0,1]\) intact. For each resulting
interval \([y_L,y_R]\), map the unit square onto a closed trapezoid by
\[
 m=(1-\tau)m_L+\tau m_R,\qquad
 x=C_8(m)\big((1-\omega)y_L+\omega y_R\big).
\]
For each \(m\) the image contains the entire vertical segment from
\(y_L C_8(m)\) to \(y_R C_8(m)\). The union therefore covers
\(0\le x\le C_8(m)\), including the tip where \(C_8(1)=0\). The
first two integers of each row are the indices of the mean and ratio
intervals, numbered from zero. The checker constructs the required
set of pairs from the grid, requires set equality and rejects
duplicates. This gives \(57\cdot5+1=286\) pairs per band.

\begin{figure}[htbp]
\centering
\begin{tikzpicture}[x=7.1cm,y=11.2cm,font=\small,>=Stealth]
 \def\capline{(-.635,.183046875)--(-.2734375,.2734375)--(.2734375,.2734375)--(.7109375,.1640625)--(.9296875,.0546875)--(.9921875,.0078125)--(1,0)}
 \fill[teal!7] (-.635,0)--\capline--cycle;
 \fill[teal!15] (-.635,.183046875)--(-.2734375,.2734375)--(.2734375,.2734375)--(.7109375,.1640625)--(.9296875,.0546875)--(.9921875,.0078125)--(.9921875,.00390625)--(.9296875,.02734375)--(.7109375,.08203125)--(.2734375,.13671875)--(-.2734375,.13671875)--(-.635,.0915234375)--cycle;
 \foreach \i in {-20,...,31}{
   \pgfmathsetmacro{\mx}{\i/32}
   \pgfmathsetmacro{\ab}{abs(\mx)}
   \pgfmathsetmacro{\cx}{min(.2734375,(1-\ab)/4+47/512,(1-\ab)/2+10/512,3*(1-\ab)/4+1/512,1-\ab)}
   \draw[teal!40,very thin] (\mx,0)--(\mx,\cx);}
 \foreach \i/\j in {-.2734375/.2734375,.2734375/.2734375,.7109375/.1640625,.9296875/.0546875,.9921875/.0078125}{
   \draw[teal!75,thin] (\i,0)--(\i,\j);}
 \foreach \y in {.015625,.0625,.25,.5}{
  \draw[teal!80,thin,yscale=\y] (-.635,.183046875)--(-.2734375,.2734375)--(.2734375,.2734375)--(.7109375,.1640625)--(.9296875,.0546875)--(.9921875,.0078125);}
 \draw[navy,thick] \capline;
 \draw[navy] (-.635,0)--(-.635,.183046875);
 \draw[->] (-.665,0)--(1.07,0) node[right]{\(m\)};
 \draw[->] (0,0)--(0,.33) node[above]{\(x\)};
 \node[below] at (-.635,0) {\(-.635\)};
 \node[below] at (0,0){\(0\)};
 \node[below] at (1,0){\(1\)};
 \node[below] at (.7109375,0){\(91/128\)};
 \node[above] at (-.185,.274){\(35/128\)};
 \node[navy,above] at (.56,.217){\(C_8(m)\)};
 \draw[ochre,thick,fill=ochre!23] (.34375,.1279296875)--(.375,.1240234375)--(.375,.248046875)--(.34375,.255859375)--cycle;
\end{tikzpicture}
\caption{The mean and influence domain for one interval of \(p\).
The vertical grid follows the signed mean. Inside each strip the
other cuts are at fixed fractions of \(C_8(m)\). The highlighted
cell uses \(11/32\le m\le12/32\) and \(1/2\le x/C_8(m)\le1\).}
\label{fig:cells}
\end{figure}
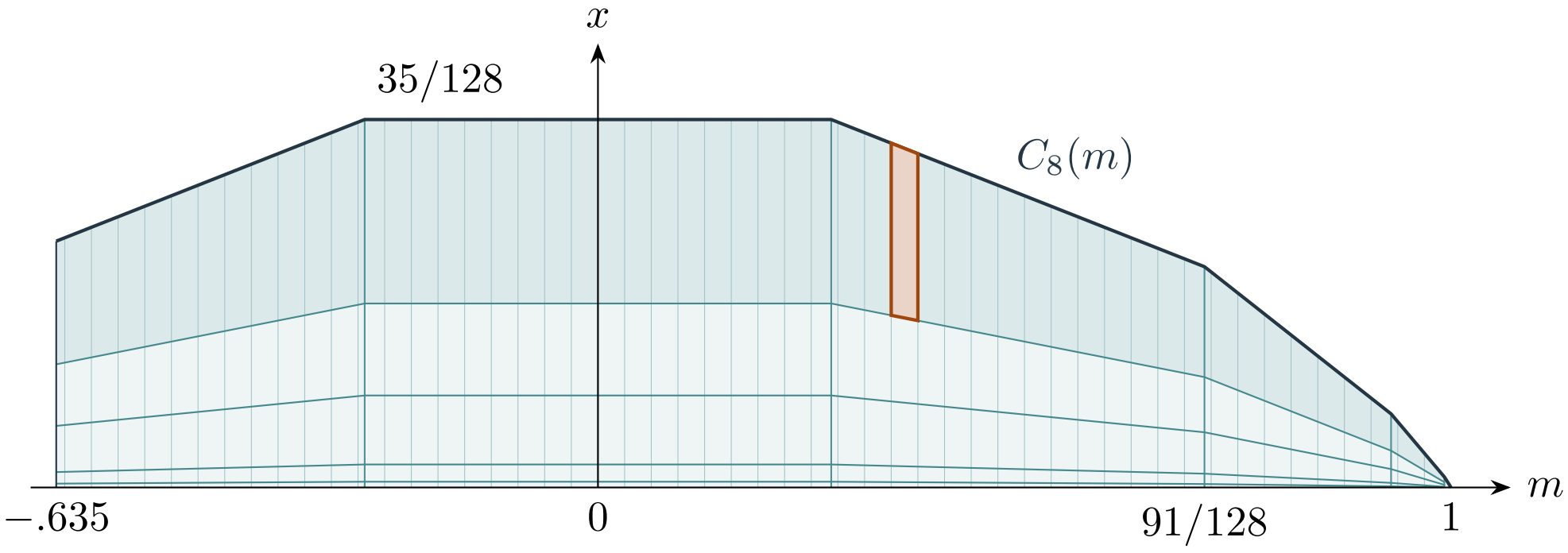

Figure~\ref{fig:cells} shows why the breaks of \(C_8\) are included
in the grid. The upper and lower boundaries of every cell are then
straight segments.

\paragraph{Interpolation of the coefficients.}

Use a third parameter \(\sigma\in[0,1]\) to interpolate \(h\) linearly between its two endpoint values. It parametrizes the entire band since \(h\) increases strictly with \(p\). After the two indices, each row gives a choice \(i\in\{0,1\}\) of parent or upper child for the product estimate. The unused support triple is zero. The remaining \(48\) integers give one block
\[
 D,\ C,\ L,\ H,\ A,\ B
\]
for each vertex of \((\tau,\omega,\sigma)\), in order of increasing \(\tau+2\omega+4\sigma\). The corresponding values at that vertex are
\[
 (d,c,\ell,g_0,a_i,b_i,e_i)
 =10^{-9}\left(D,C,L,H,A,B,\left\lfloor\sqrt{AB}\right\rfloor\right).
\]
Here the integer names are local to this description of the data.
The checker requires \(A,B\ge0\) and computes the integer square root
exactly. Divide \(d\) by the vertex value of \(h\) before trilinear
interpolation, then multiply by the current \(h\) to recover \(d\).
Interpolate all other entries directly. Trilinear interpolation is
successive linear interpolation along each of the three axes, hence
a convex combination of the eight vertex values. In particular it
preserves \(a_i,b_i,e_i\ge0\) and \(a_i b_i\ge e_i^2\). Indeed, these
values give positive semidefinite matrices
\(\left(\begin{smallmatrix}a_i&e_i\\e_i&b_i\end{smallmatrix}\right)\)
at all vertices, and every convex combination of such matrices is
positive semidefinite.

For each row define
\[
 X=y_R\max\{C_8(m_L),C_8(m_R)\},\qquad
 D_*=\max_{\rm vertices}|d|,\qquad C_*=\max\{0,\max_{\rm vertices}c\}.
\]
Since \(2h(p)/\sqrt p=1-\sqrt p/(1+\sqrt q)\) decreases in \(p\)
and the endpoints of a band differ by a factor at most \(5/2\),
the ratio between any two values of \(h\) in the same band is at
most \(\sqrt{5/2}<2\). Interpolating \(d/h\) therefore gives
\(|d|\le2D_*\). The routine \texttt{prices} checks
\(2D_*X+C_*X^2<9/20\) exactly. Thus both slice weights
\(\alpha_\pm\) exceed \(1/20\) throughout the row.

It remains to fix the lower bound \(S_i\) used with the chosen
restriction or parent. At each corner of the \((\tau,\omega)\) square,
evaluate \(S((1-|m+ix|)/2)\) exactly and round down to a multiple of
\(2^{-39}\). By symmetry this also bounds \(S((1+m+ix)/2)\) from
below at that corner. Bilinearly interpolate the four lower bounds.
The argument \((1+m+ix)/2\) is the bilinear interpolation of the
four corner arguments with the same nonnegative weights. Concavity
therefore gives \(S_i\le S((1+m+ix)/2)\) throughout the square.
All coefficients in \eqref{eq:prices} are now fixed. At a shared boundary,
choose any incident row and use it for all outputs on the remaining coordinates.

\subsubsection{Two dimension bounds and the probability of no flips}
The preceding construction covers the mean and influence domain.
For each such point, taking all \(0\le r,t\le1\) would include posterior
pairs that cannot occur on any cube. We can rule out some pairs by
bounding the number of coordinates from above when \(x\) is bounded away from
zero. For this argument all dummy coordinates must first be deleted,
since the estimate uses the positive lower bound \(x\) on the
influence of \emph{every} remaining coordinate.

Write \(n\) for the number of active coordinates and \(k=\lfloor n/2\rfloor\).
Taking the term of index \(k\) in the cap \(C_{2k}(m)\) in
\eqref{eq:c8} gives
\[
 x\le \frac{1}{4^k}\binom{2k}{k} \le \frac1{\sqrt{3k+1}}.
\]
The first estimate uses \((k-i)\binom{2k}{i}=k(\binom{2k-1}{i}-\binom{2k-1}{i-1})\). For the second, induct from \(k=0\), using
\((2k+1)^2(3k+4)\le (2k+2)^2(3k+1)\).

A second estimate helps when the mean is far from zero. The degree-one
Fourier coefficients of the increasing sign function \(2f-1\) are its
influences, so Parseval gives \(nx^2\le1-m^2\). To connect these bounds
to the posteriors, partition the cube of the remaining coordinates into
the three events \(f_-=1,\ f_+=0,\ f_-<f_+\). Their posterior probabilities
are \(U,\ 1-V,\ V-U\), respectively. Given any output on these
coordinates, the input agrees with that output with probability \(q^{n-1}\), since the uniform input makes the reverse
channel a product of the same binary symmetric channels. The event
containing the observed word therefore has posterior probability at
least \(q^{n-1}\). Consequently
\[
 \max\{1-r^2,r^2t^2,r^2(1-t^2)\}\ge q^{n-1}.
\]
Since \(n-1\le2k\) for either parity, lower bounds \(a>0\) on
\(x^2\) and \(b\ge0\) on \(m^2\) imply
\[
 7\le n-1\le N:=\min\left\{2\left\lfloor\frac{1-a}{3a}\right\rfloor,
                 \left\lfloor\frac{1-b}{a}\right\rfloor-1\right\}.
\]
As \(0<q<1\), the required maximum is at least
\(q^{n-1}\ge q^N\). The routine \texttt{impossible} in
\texttt{posterior.hpp} excludes a box if \(N<7\), or if all three
posterior upper bounds are strictly smaller than a lower bound on
\(q^N\). It computes the latter by repeated squaring with downward
rounding. For \(a=0\) it makes no exclusion.

\subsubsection{Arithmetic of the enclosures}
\paragraph{Dyadic endpoints.}
Here and below \(\mathcal L=2^{49}\). The file \texttt{dyadic.hpp}
represents a closed interval by two integer numerators over
\(\mathcal L\). Sums and differences are exact. For products the
elementary operation is \(\lfloor ab/\mathcal L\rfloor\). The upper
endpoint uses negation and a floor or adds one unit to a floor.
Division requires a positive lower bound on the denominator. For a
signed numerator the code truncates \(a\mathcal L/b\) toward zero
and decrements the quotient \(q_0\) if \(q_0b>a\mathcal L\).
Negation gives a ceiling. For a square root it adjusts the floating-point estimate until the
integer inequalities
\(j^2\le a\mathcal L<(j+1)^2\) hold.

The magnitudes of stored interval endpoints and the absolute bounds of the affine forms below are less than \(2^{77}\) in numerator units. When both operands fit in signed \(64\)-bit integers, their product fits in signed \(128\)-bit arithmetic. For an affine product, the bounds \(|a_0|+w_a\) and \(|b_0|+w_b\) introduced below allow one such decision for all terms. Otherwise write \(a=q_0\mathcal L+d_0\), \(0\le d_0<\mathcal L\), and return
\[
 q_0 b+\lfloor d_0 b/\mathcal L\rfloor .
\]
The fallback checks both operands against \(2^{77}\), so \(|d_0b|<2^{126}\) and \(|q_0 b|\le2^{105}\). The same numerator limit before division gives \(|a\mathcal L|<2^{126}\). Intermediate sums of the rescaled products also fit, since even \(32\) terms of size \(2^{105}\) sum to at most \(2^{110}\). Square roots use \(0\le a\le4\mathcal L\). The implementation uses C++20 signed right shifts, checks its integer representation and compiles with the undefined behavior sanitizer in terminating mode. Crossing an internal size bound or failing a denominator test can only request subdivision or abort the computation.

\paragraph{Keeping track of shared variables.}
Bounding two functions of the same argument independently may lose
precision when we subtract them. To capture the linear part of their
dependence on the five coordinates \((\tau,\omega,r,t,\sigma)\), the
code also uses affine enclosures of the form
\[
 \frac{a_0+\sum_{j=1}^5 a_j u_j+\varepsilon_a}{\mathcal L},
 \qquad |u_j|\le1,\qquad |\varepsilon_a|\le e_a,
 \qquad w_a=e_a+\sum_{j=1}^5 |a_j|.
\]
Each \(u_j\) represents the same normalized coordinate in all
expressions, whereas each \(\varepsilon_a\) is an error term with its
own absolute bound. The midpoint is rounded down and the radius
rounded up so the affine axis contains the input interval. Bounds
valid on the original box may still be used. When multiplying two
such forms keep the constant and linear terms in the \(u_j\).
The two products of a constant with an error and the product of the
two nonconstant parts give an absolute remainder in numerator units
bounded by
\[
 \frac{|a_0|e_b+|b_0|e_a+w_aw_b}{\mathcal L}.
\]
Round its three terms up and add eleven units for the eleven floors in the constant and linear coefficients. Multiplication by a dyadic scalar requires six such units. For an interval multiplier add the product of its radius with the absolute bound of the other factor, rounded up. Affine division chooses a provisional form \(Z\) for \(A/B\) and bounds its error by \(\sup|A-ZB|/\inf B\). For a square root the analogous bound is \(\sup|A-Z^2|/(\inf\sqrt A+\inf Z)\) when the denominator is positive. An ordinary enclosing interval suffices if the approximation is unsuitable. In the two roots defining \(A,B\) in Section~\ref{middle}, their radicands are at least \(.95,.001\), respectively.

\subsubsection{Evaluating the polynomial and kernel bounds on a box}
The checker re-expands the polynomials by exact integer Horner substitution before rounding their coefficients outwards. The mean centers for \(Q_m\) are multiples of \(1/16\), the radius centers multiples of \(1/64\) and the centers for \(\beta\) multiples of \(1/96\). For each \(Q_i^*\) the code separately translates \(Q_i^*(y)/y\) after removing the zero constant term. This polynomial is defined at zero. To evaluate a divided difference of a monomial \(y^j\) on \(k\) nodes \(w_1,\ldots,w_k\) after translation, it uses
\[
 [w_1,\ldots,w_k]y^j=[X^{j-k+1}]\prod_{\ell=1}^k(1-w_\ell X)^{-1}.
\]
This follows by induction on \(k\) from the difference quotient, then by continuity at repeated nodes. Coefficients of negative powers are zero. The routine \texttt{homogeneous} multiplies these truncated series. For the bias, a Horner step \(L\mapsto(m-m_0)L+a\) sends \((L,D_L,E_L)\) to
\[
 \big((m-m_0)L+a,\ (m-m_0)D_L+L+x^2E_L,\ (m-m_0)E_L+D_L\big).
\]
The recurrence evaluates the normalized first and second differences
even on a box meeting \(x=0\).

In \texttt{transition.hpp}, \texttt{Preamble} and \texttt{Radial} supply the source and posterior terms of \eqref{eq:ABC}. Values stored for reuse belong to one fixed row. Equality of all six endpoints of the three relevant axes is required, either \((\tau,\omega,\sigma)\) or \((r,t,\sigma)\). In particular all uses of \(p,q,\rho\) in the posterior terms are through the same noise axis. For a tangent, \texttt{cut} in \texttt{state.hpp} uses a dyadic point \(y\in(0,1)\). Setting \(b_y=b(y)\) and \(w=b_y/(1+b_y\lambda_0(b_y))\), it computes
\[
 G(y)=b_y+(2y-1)w,\qquad G(1-y)=b_y-(2y-1)w,\qquad
 w'=\frac{(1-b_y^2\lambda_0'(b_y))b'(y)}{(1+b_y\lambda_0(b_y))^2}.
\]
Here \(b'(y)=1/\sqrt y-1/\sqrt{1-y}\). Differentiate both \(G(y)\) and \(G(1-y)\) with respect to \(y\).
Their tangents are global upper bounds by concavity. The coefficients
in \(\mathcal G\) are nonnegative, and \(C\) contains
\(-\mathcal G\). The tangents therefore give the required lower bound
in \eqref{eq:ABC}.

For \(r\) in a box with upper endpoint at most \(5/8\), write
\(C=hg_0+rC_1\) and evaluate \(C_1\) as in Section~\ref{sup:cancel}.
One can multiply back by \(r\). Alternatively, since the actual
radius is positive, divide the whole test by \(r\). If \(hg_0\ge0\),
replace \(1/r\) by the reciprocal of the upper endpoint or by the
lower bound
\[
 \frac1r\ge k_0(2-k_0r),\qquad
 \frac1r-k_0(2-k_0r)=\frac{(1-k_0r)^2}{r}
\]
for any dyadic \(k_0\). If \(hg_0\le0\), use the reciprocal of a
strictly positive lower endpoint. If the sign is uncertain, first
replace \(hg_0\) by its negative lower bound and again require a
strictly positive lower endpoint. Hence no uniform positive lower
bound for the true \(r\) is assumed.

\subsubsection{Positivity for an unbounded ratio}
Write \(W=h(1-t^2)\). The checker bounds \(z=W/x\) by ordinary intervals, rounding outwards and sometimes decreasing the lower bound. It uses an infinite upper endpoint whenever the interval for \(x\) meets zero or the upper bound reaches the internal cutoff \(2^{25}\). In either case the subsequent test covers the entire ray above the
lower endpoint.

It remains to check expressions of the form \(az^2+bz+c\).
One can take the lower ends of all three coefficient intervals
because \(z\ge0\). A sharper option subtracts each affine error and
evaluates the affine coefficients at the same vertex of
\([-1,1]^5\), using all \(32\) vertices. Indeed, for each fixed
\(z\) the resulting lower bound is affine in the five coordinates,
hence a convex combination of its vertex values. Proving positivity
for every \(z\) in the enclosing interval at each vertex therefore
suffices throughout the box. If a factor \(r\) remains outside the
coefficients as in \eqref{eq:ABC}, allow it to vary independently
over its enclosing interval and test both endpoints by affinity.
This enlarges the test domain, so a successful test remains sufficient.

In \texttt{tree.cpp}, \texttt{qpos} tests strict positivity on the
enclosing interval or ray. A quadratic with \(a<0\) can pass only on
a bounded interval, where its minimum occurs at an endpoint. When
\(a>0\), the derivative can locate the minimum at a finite endpoint.
If it does not, the sufficient conditions \(a>0,\ c>0,\ 4ac>b^2\)
give positivity on the whole real line. Monotonicity handles constant
and linear polynomials. Endpoint evaluations use Horner's rule with
downward rounding. An inconclusive test does not certify the box. For sharper bounds, \texttt{surface} may add
\[
 (u_0+u_1z)(W-xz)=0
\]
with any fixed dyadic multipliers. If \(x\) is bounded away from zero, \texttt{assess} can instead multiply by \(x^2\) to test \(cx^2+W(bx+aW)\), or, for \(a\ge0\), use the lower tangent after multiplication by \(x\),
\[
 x(az_0^2+bz_0+c)+(2az_0+b)(W-xz_0).
\]
The difference from \(x(az^2+bz+c)\) is \(ax(z-z_0)^2\ge0\),
since \(W=xz\). This is valid for every proposed dyadic \(z_0\).
In particular neither test imposes a relation between the rates at
which \(x,r,1-t\) may approach zero.

\begin{proof}[Completion of the proof of Proposition~\ref{trees:strict}]
Each row starts with the full unit cube of five parameters. The
function \texttt{rec} accepts a leaf if the dimension bounds exclude
every admissible observation in it or if one of the quadratic tests
certifies strict positivity throughout the leaf. Otherwise it splits
a coordinate interval at an interior dyadic point and requires both
closed children to pass. Floating-point scores may guide the choice
of multipliers or splitting axis. An unresolved leaf or a failed
split stops the calculation. Hence a successful tree proves the
assertion for every admissible point of its root, including points
on subdivision boundaries. The checker requires such a tree for
each of the \(286\) index pairs in each of the four bands. Together
with the row-wise lower bounds on \(\alpha_\pm\), this proves the
proposition.
\end{proof}

Together with the two stopping criteria and Lemma~\ref{prod}, this
establishes Proposition~\ref{inductive}. Applying it to the
complement of the original balanced function proves the inequality
and its equality statement for \(0.9\le\rho\le0.996\).

\section{The derivative at a zero: finite certificates}\label{sup:contact}

At a zero of \(F\) in \((0,9/10]\),
\(\mathbb E U=L\), and balance gives \(\mathbb E U^2=1\). These are
the first two moments of the transformed posterior for a dictator function. They constrain the fluctuation of \(U\)
but do not determine how its values vary across an edge of the cube.
That variation enters when we differentiate \(\mathbb E U\).

We isolate the linear Walsh part of the fluctuation because it accounts
for the entire variation of this transformed posterior for a dictator function. Parseval's identity
then bounds a third moment in terms of higher Walsh degrees.
We add a multiple of this constraint to the derivative estimate. The
resulting lower bound separates products at opposite vertices from
interactions between neighboring degrees. For degrees two through six
the latter estimate is a \(10\times10\) matrix inequality. A separate bound treats all higher
degrees at once. Lemma~\ref{contact:finite} states the resulting
finite tests.

\subsection{A moment constraint and a derivative identity}

Fix a zero as in Lemma~\ref{contact:lemma}. We use the notation
of Section~\ref{contact:section},
\[
 R=\sqrt{1-\rho^2}=2L^2-1,\qquad
 D=\frac{1-L^2}{L^2},\qquad
 \psi=\frac{U}{L}-1,\qquad V=\psi^2-D.
\]
Balance gives \(\mathbb E U^2=1\) at every correlation, whereas
\(F(\rho)=0\) gives \(\mathbb E U=L\) at the chosen correlation. Hence
\(\mathbb E\psi=0\), \(\mathbb E\psi^2=D\), and \(\mathbb EV=0\).
Since \(L^2=(1+R)/2\), we have
\[
 \sqrt D=\frac{\rho}{1+R},\qquad
 1-D=\frac R{L^2}>0,\qquad
 T_\rho g=U^2-1=L^2(2\psi+V).
\]
When \(g(x)=\pm x_i\), \(\psi=\sqrt D\,g\) takes just two opposite
values. Thus \(V=0\) for either orientation of the dictator. The identity for
\(T_\rho g\) explains why the Walsh coefficients of \(\psi\) and \(V\)
will occur in pairs.

\paragraph{The constraint from Parseval's identity.}
Write \(Y_i=\Pi_i\psi\), \(Q_i=\Pi_i V\), and
\(v_i=(Y_i,Q_i)^\top\), where \(\Pi_i\) denotes projection onto Walsh
degree \(i\) as in Section~\ref{spectral}. Inner products and norms on
the cube use uniform probability. On the one hand,
\[
 L^{-4}\|T_\rho g\|_2^2=\|2\psi+V\|_2^2
 =4D+4\mathbb E\psi^3+\|V\|_2^2.
\]
On the other hand, \(\rho^i\Pi_i g=L^2(2Y_i+Q_i)\). Using
\(\|g\|_2^2=1\) and \(\rho^2=4L^4D\) gives
\[
 4D=L^{-4}\rho^2
      =\sum_{i\ge1}\rho^{2-2i}\|2Y_i+Q_i\|_2^2 .
\]
Subtracting the two spectral expansions yields
\[
 4\mathbb E\psi^3+\|V\|_2^2+
 \sum_{i\ge2}(\rho^{2-2i}-1)\|2Y_i+Q_i\|_2^2=0 .
\]
The last sum is exactly \(\mathcal D_\rho/L^4\), where
\(\mathcal D_\rho\) is the second-moment deficit in~\eqref{eq:deficit}.
Because \(f\) is not a dictator and \(0<\rho<1\), this
deficit is positive. Thus \(2Y_i+Q_i\ne0\) for some \(i\ge2\).

For \(i\ge2\), the weights \(\rho^{2-2i}-1\) diverge as
\(\rho\downarrow0\). The finite test must also cover this end of the
parameter range. Choose \(\rho_*\in(\rho,1)\) bounded away from zero,
as in Lemma~\ref{contact:finite}, and replace each weight by
\(c_i=\rho_*^{2-2i}-1\). Each squared norm is nonnegative and each
new weight is strictly smaller. Since at least one squared norm is
positive, the resulting sum, including the cubic and quartic terms,
is strictly negative.

We next express the cubic moment in a form adapted to multiplication by
a linear function. Split \(\psi=e+o\) into its even and odd parts under
simultaneous reversal of all signs, so
\[
 e(x)=\frac{\psi(x)+\psi(-x)}2,\qquad
 o(x)=\frac{\psi(x)-\psi(-x)}2.
\]
A Walsh character of degree \(i\) changes by the factor \((-1)^i\)
under this reversal. In particular \(e\) contains the even degrees and
\(o\) the odd degrees. Separate the linear part of \(o\) by writing
\[
 A=Y_1=\sum_j a_j x_j,\qquad h=o-A,\qquad B=\psi-A=e+h .
\]
The even and odd parts of \(V\) are \(V_e=e^2+o^2-D\) and \(V_o=2eo\).
Define
\[
 d=\langle e,V\rangle,\qquad
 \theta=\mathbb E e^3,\qquad \eta=\langle h,V\rangle .
\]
By parity, \(d=\theta+\mathbb E eo^2\) and
\(\mathbb E\psi^3=\theta+3\mathbb E eo^2=3d-2\theta\). Also
\(\langle A,V\rangle=\langle o,V_o\rangle-\eta=2(d-\theta)-\eta\).
The relaxed moment constraint therefore reads
\begin{equation}\label{contact:constraint}
 \mathcal C=12d-8\theta+\|V\|_2^2+
 \sum_{i\ge2}c_i\|2Y_i+Q_i\|_2^2<0.
\end{equation}

\paragraph{Entropy production along the noise semigroup.}
For a function \(H\) on the cube define
\[
 \partial_jH(x)=\tfrac12\bigl(H(x_{j\leftarrow 1})
                              -H(x_{j\leftarrow-1})\bigr),
 \qquad \nabla H=(\partial_jH)_j,
\]
where \(x_{j\leftarrow b}\) replaces coordinate \(j\) by \(b\).
The bilinear form \(\mathbb E\nabla H\cdot\nabla K\) is the Dirichlet
form on the cube in this normalization. A character containing \(j\)
loses that coordinate under \(\partial_j\), and all other characters
are annihilated. Orthogonality thus gives
\[
 \mathbb E\nabla H\cdot\nabla K
   =\sum_{i\ge1}i\langle\Pi_iH,\Pi_iK\rangle .
\]
Since \(\rho\partial_\rho T_\rho\) has multiplier \(i\rho^i\) in
degree \(i\), the chain rule applied to \(U^2=1+T_\rho g\) gives
\[
 \rho(\mathbb E U)'=
 \tfrac12\langle\rho\partial_\rho T_\rho g,1/U\rangle
 =\tfrac12\sum_j\langle\partial_j(U^2),\partial_j(1/U)\rangle
 =-\mathbb E\frac{|\nabla U|^2}{U}.
\]
For the last step, let \(u,v\) be the two edge values of \(U\).
Then the contribution \(\tfrac12\partial_j(U^2)\partial_j(1/U)\)
equals
\[
 -\left(\frac{u-v}{2}\right)^2\frac{1/u+1/v}{2}.
\]
Averaging \(-(\partial_jU)^2/U\) over those two vertices gives the
same expression, since \(\partial_j U\) is constant on the edge.
This proves the last equality in the derivative formula.

Differentiating \(L^2=(1+R)/2\) gives \(\rho L'=-L(1-L^2)/R\).
Consequently the quantity whose positivity we must prove is
\[
 I:=\frac{-\rho R F'(\rho)}{L^3}
 =(1-D)\mathbb E\frac{|\nabla\psi|^2}{1+\psi}-D .
\]
\paragraph{Centering the gradient.}
When \(g(x)=\pm x_i\), the gradient of \(\psi\) is the constant vector
\(a=(a_j)_j\) and \(\psi^2=D\). To separate this contribution from
the derivative, subtract \(a(1-\psi^2)/(1-D)\) from \(\nabla\psi\).
The factor \(1-\psi^2\) cancels the denominator \(1+\psi\) in the
cross term when we expand the square. Put
\[
 w=|a|,\quad \xi=\frac{w^2}{1-D},\quad
 G=\nabla B+\frac{aV}{1-D}
 =\nabla\psi-\frac{a(1-\psi^2)}{1-D}.
\]
For each \(j\), the mean of \(\partial_j\psi\) is \(a_j\), and
\(2\mathbb E\psi\partial_j\psi=\mathbb E\partial_j(\psi^2)
=\langle x_j,V\rangle\) by averaging along the edge. Thus
\[
 \mathbb E a\cdot\nabla\psi=w^2,\qquad
 2\mathbb E\psi(a\cdot\nabla\psi)=\langle A,V\rangle .
\]
Expanding the square and using
\(\mathbb E(1+\psi)(1-\psi)^2=1-D+\mathbb E\psi^3\) gives
\begin{align*}
 (1-D)\mathbb E\frac{|G|^2}{1+\psi}
 &= I+D-2\mathbb E(1-\psi)(a\cdot\nabla\psi)
        +\xi\mathbb E(1+\psi)(1-\psi)^2\\
 &= I+D-w^2+\langle A,V\rangle+\xi\mathbb E\psi^3 .
\end{align*}
Since \(D-w^2=\|B\|_2^2\), substituting the two cubic identities yields
\begin{equation}\label{contact:I}
 I=-\|B\|_2^2-(2+3\xi)d+(2+2\xi)\theta+\eta
       +(1-D)\mathbb E\frac{|G|^2}{1+\psi}.
\end{equation}

\subsection{Testing the weighted Dirichlet form}

The two cubic coefficients in~\eqref{contact:I} depend on \(w\), the
norm of the first Walsh projection. Their dependence on \(\xi\) disappears
if we add a multiple of~\eqref{contact:constraint}. Indeed, the
coefficient of \(\xi\) in~\eqref{contact:I} is \(-3d+2\theta\), whereas
the cubic part of \(\mathcal C\) is \(4(3d-2\theta)\). Choose
\(\gamma_0>0\) and put \(\gamma=\gamma_0+\xi/4\).
By~\eqref{contact:constraint}, \(I_\gamma:=I+\gamma\mathcal C<I\).
It therefore suffices to prove \(I_\gamma\ge0\). We have
\begin{align}
 I_\gamma={}&-\|B\|_2^2+(-2+12\gamma_0)d+(2-8\gamma_0)\theta+\eta
       +(1-D)\mathbb E\frac{|G|^2}{1+\psi}\notag\\
 &+\gamma\left(\|V\|_2^2+\sum_{i\ge2}c_i\|2Y_i+Q_i\|_2^2\right).
 \label{contact:adjusted}
\end{align}
The parameter \(\gamma_0\) and the other free parameters below depend
only on \(\rho\). The bounds will hold uniformly for
\(0\le w\le\sqrt D\), the range permitted by \(D-w^2=\|B\|_2^2\).

\paragraph{A test vector field.}
We next bound the weighted square of \(G\) in~\eqref{contact:adjusted}.
The test field has two parts. The first is \(\nabla B\), whose energy
assigns weight \(i\) to degree \(i\). In the second, we divide the
gradient of each degree by \(i\). Its inner product with \(\nabla B\)
then gives an unweighted sum of inner products of Walsh projections.
For \(i\ge2\) choose \(s_i,q_i\), with \(q_2=0\) and
\((s_i,q_i)=(19/10,0)\) for \(i\ge7\). Set
\[
 W_i=s_iY_i+q_iQ_i,\quad
 P=\sum_{i\ge2}\frac{\nabla W_i}{i},\quad
 N=\nabla B,\quad J=tN+\sqrt2 P .
\]
Here \(t\) is a free scalar, unrelated to semigroup time. Projections above the dimension \(n\)
are understood to be zero, so all sums are finite. The scalar
coefficients are defined in every degree. Write
\[
 r=\frac{R}{\sqrt2 L},\qquad \nu=t-\frac{t^2}{4},\qquad
 M=\sqrt2+t(1/\sqrt2-L).
\]
The weighted gradient term in~\eqref{contact:adjusted} equals
\(r\mathbb E[\sqrt2\,|G|^2/U]\). Completing the square in \(G\)
gives the first inequality below for any vector field \(J\). The
second uses the particular field \(J=tN+\sqrt2 P\).
\begin{align}
 \frac{\sqrt2}{U}|G|^2
 &\ge G\cdot J-\frac{U}{4\sqrt2}|J|^2 \notag\\
 &\ge \nu|N|^2+(M-tL\psi)N\cdot P-\tfrac12|P|^2
        +\frac{V}{1-D}\,a\cdot J .\label{contact:test}
\end{align}
For the second inequality write
\[
 |J|^2=|tN-\sqrt2 P|^2+4\sqrt2\,t\,N\cdot P .
\]
In the negative square term we can replace \(U/\sqrt2\) by its
upper bound one. The remaining cross term has no fixed sign. Keeping
its coefficient \(U=L(1+\psi)\) gives the term
\(-tL(1+\psi)N\cdot P\).

\paragraph{Terms involving the fluctuation \(\psi\).}
By the Dirichlet form identity,
\[
 \mathbb E|N|^2=\sum_{i\ge2} i\|Y_i\|_2^2,\qquad
 \mathbb E N\cdot P=\sum_{i\ge2}\langle Y_i,W_i\rangle,\qquad
 \mathbb E|P|^2=\sum_{i\ge2}\frac{\|W_i\|_2^2}{i}.
\]
To evaluate the remaining mixed term, note that \(P_j\) is
independent of \(x_j\). Averaging along that edge gives
\(2\mathbb E H(\partial_jH)P_j=\mathbb E\partial_j(H^2)P_j\).
Since \(N=\nabla\psi-a\) and \(\psi=A+B\), it follows that
\[
 \mathbb E\psi N\cdot P
 =\tfrac12\mathbb E\nabla(\psi^2)\cdot P
  -\tfrac12\mathbb E\nabla(A^2)\cdot P-\mathbb E B(a\cdot P).
\]
The first term uses \(\Pi_i(\psi^2)=Q_i\) for \(i\ge2\).
In the second, \(A^2\) has only degrees zero and two, and
\(W_2=s_2Y_2\) since \(q_2=0\). Thus
\(\langle A^2,W_2\rangle=s_2\mathbb E A^2e\), and
\begin{equation}\label{contact:gradient}
 \mathbb E\psi N\cdot P
 =\tfrac12\sum_{i\ge2}\langle Q_i,W_i\rangle
  -\tfrac{s_2}2\mathbb E A^2e-\mathbb E B(a\cdot P).
\end{equation}
\paragraph{Separating products involving \(A\).}
A product with the linear function \(A\) couples neighboring Walsh
degrees, so it can be retained in a matrix estimate. We rewrite the
cubic terms to separate these products from the terms that will be
bounded at each vertex. First \(A=o-h\) gives
\[
 \mathbb E A^2 e=d-\theta-\eta+\mathbb E eh^2,
 \qquad \eta=2\mathbb E eoh.
\]
For an adjustable parameter \(\kappa\), add
\(\kappa(\mathbb E eh^2+\mathbb E Aeh-\eta/2)=0\) to obtain
\begin{align}
 \frac{ts_2}2\mathbb E A^2e
 &=\frac{ts_2}2(d-\theta)-\frac{ts_2+\kappa}2\eta
 +\left(\frac{ts_2}2+\kappa\right)\mathbb E eh^2
 +\kappa\mathbb E Aeh .\label{contact:cubic}
\end{align}
A second adjustment uses \(V_o=2eo\), which gives the pointwise identity
\begin{equation}\label{contact:exchange}
 \big(2e^2 o+hV_e\big)(o-h)=A(eV_o+hV_e).
\end{equation}
To adjust the contribution of each type of term, add \(\Gamma\)
times the expected difference of the two sides to the lower bound,
where \(\Gamma\) is a real parameter. We keep the left side in the
pointwise estimate.
The subtracted term is \(-\Gamma\mathbb E ABV\), since
\(B=e+h\), \(V=V_e+V_o\), and \(\mathbb E A(eV_e+hV_o)=0\)
by parity.

\subsection{Coupling adjacent Walsh degrees}

For a character \(\chi_S\), multiplication by \(x_j\) either deletes
\(j\) from \(S\) or adds it. The part that lowers the degree is
\(\partial_j\chi_S\). Consequently, if \(b_i\) and \(b_{i+1}\) are
homogeneous of the indicated degrees, then
\[
 \mathbb E A b_{i+1}b_i
   =\langle \Pi_i(A b_{i+1}),b_i\rangle
   =\mathbb E b_i(a\cdot\nabla b_{i+1}).
\]
For two degrees that differ by any amount other than one, the analogous
expectation vanishes by orthogonality.

\paragraph{Degree one.}
Because \(B\) starts at degree two, the only degree-one term still
to be paired with another level is \(Q_1\). The degree-one part of
\(J\) equals \((t+s_2/\sqrt2)\nabla Y_2\), and
\(\Pi_1(AB)=a\cdot\nabla Y_2\). Hence the terms involving \(Q_1\)
from~\eqref{contact:test} and the subtracted side
of~\eqref{contact:exchange} combine to give
\[
 2r\ell\,\mathbb E Q_1(a\cdot\nabla Y_2),\qquad
 \ell=\frac{t+s_2/\sqrt2}{2(1-D)}-\frac{\Gamma}{2r}.
\]
We use \(Q_1=2\Pi_1(eo)=2\Pi_1(eA+eh)\).
For \(\alpha>0\) and \(T\in\mathbb R\),
\[
 a\cdot\nabla Y_2=\Pi_1(Ae)
   =Q_1/2-\Pi_1\big((e+T/\alpha)h\big)
\]
because \(\Pi_1h=0\). Thus \(T\) can be chosen later in the pointwise estimate. Substitute
this identity in the term involving \(Q_1\), apply
\(2|\ell uv|\le\ell^2u^2/\alpha+\alpha v^2\), and use that the
projection \(\Pi_1\) is a contraction in \(L^2\). The resulting
lower bound is
\begin{equation}\label{contact:young}
 r(\ell-\ell^2/\alpha)\|Q_1\|_2^2
 -r\alpha\,\mathbb E(e+T/\alpha)^2h^2 .
\end{equation}

\paragraph{Degrees two and above.}
For \(i\ge2\) let \(C_i=(a\cdot\nabla)/(w\sqrt{i+1})\) on degree
\(i+1\), with \(C_i=0\) when \(w=0\). This map into degree \(i\)
is a contraction. Indeed, by Cauchy--Schwarz and the Dirichlet
form identity,
\[
 \|a\cdot\nabla b_{i+1}\|_2^2
 \le w^2\mathbb E|\nabla b_{i+1}|^2
 =w^2(i+1)\|b_{i+1}\|_2^2 .
\]
Apply \(C_i\) to each component of \(v_{i+1}\). The coefficients of
\(Y_{i+1},Q_{i+1}\) in \(W_{i+1}/(i+1)\) are denoted by
\(\beta_i,\delta_i\), respectively. Set
\[
 \beta_i=s_{i+1}/(i+1),\qquad \delta_i=q_{i+1}/(i+1),
 \qquad \mu=w/(1-D).
\]
Define
\[
 \mathcal M(\beta,\delta)=
 \begin{pmatrix}
 Lw(t\beta+\kappa)&\mu(t+\sqrt2\beta)-\Gamma w/r\\
 Lwt\delta-\Gamma w/r&\sqrt2\mu\delta
 \end{pmatrix},\qquad M_i=\mathcal M(\beta_i,\delta_i).
\]
The coupling between \(i\) and \(i+1\) is
\begin{equation}\label{contact:link}
 r\sqrt{i+1}\,\mathbb E(C_i v_{i+1})^\top M_i v_i .
\end{equation}
To see how the entries arise, write
\((Y,Q)=(Y_i,Q_i)\), \((Y',Q')=C_i v_{i+1}\) and
\(W'=\beta_iY'+\delta_i Q'\). After dividing by \(r\sqrt{i+1}\),
the four contributions to the integrand in~\eqref{contact:link} are
\[
\begin{array}{c|l}
 \text{term in the lower bound} &\text{contribution}\\ \hline
 rtL\mathbb E B(a\cdot P) & tLwYW'\\
 rL\kappa\mathbb E Aeh & L\kappa w YY'\\
 r\mathbb E V(a\cdot J)/(1-D) & \mu Q(tY'+\sqrt2 W')\\
 -\Gamma\mathbb E ABV & -(\Gamma w/r)(Y'Q+Q'Y).
\end{array}
\]
For the second row exactly one of the two neighboring degrees is even,
so one belongs to \(e\) and the other to \(h\). In the last row either
\(B\) or \(V\) can have the higher degree. These two possibilities
give the two off-diagonal corrections in \(M_i\).

\subsection{Separating pointwise and spectral estimates}

After the neighboring degrees have been paired, the remaining products
involve \(e,o,h\) at a single vertex. We bound them by a polynomial
whose expectation can be computed degree by degree. The squares of
\(e,h,V_e,V_o\) and the products \(eV_e,hV_o\) have this property.
We include one cubic term, \(e^3\), to cancel the term in
\(\theta=\mathbb E e^3\).
Choose \(d_1,d_2,d_3,d_5,d_6,d_7\) and set
\[
 d_4=8\gamma_0+rLts_2/2-2,\qquad b_*=L(ts_2/2+\kappa),
 \qquad \sigma=1/(\sqrt2L).
\]
The finite certificate must establish the following inequality in
three real variables \(x,\omega,H\).
\begin{align}
 &r[b_*x-\alpha(x+T/\alpha)^2]H^2
    +\Gamma(2x^2\omega+zH)(\omega-H)\notag\\
 &\hspace{8mm}\ge d_1x^2+d_2H^2+d_3xz+d_4 x^3+d_5z^2
                   +4d_6x^2\omega^2-2d_7x\omega H.\label{contact:point}
\end{align}
The domain is \(H\in\mathbb R,\ z=x^2+\omega^2-D,\
0\le1+x\pm\omega\le2\sigma\). Indeed, at a vertex \(X\), setting
\((x,\omega,H)=(e(X),o(X),h(X))\) gives \(z=V_e(X)\), and
\(1+x\pm\omega\) are \(U(X)/L\) and \(U(-X)/L\). Both lie in
\((0,2\sigma)\). We impose no additional constraint on \(H\).
The left side collects the pointwise terms from
\eqref{contact:cubic}, \eqref{contact:exchange} and \eqref{contact:young}.
Using \(2x\omega=V_o(X)\), we find that the right side has expectation
\[
 d_1\|e\|_2^2+d_2\|h\|_2^2+d_3d+d_4\theta+
 d_5\|V_e\|_2^2+d_6\|V_o\|_2^2-d_7\eta.
\]

Substituting in~\eqref{contact:adjusted} cancels the coefficient of
\(\theta\), since \(2-8\gamma_0-rLts_2/2+d_4=0\). Within each
remaining degree the lower bound is a quadratic form in \(Y_i,Q_i\).
The coefficients of \(Y_i^2,Y_iQ_i,Q_i^2\), before adding the spectral
weight \(c_i\) and the gradient terms, are as follows.
\[
\begin{array}{c|ccc}
 j & K_j & E_j & G_j\\ \hline
 e & d_1-1 & -2+12\gamma_0+rLts_2/2+d_3 & \gamma+d_5\\
 o & d_2-1 & 1-rL(ts_2+\kappa)/2-d_7 & \gamma+d_6 .
\end{array}
\]
Here \(d=\sum_{i\ge2,\ i\ {\rm even}}\langle Y_i,Q_i\rangle\) and
\(\eta=\sum_{i\ge3,\ i\ {\rm odd}}\langle Y_i,Q_i\rangle\).
For \(j=e\) when \(i\) is even and \(j=o\) otherwise,
define the symmetric matrix \(D_i\) by its quadratic form
\begin{align}
 (Y,Q)D_i(Y,Q)^\top
 &=K_jY^2+E_jYQ+G_jQ^2+\gamma c_i(2Y+Q)^2 \notag\\
 &\quad+r\left(\nu iY^2+MYW-\frac{tL}2QW-\frac{W^2}{2i}\right),
 \qquad W=s_iY+q_iQ .\label{contact:diagonal}
\end{align}
Here \(Y,Q\) are scalar arguments. The four terms in parentheses
come respectively from \(|N|^2\), \(N\cdot P\),
\(\psi N\cdot P\) via~\eqref{contact:gradient}, and \(|P|^2\)
in~\eqref{contact:test}. The coefficient of \(\|Q_1\|_2^2\) includes
the contribution from~\eqref{contact:young}. Thus, with
\(C_0=\gamma+d_6+r(\ell-\ell^2/\alpha)\), we have
\begin{equation}\label{contact:assembled}
 I_\gamma\ \ge\ C_0\|Q_1\|_2^2+\sum_{i\ge2}\mathbb E[v_i^\top D_i v_i]
     +r\sum_{i\ge2}\sqrt{i+1}\,\mathbb E[(C_i v_{i+1})^\top M_i v_i] .
\end{equation}

\subsection{A finite test for every dimension}

The quadratic form in~\eqref{contact:assembled} only couples
neighboring degrees, but its blocks act on spaces whose dimensions
grow with \(n\). For each pair of degrees \(i,i+1\) with \(i\ge6\)
we charge the cross term to its two diagonal blocks. We keep the exact
couplings between degrees two through six. Each of these five degrees
contributes two components, which accounts for the size of the
remaining matrix.

For the first step we use the positive definite matrix \(S\) and the
associated correction \(\mathcal B\) given by
\[
 S=\tfrac15\begin{pmatrix}9&2\\2&1\end{pmatrix},
 \qquad \mathcal B(\beta)=\tfrac r2 \mathcal M(\beta,0)^\top S^{-1}\mathcal M(\beta,0).
\]
Let \(\mathcal H\) be the symmetric block tridiagonal matrix with
diagonal \(D_2,D_3,D_4,D_5,D_6-\mathcal B(\beta_6)\) and subdiagonal
\(r\sqrt{i+1}\,M_i/2\) for \(2\le i\le5\), in order.

The free parameters are \(\gamma_0,\kappa,\alpha,T,t,\Gamma\),
\(d_1,d_2,d_3,d_5,d_6,d_7\), \(s_2,\ldots,s_6\) and
\(q_3,\ldots,q_6\). The remaining \(s_i,q_i\) were fixed when defining
the test vector field. The parameter \(w\) is determined by the function
and will range over its entire admissible interval.

\begin{lemma}[Finite tests for the derivative]\label{contact:finite}
For every \(0\le\rho\le9/10\) there is a choice of
\(\rho_*\in(\rho,1)\) and the free parameters with \(\gamma_0>0\)
such that simultaneously for all
\(w=\chi\sqrt D,\ 0\le\chi\le1\), one has
\(\alpha,\gamma,C_0>0,\ \nu>1/2\), the inequality
\eqref{contact:point} holds throughout its domain,
\(\mathcal H\succ0\), and for \(i=7,8\)
\begin{equation}\label{contact:tail}
 \gamma\rho_*^{2-2i}c_3>r/5,\qquad
 D_i-\tfrac{ri}{2}S-\mathcal B(\beta)\succ0
 \quad(\beta=0,\ \beta_i).
\end{equation}
\end{lemma}

\begin{proof}[Proof of Lemma~\ref{contact:lemma} given Lemma~\ref{contact:finite}]
\emph{The tail starting at degree seven.}
For \(i\ge6\) we have \(\delta_i=0\). Use the inequality
\(2u^\top v\ge-u^\top S u-v^\top S^{-1}v\), which follows by
expanding \(\|S^{1/2}u+S^{-1/2}v\|^2\), with
\(u=\sqrt{i+1}\,C_i v_{i+1}\) and \(v=M_i v_i\). The coupling
in~\eqref{contact:link} is bounded below by
\[
 -\tfrac{r(i+1)}2\mathbb E v_{i+1}^\top S v_{i+1}
 -\mathbb E v_i^\top \mathcal B(\beta_i)v_i.
\]
Indeed \(C_i\) commutes with \(S^{1/2}\) and contracts the \(L^2\)
norm of each component. At degree six the estimate applies only to the link with degree
seven and costs \(\mathcal B(\beta_6)\). At each degree \(i\ge7\)
both neighbors contribute, leaving the matrix
\[
 T_i(\beta_i),\qquad
 T_i(\beta)=D_i-\tfrac{ri}2S-\mathcal B(\beta),\qquad
 \beta_i=\frac{19}{10(i+1)} .
\]
For any fixed vector, the quadratic form of \(\mathcal B(\beta)\)
is a positive multiple of the squared norm of an affine function
of \(\beta\). Thus \(T_i(\beta)\) is concave in the quadratic form
order. Lemma~\ref{contact:finite} gives \(T_i(\beta)\succ0\)
throughout \([0,\beta_i]\) for \(i=7,8\).

To pass from \(i\) to \(i+2\), keep \(\beta\) fixed. The parity
is unchanged and \(W=(19/10)Y\) in both forms. Using
\(c_{i+2}-c_i=\rho_*^{2-2i}c_3\), the quadratic form of
\(T_{i+2}(\beta)-T_i(\beta)\) at \((Y,Q)\) is
\[
 \left(\gamma\rho_*^{2-2i}c_3-r/5\right)(2Y+Q)^2
 +r\left(2\nu-1+\tfrac{(19/10)^2}2(1/i-1/(i+2))\right)Y^2 .
\]
We used \((Y,Q)S(Y,Q)^\top=Y^2+(2Y+Q)^2/5\).
The first coefficient is positive for \(i=7,8\) by
\eqref{contact:tail} and increases thereafter since \(\rho_*<1\).
The second is positive because \(\nu>1/2\).
As \(\beta_{i+2}\le\beta_i\), positivity on \([0,\beta_i]\) implies
positivity for the next degree of the same parity on
\([0,\beta_{i+2}]\). Induction from seven and eight gives
\(T_i(\beta_i)\succ0\) throughout the tail.

\emph{The five remaining degrees.}
Let \(\mathcal W_i\) be the space of degree-\(i\) functions, interpreted
as the zero space if \(i>n\). For \(i=2,\ldots,6\) we construct
isometries \(\iota_i:\mathcal W_i\to\mathcal E\) into a common Euclidean
space with the property
\[
 \langle\iota_i b,\iota_{i+1}c\rangle
 =\langle b,C_i c\rangle
 \qquad(b\in\mathcal W_i,\ c\in\mathcal W_{i+1},\ 2\le i\le5).
\]
Start with the identity on \(\mathcal W_2\) and enlarge the common
space at each step. Given \(\iota_i\), set
\[
 \iota_{i+1}v=\iota_i C_i v\ \oplus\ (\mathrm{Id}-C_i^*C_i)^{1/2}v,
\]
using a fresh orthogonal summand and extending all previous maps by zero.
Contractivity gives \(\mathrm{Id}-C_i^*C_i\succeq0\).
The two squared norms add to \(\|v\|_2^2\), and only the first
summand contributes to the inner product with \(\iota_i b\).
This proves the required property. We need no control on inner products
between nonadjacent images.

Apply each \(\iota_i\) to the two components of \(v_i\).
For each vector of an orthonormal basis of \(\mathcal E\), collect the two coordinates
in each of the five degrees to form a vector in \(\mathbb R^{10}\).
Summing the quadratic form of \(\mathcal H\) on these vectors recovers
exactly the remaining five-degree expression. The diagonal terms agree
by isometry and the cross terms agree by the displayed inner product
identity. In particular the factor \(1/2\) in the subdiagonal blocks
accounts for the two copies of each cross term.

Thus the contribution from degrees two through six is nonnegative.
The tail blocks are positive definite and \(C_0>0\), so
\eqref{contact:assembled} gives \(I_\gamma\ge0\). In particular,
\[
 I\ge-\gamma\mathcal C
   =\gamma\sum_{i\ge2}\bigl(\rho^{2-2i}-\rho_*^{2-2i}\bigr)
                       \|2Y_i+Q_i\|_2^2>0.
\]
Since \(\rho R>0\), this proves \(F'(\rho)=-L^3I/(\rho R)<0\).
\end{proof}

\subsection{Verification of the finite inequalities}

\begin{proof}[Computer-assisted proof of Lemma~\ref{contact:finite}]
The certificate consists of two integer rows, \(a\) and \(b\). The
table displays their 21 entries in three groups of seven. Interpolation
between the rows gives a fixed choice of parameters for each
correlation. That choice must work for the entire allowed range of
\(w\).
\[
\begin{array}{c|rrrrrrr}
 &\gamma_0 &\kappa &\alpha &T &d_1 &d_2 &s_2\\ \hline
 a&1600&4500&15000&13500&-1700&-13700&18000\\
 b&1831&-7908&9970&6188&-3108&-5284&23675\\[3pt]
 &s_3&s_4&s_5&s_6&q_3&q_4&q_5\\ \hline
 a&19000&19000&19000&19000&0&0&0\\
 b&16192&-6297&-9449&-21046&-3391&-13348&-6342\\[3pt]
 &q_6&t&\Gamma&d_3&d_5&d_6&d_7\\ \hline
 a&0&15000&0&0&-250&0&0\\
 b&-32694&11000&5217&-3426&-896&1461&4557
\end{array}
\]
The same two rows occur in \texttt{contact/weights.txt}.
The program \texttt{contact/check.py} checks the resulting inequalities
using polynomial operations and integer comparisons.

\paragraph{Rational parametrization.}
The radicals in \(R\) and \(L\) can be removed simultaneously.
Indeed, writing \(\rho=\sin(4\varphi)\) gives \(R=\cos(4\varphi)\)
and \(L=\cos(2\varphi)\) for \(0\le\varphi\le\pi/8\).
The substitution \(v=\tan\varphi\) motivates the rational formulas
below. No trigonometric evaluation is required. Put
\[
 A_v=1-v^2,\quad B_v=1+v^2,\quad C_v=A_v^2-4v^2,\qquad
 \rho(v)=4v A_v/B_v^2 .
\]
On \(0\le v\le3/10\) all three polynomials are positive and
\(\rho'(v)=4C_v/B_v^3>0\). Since \(1-\rho(v)^2=C_v^2/B_v^4\),
\[
 R=\frac{C_v}{B_v^2},\quad L=\frac{A_v}{B_v},\quad
 \sqrt D=\frac{2v}{A_v},\quad
 \frac{1}{1-D}=\frac{A_v^2}{C_v},\quad
 r=\frac{\sqrt2 C_v}{2A_vB_v},\quad
 \sigma=\frac{\sqrt2 B_v}{2A_v}.
\]
Set \(w=\chi\sqrt D\) for \(0\le\chi\le1\). At \(v=0\) this gives
\(w=0\) for every \(\chi\). The increasing map \(\rho(v)\) takes
\(0\) to \(0\) and \(23/80\) to a value greater than \(9/10\).
Thus the rectangle \([0,23/80]\times[0,1]\) in \((v,\chi)\)
covers the correlation range and all admissible first-level norms.
Throughout this rectangle use
\[
 \tau=(80v/23)^2,\qquad
 \text{parameters}=\frac{(1-\tau)a+\tau b}{10^4},\qquad
 \rho_*^2=\frac{12}{25}+4v^2.
\]
The checker verifies \(\rho_*^2-\rho(v)^2>0\) by the coefficient test below.
Also \(\rho_*^2\le 12/25+4(23/80)^2=1297/1600<41/50\).

The class \texttt{P} uses sparse polynomials with coefficients
\(a+b\sqrt2\) for integers \(a,b\). Addition clears denominators and
multiplication convolves the arrays using \((\sqrt2)^2=2\).
Denominators are positive integers times powers of \(A_v,B_v,C_v\),
\(25\rho_*^2\) and the numerator of \(\alpha\).
The checker proves \(\alpha>0\) before using its reciprocal.
The routine \texttt{matrix} clears a common denominator for all entries.
A common positive integer factor may then be removed.
For unlike signs of \(a,b\), comparison of \(a^2\) with \(2b^2\)
settles the sign of \(a+b\sqrt2\).
The second indeterminate in the program, named \texttt{x}, denotes
\(\chi\) in the matrix tests. It denotes the variable \(y\) of the
triangle parametrization in the pointwise test below.

\paragraph{The coefficient test.}
For a scalar or symmetric matrix polynomial \(P\) of degree at most \(n\)
on \([l/d,h/d]\), form
\[
 [d(1+z)]^n P\left(\frac{l+hz}{d(1+z)}\right).
\]
The routines \texttt{line} and \texttt{project} expand this expression
by the binomial theorem. A degree-\(i\) monomial contributes its
coefficient times \((l+hz)^i[d(1+z)]^{n-i}\).
If every coefficient is positive, or positive definite for matrices,
then so is \(P\) throughout the closed interval. In fact the
substitution maps \(0\le z<\infty\) onto \([l/d,h/d)\).
At the right endpoint, the coefficient of \(z^n\) is \(d^nP(h/d)\).
For a matrix, apply the same reasoning to its quadratic form on each
nonzero vector. We apply the test first in \(v\). Each resulting
coefficient can be tested on its own subdivision of the remaining
variables, since positivity of each coefficient holds throughout their
common domain.

\paragraph{Scalar and matrix assertions.}
The two rows and \(0\le\tau\le1\) give
\(\gamma\ge\gamma_0\ge4/25\) and \(1\le t\le3/2\), hence \(\nu>1/2\).
Since \(r=R/\sqrt{1+R}<1\), for every \(i\ge7\)
\[
 \gamma\rho_*^{2-2i}c_3\ \ge\
 \tfrac4{25}(41/50)^{-6}\big((41/50)^{-2}-1\big)>1/5>r/5.
\]
In addition to the bound \(\rho_*^2>\rho(v)^2\), the routine
\texttt{assertions} checks \(\alpha>0\) and the value of \(C_0\) at
\(\chi=0\). Only \(\gamma=\gamma_0+\xi/4\) in \(C_0\) depends on
\(\chi\), so the value at zero is its minimum. In the matrix tests we
retain the full dependence on \(\gamma\). The entries have degree at
most two in \(\chi\).

To relate the code to~\eqref{contact:link}, let \((J,K)\) and
\((Y,Q)\) be scalar pairs in the higher and lower degrees respectively.
Here \(J\) is a scalar argument, distinct from the vector field used
earlier. With \(W=\beta J+\delta_i K\), the function \texttt{cross}
returns the bilinear form
\begin{align*}
 r(J,K)\mathcal M(\beta,\delta_i)(Y,Q)^\top
 =w\left[
 rL(tYW+\kappa JY)
 +\frac{rQ}{1-D}(tJ+\sqrt2 W)-\Gamma(JQ+KY)
 \right].
\end{align*}
For \(i\ge6\) put \(b=r\mathcal M(\beta,0)(Y,Q)^\top\), obtained by
testing the two coordinate vectors for \((J,K)\).
The correction subtracted from the diagonal form is
\((b_1^2-4b_1b_2+9b_2^2)/(2r)\), since
\(S^{-1}=\left(\begin{smallmatrix}1&-2\\-2&9\end{smallmatrix}\right)\).
The function \texttt{form} includes the further subtraction
\(ri(Y^2+(2Y+Q)^2/5)/2\) in degrees seven and eight.
Values on the two coordinate vectors and their sum determine every
diagonal block by polarization.

In \(\mathcal H\) scale the degree-\(i\) variables by \(\sqrt{m_i}\),
where \(m_i=6!/i!\). This invertible congruence preserves positive
definiteness. The diagonal blocks acquire factors \(m_i\) and
the subdiagonal blocks become \(m_i r M_i/2\), since
\(m_i=(i+1)m_{i+1}\). Thus all coefficients lie in the stated field.
For each matrix coefficient in \(v\), \texttt{chi\_test} applies the
degree-two coefficient test on \(0\le\chi\le1\). It bisects the
interval when the three transformed coefficients do not yet certify
positivity.

For each coefficient matrix, \texttt{posdef} requires positive
leading principal determinants. After \(k\) rows, the value stored for
a set of \(k\) columns is the determinant for these rows and columns
in increasing order. Initially the empty determinant is one.
Appending a previously unused column \(j\) multiplies each contribution
by the entry in the new row and by \((-1)^t\), where \(t\) counts
previous columns larger than \(j\). Summation is the permutation
expansion. Absent entries are zero. The first \(k\) columns give the
required principal determinant. Positivity at all sizes implies positive
definiteness, since elimination gives the successive determinant ratios
as positive pivots.

\paragraph{A single determinant for the pointwise assertion.}
By simultaneous reversal of \(\omega,H\) it suffices to take \(\omega\ge0\).
The domain in \((x,\omega)\) is the triangle with vertices
\((-1,0),(2\sigma-1,0),(\sigma-1,\sigma)\). The parametrization
\[
 \omega=\sigma u,\qquad x=\sigma-1+\sigma(1-u)(2y-1),\qquad
 0\le u,y\le1
\]
sweeps each horizontal section from left to right. Put
\[
\begin{aligned}
 a_0&=r[b_*x-\alpha(x+T/\alpha)^2]-d_2-\Gamma z,
 &b_0&=\omega(d_7-\Gamma x),\\
 c_0&=(2\Gamma-4d_6)\omega^2-d_4x-d_1,
 &e_0&=\omega\Gamma/2.
\end{aligned}
\]
The difference of the sides of~\eqref{contact:point} is the quadratic
form on \((H,x,z)\) of the matrix
\[
 \mathcal P=
 \begin{pmatrix}
 a_0 & b_0 & e_0\\
 b_0 & c_0 & -d_3/2\\
 e_0 & -d_3/2 & -d_5
 \end{pmatrix}
 +16\begin{pmatrix}0\\ z\\ -x\end{pmatrix}
       \begin{pmatrix}0&z&-x\end{pmatrix}.
\]
The added rank-one matrix contributes \(16(zx-xz)^2=0\) on the
required vector. On arbitrary vectors it adds a nonnegative square.
This freedom permits a test using only one determinant and one reference
point. The program checks \(\det\mathcal P>0\) on the full box in
\(v,y,u\). At \(v=u=0,\ y=1/\sqrt2\), we have \(x=z=\omega=0\),
and the matrix is diagonal with entries
\(-d_2-rT^2/\alpha,-d_1,-d_5\). The last two are positive by
row \(a\). For the first, \(r=1/\sqrt2<1\) and
\(-d_2-T^2/\alpha=31/200>0\).
The entries vary continuously on the box. Along a line segment from
the reference point to any other point, the smallest eigenvalue
could become nonpositive only by vanishing somewhere on the segment.
This would force a zero of the determinant. Hence \(\mathcal P\)
is positive definite everywhere, proving~\eqref{contact:point}
also when \(x=z=0\).

Writing \(h',j',k'\) for the lower block entries in row order,
the checker forms
\[
 a_0(h'k'-j'^2)+2b_0e_0j'-e_0^2h'-b_0^2k'.
\]
The terms of degree two in the rank-one update cancel, leaving bidegree
at most \((6,6)\) in \(y,u\). For every coefficient in \(v\),
\texttt{square\_test} applies the coefficient test in both variables
and bisects alternately in \(u,y\) if needed.

For the matrix test, the two endpoint coefficients must already be
positive definite before a subdivision is attempted. For the scalar
polynomial on the square, all four corner coefficients must be positive.
Both closed halves must pass after each bisection. An unresolved test
at depth eight for \(\chi\) or eighteen for the square causes the
program to fail. With the two rows above, the verifier accepts
\(31\) scalar coefficients, \(233\) matrix intervals and \(494\)
pointwise rectangles. The greatest depths reached are three for the
matrix tests and nine for the pointwise test. These checks certify
the hypotheses of Lemma~\ref{contact:finite} over the entire
parameter domain.
\end{proof}

\section{Near-noiseless estimates and grid verification}\label{sup:near}

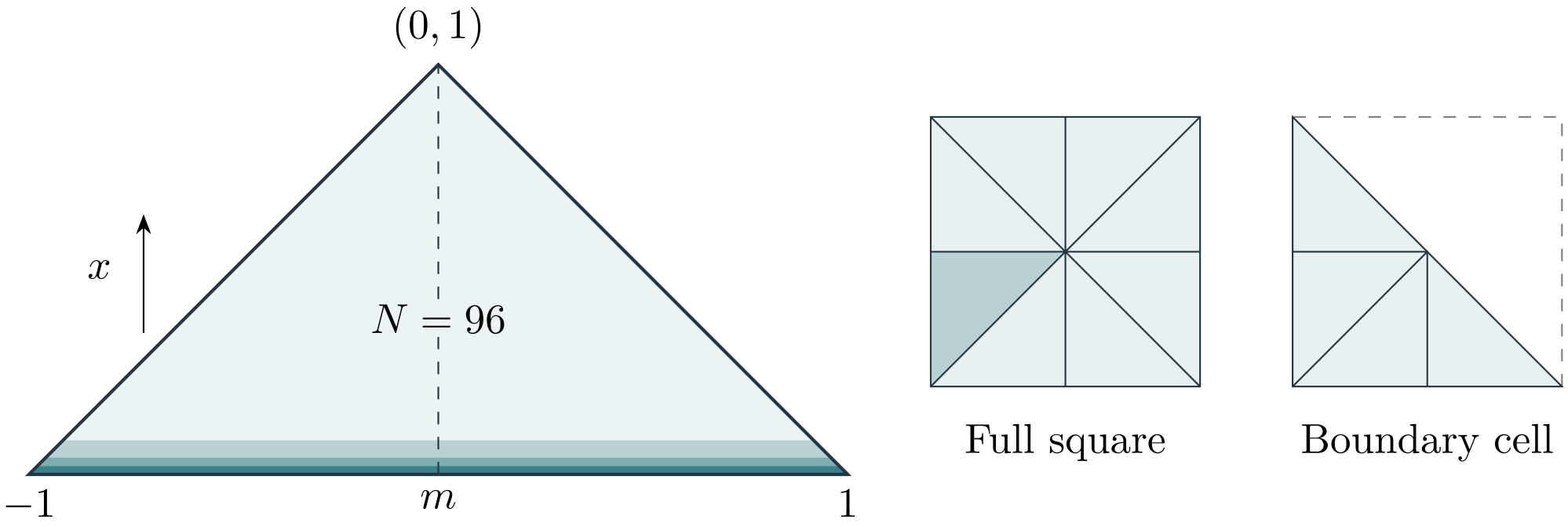
\begin{figure}[htbp]
\centering
\begin{tikzpicture}[font=\small,>=Stealth]
 \begin{scope}[x=3.45cm,y=3.45cm]
 \fill[teal!8] (-1,0)--(0,1)--(1,0)--cycle;
 \foreach \u/\v/\shade in {0/.02083333/85,.02083333/.04166667/55,.04166667/.08333333/30}{
 \fill[teal!\shade] ({\u-1},\u)--({\v-1},\v)--({1-\v},\v)--({1-\u},\u)--cycle;}
 \draw[navy,thick] (-1,0)--(0,1)--(1,0)--cycle;
 \draw[navy,dashed] (0,0)--(0,1);
 \node[above] at (0,1){\((0,1)\)};
 \node[below] at (-1,0){\(-1\)};
 \node[below] at (1,0){\(1\)};
 \node[below] at (0,0){\(m\)};
 \node[left] at (-.76,.5) {\(x\)};
 \draw[->] (-.72,.345)--(-.72,.635);
 \node[fill=teal!8,inner sep=1pt] at (0,.38) {\(N=96\)};
 \end{scope}
 \begin{scope}[shift={(4.15cm,.74cm)},x=2.27cm,y=2.27cm]
 \fill[teal!10] (0,0) rectangle (1,1);
 \fill[teal!30] (0,0)--(0,.5)--(.5,.5)--cycle;
 \draw[navy] (0,0) rectangle (1,1);
 \draw[navy] (0,0)--(1,1) (0,1)--(1,0) (.5,0)--(.5,1) (0,.5)--(1,.5);
 \node[below] at (.5,-.08) {Full square};
 \end{scope}
 \begin{scope}[shift={(7.2cm,.74cm)},x=2.27cm,y=2.27cm]
 \fill[teal!10] (0,0)--(1,0)--(0,1)--cycle;
 \draw[gray,dashed] (1,0)--(1,1)--(0,1);
 \draw[navy] (0,0)--(1,0)--(0,1)--cycle;
 \draw[navy] (0,0)--(.5,.5) (0,.5)--(.5,.5)--(.5,0);
 \node[below] at (.5,-.08) {Boundary cell};
 \end{scope}
\end{tikzpicture}
\caption{On the left, the state triangle \(|m|+x\le1\).
The three narrow strips use \(N=192,384,768\) in order of
decreasing \(x\). On the right, a full cell contributes eight
triangles and a boundary half-cell contributes four.}
\label{fig:grid}
\end{figure}

Figure~\ref{fig:grid} illustrates the subdivision used in
Section~\ref{near:finite}. The square is divided along both
diagonals so that the test works with either choice of
interpolation diagonal.

For the state, grid values and correction, see Section~\ref{nearstart}.
The finer tables do not cover every child of a parent in their domain.
At level \(l>0\) the parent has \(x\le16/N\), whereas a child can have
influence as large as \(2x\le32/N\). The next coarser grid, with
denominator \(N/2\), covers this full range. We combine the two bounds
in a table \(A_l\) on the current grid through column \(32\), using \(F_l\)
in columns \(j<16\) and \(F_{l-1}\) evaluated at the vertex in columns
\(j\ge16\), rounded down. At column \(16\) the preceding comparison
ensures that the new value does not exceed \(F_l\). In a square
below that column all four corner values are therefore at most the
values of \(F_l\). In a square above it all are at most those of
\(F_{l-1}\). In either case, concavity on the containing square
bounds every barycentric average from above by the applicable
table, so the interpolant is a valid lower bound for \(W_*\) on
children. The same argument uses three corners at the boundary.
The verifier also checks monotonicity of the extended rows.
Write \(A_0=F_0\).

There are now two ways to establish~\eqref{near:ind} at a given
state. Sections~\ref{near:heat} and~\ref{near:compare} differentiate
the noisy functional and integrate the resulting bound from \(p=0\).
Sections~\ref{near:one} and~\ref{near:two} condition on the first one
or two signs and use the bounds already proved in lower dimensions.
Section~\ref{near:finite} checks that these estimates cover the state
triangle.

\subsection{A differential inequality for the noisy posterior}\label{near:heat}\label{rel:geo}

Write \(J_p(h)=\mathbb E\sqrt{T_{1-2p}h}\) also for indicators
of arbitrary mean. In fixed dimension the first correction to the
noiseless value depends only on edges crossing the boundary of the event. To see this,
fix \(A\subseteq\Omega_n\) and let \(d_A(x)\) count the neighbors of \(x\)
in \(A\). From \(x\notin A\), the probability of entering \(A\) by
exactly one flip is \(p(1-p)^{n-1}d_A(x)\). Since two or more flips
have probability \(O_n(p^2)\), we have
\[
 T_{1-2p}\mathbf1_A(x)=
 \begin{cases}
  p\,d_A(x)+O_n(p^2),&x\notin A,\\
  1+O_n(p),&x\in A .
 \end{cases}
\]
For \(x\notin A\), the inequality \(|\sqrt u-\sqrt v|\le\sqrt{|u-v|}\)
bounds the error after taking square roots by \(O_n(p)\), also when
\(d_A(x)=0\). For \(x\in A\) the square root is \(1+O_n(p)\).
Averaging gives
\begin{equation}\label{eq:boundary}
 J_p(\mathbf1_A)=\Pr(A)
  +\sqrt p\,\mathbb E[\mathbf1_{A^c}\sqrt{d_A}]
  +O_n(p).
\end{equation}
If \(\mathbf1_A\) is a dictator function, each point of \(A^c\) has one
neighbor in \(A\), so the coefficient of \(\sqrt p\) is \(1/2\).
For every balanced \(A\), the sharp isoperimetric inequality of Durcik,
Ivanisvili, Roos and Xie~\cite[Theorem~1.1]{DIRX}, applied to
\(A^c\), gives \(\mathbb E[\mathbf1_{A^c}\sqrt{d_A}]\ge1/2\).
Chen and Nair~\cite[extended version, Sec.~I-B]{ChenNair} obtained a related boundary
quantity by taking the low-noise limit of their symmetric functional.

The remainder in \eqref{eq:boundary} depends on \(n\). A bound valid
in every dimension at a given positive \(p\) therefore requires control
of how the excess varies as \(p\) increases from zero.

For an indicator \(h\), define the gain over its noiseless value by
\[
 \mathcal D(a)=\sqrt a-a,\qquad
 P=P(h)=\mathbb E\mathcal D(T_\rho h)=sW(h).
\]
Because \(P\) is of order \(\sqrt p\) for a dictator function, we work with
the derivative of \(P^2\). The derivative is a sum over edges of the
cube. To relate this sum to the mean and the largest influence, we
transform each posterior value \(a\) to \(F=U(a)\).
Inequality~\eqref{near:edge} will bound the squared difference of
\(F\) along an edge by its contribution to the derivative.
The profiles \(K_\gamma\) then give a lower bound after averaging
over the cube. The term with coefficient \(\gamma\) allows for the
change in mean when the first coordinate of \(F\) is fixed.

In \texttt{near/data/profiles} the first row, divided by \(10^{12}\),
gives the increasing power coefficients of \(\ell\). Put
\[
 r=\sqrt a,\qquad U(a)=1-(1-r)^{3/2}\ell(r),\qquad
 \Gamma=\{0,.20,.35,.50\}.
\]
Each \(K_\gamma(y)\) equals \(1-y^2\) times a polynomial. For
\(\gamma=0\) this polynomial is given in increasing powers in the second
row, divided by \(10^6\). Each remaining row starts with \(100\gamma\)
and gives the coefficients, divided by \(10^9\), in the Chebyshev
basis of the first kind. Its polynomials satisfy
\(T_j(\cos t)=\cos(jt)\) for \(j\ge0\). This \(T_j\) denotes a
polynomial, whereas \(T_\rho\) acts on functions on the cube. Write
\(\Phi=\max_{\gamma\in\Gamma}K_\gamma\), \(C=53/10\) and \(\lambda=7/16\).

\begin{lemma}[Polynomial inequalities]\label{near:poly}
On \([0,1]\), \(U\) is nondecreasing, fixes \(0,1\), and satisfies
\[
 \frac{57}{40}\mathcal D(a)\le U(a)-a\le 2\mathcal D(a),\qquad
 U'(a)\le A+\nu\mathcal D'(a)
\]
for \((A,\nu)=(1.09,1.53)\), where derivatives are
taken in the interior. On \([-1,1]\) the \(K_\gamma\) are concave,
\(0\le K_\gamma\le .52,\ 2K_\gamma'(1)\ge-4,\ 2K_0'(1)\ge-2.45\).
Moreover,
\begin{align}
 (1+17r)\Phi(2U(a)-1)^2
 &\le C^2(1+r)\mathcal D(a)^2 ,\label{near:cap}\\
 (U(b)-U(a))^2
 &\le (b-a)(a^{-1/2}-b^{-1/2})
    (\mathcal D(a)+\lambda^2\mathcal D(b))
      \quad (0<a\le b<1).\label{near:edge}
\end{align}
For \(|y|+\delta\le1,\ \delta\ge0\), put \(K=K_\gamma\),
\(K_\pm=K(y\pm\delta)\) and
\(G=(2K(y)-K_--K_+)/\delta^2\), extended polynomially at zero. Then
\begin{equation}\label{near:local}
 (2B+\delta^2 G)G\le1,\qquad
 B=K_-+\lambda^2[K_+-2\gamma\delta]_+ ,
\end{equation}
whenever \(\gamma=0\) or \(K(y)-\gamma\delta>
 K_{\gamma'}(y)-\gamma'\delta\) for its immediate predecessor
\(\gamma'\) in \(\Gamma\).
\end{lemma}

\begin{proof}
Here and below the Bernstein basis is
\(B_i^n(t)=\binom ni t^i(1-t)^{n-i}\). In this basis the coefficient at index \(i\)
of the monomial \(t^j\) is \(\binom ij/\binom nj\) by the binomial theorem.
Use tensor products on boxes after affine rescaling to unit intervals.
The basis functions are nonnegative and sum to one, so their
coefficients enclose the polynomial on the entire box. The checker
\texttt{near/algebra.py} clears positive denominators, tests the
coefficient signs and bisects a coordinate if the signs are inconclusive. Repeated pairwise
averaging of neighboring coefficients gives both halves, by the binomial
theorem. Each call must certify the parent or both closed children. For
an implication it may discard a box where the strict premise is
certified false.

Here are the reductions to polynomial tests. With \(M(u)=\ell(1-u)\)
and \(w=\sqrt{1-r}\), we have \(U=1-w^3M(w^2)\) and
\[
 \frac{dU}{dr}=\frac w2(3M(w^2)+2w^2M'(w^2)).
\]
This gives polynomial tests for monotonicity and the derivative bound,
using \(d\mathcal D/dr=1-2r\). For~\eqref{near:cap}, on each dyadic
interval in \(w\) replace \(K_\gamma\) by its tangent at the argument
corresponding to the midpoint, or at the outer endpoint if the interval
adjoins \(0\) or \(1\). Concavity makes the tangent a nonnegative
majorant. Test the resulting polynomial inequality and bisect as
necessary.

For~\eqref{near:edge} put \(r=\sqrt a=1-u\), \(R=\sqrt b=1-uv^2\)
and \(M(u)=\sum m_j u^j\). Multiplication by \(rR\) and cancellation
of \(u^3(1-v)^2\) give the sufficient condition
\[
 (1+v)^2(r+R)(r+\lambda^2 Rv^2)
 \ \ge rR\left(\sum_j m_j u^j\sum_{k=0}^{2j+2}v^k\right)^2.
\]
Cover the square by \((1-u,1-v)=(t,tw)\) and \((tw,t)\),
\(0\le t,w\le1\). The checker divides the difference by \(t^2\)
exactly and tests the quotient. Continuity extends the resulting inequality to the zero sets of
the factors removed in the reduction. For~\eqref{near:local} the
checker divides out \(\delta^2\) exactly before putting
\(y=\pm t,\ \delta=(1-t)w\), and tests the two alternatives \(0\)
and \(K_+-2\gamma\delta\) in the positive part. This suffices because
concavity gives \(G\ge0\), so the left side is nondecreasing in \(B\). The univariate profile tests use \(y=2t-1\).
These checks are implemented in \texttt{calibration}, \texttt{posterior}
and \texttt{local}.
\end{proof}

\begin{lemma}[Dissipation bound]\label{near:diss}
For a nonconstant increasing, left-shifted indicator \(h\), let \(a=T_\rho h,\ F=U(a)\) and let
\(\delta(F)\) be the difference of its conditional means in the first
coordinate. For every \(\gamma\in\Gamma\) and \(0<p\le Z^2\),
\begin{equation}\label{near:ode}
 \rho\frac{dP^2}{dp}\ge
 [K_\gamma(2\mathbb E F-1)-\gamma\delta(F)]_+^2
 -\frac{C^2P^2}{1+32P/(1-m)} .
\end{equation}
\end{lemma}

\begin{proof}
\emph{An inequality on the cube.}
First take any increasing, left-shifted \(a\) with values in \((0,1)\)
and \(F=U(a)\). The monotonicity of \(U\) preserves both orderings.
On an edge in direction \(i\) with endpoints \(a_-\le a_+\) assign
the component \(v_i\) at the two ends by
\[
 (v_i^-,v_i^+)=
 \frac{F_+-F_-}{\mathcal D(a_-)+\lambda^2\mathcal D(a_+)}
 \bigl(\mathcal D(a_-),\lambda\mathcal D(a_+)\bigr).
\]
The identity \(v_i^-+\lambda v_i^+=F_+-F_-\) recovers the edge
difference. The corresponding sum of squares is
\[
 \frac{(v_i^-)^2}{\mathcal D(a_-)}
 +\frac{(v_i^+)^2}{\mathcal D(a_+)}
 =\frac{(F_+-F_-)^2}{\mathcal D(a_-)+\lambda^2\mathcal D(a_+)}.
\]
Thus~\eqref{near:edge} bounds the sum of these two squared
contributions by \((a_+-a_-)(a_-^{-1/2}-a_+^{-1/2})\). To sum
over the cube, we first prove
\begin{equation}\label{near:tensor}
 \mathbb E\sqrt{\Phi(2F-1)^2+\sum_i v_i^2}
 \ \ge\ K_\gamma(2\mathbb E F-1)-\gamma\delta(F).
\end{equation}
In zero dimensions put \(\delta=0\). Induct on dimension, and within
each dimension take the penalty coefficients \(\gamma\) in increasing order. The
zero-dimensional case follows from the definition of \(\Phi\).
For \(\gamma>0\) the preceding coefficient already gives the claim
unless the strict premise of~\eqref{near:local} holds. With \(y=2\mathbb EF-1\),
\(\delta=\delta(F)\), the two child means in signed units are
\(y\pm\delta\). Their conditional differences sum to at most
\(2\delta\) by the same ordering as in~\eqref{near:domain}, now for
\(F\). Indeed the average of the two child differences is the
second-coordinate difference of \(F\), at most its first-coordinate
difference by shifting. In dimension one the child differences vanish.

Put \(D_*=(\Phi(2F-1)^2+\sum_{i>1}v_i^2)^{1/2}\). On each
first-coordinate slice this is exactly the expression to which we
can apply induction. To account for the first coordinate, use
\(\sqrt{D_*^2+v_1^2}\ge\alpha D_*+t v_1\) on the negative slice
and \(\sqrt{D_*^2+v_1^2}\ge\beta D_*+\lambda t v_1\) on the positive
slice, with \(0\le t\le1\), \(\alpha=\sqrt{1-t^2}\) and
\(\beta=\sqrt{1-\lambda^2t^2}\). These are the two Cauchy--Schwarz
inequalities for the corresponding unit vectors. Summing over the
two ends of each first-coordinate edge turns the \(v_1\) terms into
\(t(F_+-F_-)\), whose average over the remaining coordinates is \(t\delta\).
The child penalties sum to at most \(2\beta\gamma\delta\), since
\(\alpha\le\beta\). Thus twice the left hand side of~\eqref{near:tensor}
is at least
\[
 \alpha K_-+\beta K_+-2\beta\gamma\delta+t\delta
 \ \ge\ K_-+K_+-2\gamma\delta+t\delta-(1-\alpha)B .
\]
Rationalization gives \(1-\beta\le\lambda^2(1-\alpha)\), which
explains the factor \(\lambda^2\) in \(B\). It remains to recover
the loss \(2K(y)-K_--K_+\) from the terms involving \(t\).
Maximizing \(t\delta-(1-\alpha)B\) gives
\(\sqrt{B^2+\delta^2}-B\), by aligning \((\alpha,t)\) with
\((B,\delta)\) if this vector is nonzero. This gain is at least
\(\delta^2G\). Indeed, squaring the equivalent comparison
\(\sqrt{B^2+\delta^2}\ge B+\delta^2G\) gives~\eqref{near:local}
for \(\delta>0\), and at \(\delta=0\) equality holds. Since
\(\delta^2G=2K(y)-K_--K_+\), this proves~\eqref{near:tensor}.

\emph{Differentiation in the noise parameter.}
Apply~\eqref{near:tensor} to the actual posterior
\(a=T_{e^{-\tau}}h\), where \(\tau=-\log\rho\). The kernel preserves
monotonicity and shifting. In each comparison the difference of the
two noisy slices is \(\rho\) times the noisy difference on the remaining
coordinates. Since \(h\) is nonconstant and every channel transition
has positive probability, \(0<a<1\) everywhere. Differentiating
the product semigroup gives
\[
 \partial_\tau a(X)=\frac12\sum_i(a(X^{(i)})-a(X)).
\]
For instance, on a Walsh character indexed by \(S\), each side is
\(-|S|\) times the noisy character. With
\(\mathcal D'(a)=1/(2\sqrt a)-1\), the contribution of an edge to
\(dP/d\tau\), averaged over its two ends, is
\[
 \frac{a_+-a_-}{4}\bigl(\mathcal D'(a_-)-\mathcal D'(a_+)\bigr)
 =\frac{(a_+-a_-)(a_-^{-1/2}-a_+^{-1/2})}{8}.
\]
Averaging the edge identity for \(v_i^\pm\) in the same way and
using~\eqref{near:edge} gives
\[
 \mathbb E\frac{\sum_i v_i^2}{\mathcal D(a)}\le4\frac{dP}{d\tau}.
\]
For the term involving \(\Phi\), use
\(\mathcal D(a)/(1-a)=r/(1+r)\) in~\eqref{near:cap}. Under the
probability measure with density \((1-a)/(1-\mathbb E h)\), the
variable \(\mathcal D(a)/(1-a)\) has mean \(P/(1-\mathbb E h)\).
Jensen's inequality for the concave function \(t/(1+16t)\) gives
\[
 \mathbb E\frac{\Phi(2F-1)^2}{\mathcal D(a)}
 \le C^2\mathbb E\frac{\mathcal D(a)}{1+16\mathcal D(a)/(1-a)}
 \le\frac{C^2P}{1+32P/(1-m)} .
\]
Finally, square the positive part of the right hand side of
\eqref{near:tensor}. Cauchy--Schwarz bounds the result by
\[
 \mathbb E\mathcal D(a)\,
 \mathbb E\frac{\Phi(2F-1)^2+\sum_i v_i^2}{\mathcal D(a)}
 \le \frac{C^2P^2}{1+32P/(1-m)}+4P\frac{dP}{d\tau}.
\]
Since \(d\tau/dp=2/\rho\), the last term equals
\(\rho\,d(P^2)/dp\), proving~\eqref{near:ode}.
\end{proof}

\subsection{Turning the differential inequality into table entries}
\label{near:compare}

The differential inequality still contains the transformed mean and
the first-coordinate difference of \(F\). We bound both in terms of
the state of \(h\) and a lower bound for its negative restriction.
The scalar comparison below then gives a lower bound for \(P\)
starting from \(P(0)=0\). We choose the parameters over an interval
of means so that the resulting estimate applies between grid points.

For \(-5\le k\le12,\ 0\le c\le64\), put
\[
 H(k,z,c)=1-\frac{2kz}{3}+z^2\left(\frac{k^2}{4}-6.7+
                         \frac{5.6cz}{1+.9cz}\right).
\]

\begin{lemma}\label{near:comparison}
Let \(h\) satisfy the hypotheses of Lemma~\ref{near:diss}, and keep
its notation. Fix \(k,c\) in the indicated ranges, \(\gamma\in\Gamma\)
and \(B>0\)
with \(c\le32B/(1-m)\). Suppose throughout \(0<z\le Z\) that
\[
 P<Y:=zBH(k,z,c)\ \Longrightarrow\
 K_\gamma(2\mathbb E F-1)-\gamma\delta(F)\ge B-kP .
\]
Then \(P\ge Y\) throughout \(0<z\le Z\).
\end{lemma}
\begin{proof}
For the scalar comparison one needs \(H>.63,\ 1-kzH>0\) and
\begin{equation}\label{near:scalar}
 (1-kzH)^2-\frac{C^2z^2H^2}{1+czH}
 \ \ge\ (1-2z^2)H(H+zH_z).
\end{equation}
Here \(c\) is fixed in the derivative. To check this set
\(u=cz,\ d_1=1+.9u,\ T=d_1H\) and
\(V=d_1^2(H+zH_z)\). Thus for \(\mathcal R=z\partial_z+u\partial_u\)
we have \(V=d_1 T+d_1\mathcal R T-T\mathcal R d_1\).
The difference in~\eqref{near:scalar} multiplied by \(d_1^3(d_1+uT)\)
equals
\[
 d_1(d_1-kzT)^2(d_1+uT)-C^2z^2T^2d_1^2
 -(1-2z^2)TV(d_1+uT).
\]
The routine \texttt{algebra.comparison} factors out \(z^2\) exactly
and checks the quotient, \(T-.63d_1\) and \(d_1-kzT\) by strict
Bernstein positivity on the larger box
\([-5,12]\times[0,1/20]\times[0,16/5]\) in \(k,z,u\),
bisecting \(k\) as necessary.

Suppose that \(P<Y\). Then \(B-kP>0\), since
\(B-kY=B(1-kzH)>0\) if \(k\ge0\), while for \(k<0\) one may simply
use \(P\ge0\). The penalty in~\eqref{near:ode}
is at most \(C^2Y^2/(1+cY/B)\) since \(t^2/(1+ct/B)\)
increases on \(t\ge0\). As \((Y^2)'=B^2H(H+zH_z)\) with
the prime denoting \(d/dp\), multiplying~\eqref{near:scalar} by \(B^2\)
gives an upper bound for \(\rho(Y^2)'\). Subtract it from
\eqref{near:ode}. The upper bound on the penalty is the same in the two inequalities,
which leaves
\(\rho w'\ge(B-kP)^2-(B-kY)^2\) with \(w=P^2-Y^2<0\). Thus
\[
 w'\ge\frac{k^2-2kB/(P+Y)}{\rho}\,w
 \ \ge\frac{100}{\sqrt p}w .
\]
The coefficient is at most \(100/\sqrt p\) because
\(P+Y>.63B\sqrt p,\ \rho\ge.995,\ z\le1/20\).
Multiplying this upper bound by \(w<0\) reverses its direction.
The singular coefficient is integrable down to \(p=0\), with integral
\(200\sqrt p\). Consequently \(e^{-200\sqrt p}w\) is nondecreasing on any negative
component. It vanishes at the left endpoint by continuity, including
at zero where \(P=Y=0\), a contradiction.
\end{proof}

We first derive a bound that requires no information about the
influences. It will supply the initial estimate on a grandchild
when we choose the comparison parameters for its parent. For every
admissible \(h\),
\begin{equation}\label{near:rough}
 P\ge .852\, z K_0(m).
\end{equation}
Indeed, \(0\le\mathbb E(F-a)\le2P\), and \(2K'_0\ge-2.45\).
If \(K_0(m)=0\), use \(P\ge0\). Otherwise apply
Lemma~\ref{near:comparison} with \(\gamma=0,\ k=4.9,\ c=0\)
and \(B=K_0(m)\). Here \(H(4.9,z,0)=1-49z/15-279z^2/400\)
decreases to a value at least \(.852\).

\paragraph{The choice of \(k,c\).}
Suppose \(m\in I=[a_0,b_0]\), \(a_0<b_0\), and \(X_0\le x\le X\).
For \(K=K_\gamma\) let
\[
 w_\gamma(I)=\min(K(a_0),K(b_0)),\qquad
 U_0=\min(.52,K(a_0)+(b_0-a_0)[K'(a_0)]_+).
\]
These bound \(K\) below and above on \(I\), by concavity.
Take \(A=1\) or \(A=1.09\), using \(\nu=1.53\) in the latter case. Set
\[
 B=K(m)-A\gamma x,\qquad
 c=\frac{32[w_\gamma(I)-A\gamma X]_+}{1-a_0}.
\]
The desired lower bound is \(P\ge zH(k,z,c)[B]_+\).
If \(B\le0\), including the constant cases, this follows from \(P\ge0\).
We can therefore assume \(B>0\). Then \(c\le32B/(1-m)\), and \(c\le64\) follows from
\(K(a_0)\le2(1-a_0)\).

Choose a floor \(e\in[-5,0]\) and require \(e\le k\le12\).
Take \(M>0\) satisfying
\[
 M\ge\max(10^{-6},U_0-A\gamma X_0)
       \max(1-2eZ/3,H(e,Z,64)).
\]
Indeed \(\partial_k H=-2z/3+z^2k/2\le0\), and \(H\) is nondecreasing
in \(c\). For
\(H(e,z,64)\) the coefficient of \(z^2\) is bounded above by its
value at \(Z\), so either its contribution is nonpositive or the
positive part is bounded by the corresponding term at \(Z\).
On \(P<Y\) we therefore have \(P<zM\) and
\(m\le2\mathbb E F-1\le\min(1,m+4MZ)\).
Let \(t=\min(1,b_0+4MZ)\), and take
\[
 r\le 2\frac{K(t)-K(b_0)}{t-b_0},
\]
using \(2K'(1)\) when \(t=b_0=1\). The secant slope of a concave
function is nonincreasing in either endpoint. The interval from
\(m\) to \(2\mathbb E F-1\) has endpoints bounded above by \(b_0,t\)
respectively, and length \(2\mathbb E(F-a)\). Hence
\(K(2\mathbb E F-1)\ge K(m)+r\mathbb E(F-a)\).

The lower bound on the negative slice enters through its share of
\(P\). Suppose \(P(h_-)\ge zL\) with \(L\ge0\) on the entire noise
interval. Take
\(R\le\min(1,QL/M)\), \(R\ge0\). On the negative slice,
\(a=qT_\rho h_-+pT_\rho h_+\), where each child operator acts on
the remaining coordinates. Concavity and nonnegativity of \(\mathcal D\)
therefore give
\[
 \mathcal M=\mathbb E[1_{\{X_1=-1\}}\mathcal D(a)]\ge
 qP(h_-)/2\ge RP/2
\]
on \(P<Y\). Here \(X_1\) is the first random sign.
Define \(c_0(t)=\min(2t,57t/40)\). The bounds in
Lemma~\ref{near:poly} imply \(t(F-a)\ge c_0(t)\mathcal D(a)\)
for either sign of \(t\).
We obtain the hypothesis of Lemma~\ref{near:comparison} in either
of two ways. The first controls the difference of means directly.
The second uses the derivative bound for \(U\) on each edge.

\begin{enumerate}
\item For \(A=1\) use \(c_\pm=c_0(r\mp2\gamma)\) and
\(k=\max(e,-c_+-(c_--c_+)R/2)\).
Indeed \(\delta(F)=\rho x+2\mathbb E[X_1(F-a)]\), since noise
multiplies the first-coordinate difference of means by \(\rho\).
Together with the secant estimate this gives
\[
 \begin{aligned}
 K(2\mathbb E F-1)-\gamma\delta(F)
 &\ge B+\mathbb E[(r-2\gamma X_1)(F-a)]\\
 &\ge B+c_+ P+(c_--c_+)\mathcal M\ge B-kP .
 \end{aligned}
\]
The last step uses \(c_-\ge c_+\) and \(\mathcal M\ge RP/2\).
\item For the derivative bound, integrate \(U'\le A+\nu\mathcal D'\)
along each first-coordinate edge of \(a\). This gives
\(\delta(F)\le A\rho x+2\nu(P-2\mathcal M)\).
The contribution of \(r\mathbb E(F-a)\) is at least \(c_0(r)P\).
Using \(P-2\mathcal M\le(1-R)P\), we see that
\(k=\max(e,-c_0(r)+2\nu\gamma(1-R))\) works.
\end{enumerate}

Writing \(\kappa(e)\) for the second argument of the corresponding
maximum, \texttt{Comparison.select} uses
\[
 e=\max(-5,\min(0,\kappa(0))),\qquad k=\max(e,\kappa(e)).
\]
It rounds \(M\) up and \(c,r,R\) down to multiples of \(10^{-10}\)
and checks the required range of \(k\).

\paragraph{A single cubic test for the tables.}
Put \(D_c=1+.9cz\), \(T_c=D_cH(k,z,c)\) and \(z=Z\xi\).
For cubic Bernstein coefficients \(P_i,Q_i\) on any subinterval,
the ratio of the corresponding polynomials is at least
\(\min_i P_i/Q_i\) if every \(Q_i>0\), by weighted averaging
with weights \(Q_iB_i^3\).
Both denominators \(D_c\) and \((1-z/2)D_c\) have this property
as products of positive affine factors, since \(c\ge0,\ z\le Z<1\).

For the negative child and its negative child use the intervals
\[
 I'=[\max(-1,a_0-X),b_0-X_0],\qquad
 I''=[\max(-1,a_0-3X),b_0-X_0].
\]
Indeed, their signed means are \(m-x\) and \(m-x-u\), with
\(0\le u\le2x\). Apply the comparison on \(I'\) to the first child
with \(A=1\), influence range \([0,2X]\) and
\(L_c=.852w_0(I'')\) from~\eqref{near:rough}.
This step uses only the rough estimate on the grandchild, and thus
does not require a table entry for any descendant.
For each \(\gamma\) let \(h_\gamma\) be the cubic lower bound on
\(T_c/D_c\) over \([0,1]\) in \(\xi\), using the resulting \(k,c\).
Since \(P(h_-)\ge0\), we may take, rounding down,
\[
 L=\max_{\gamma\in\Gamma}[w_\gamma(I')-2\gamma X]_+[h_\gamma]_+.
\]

Return to the parent. For each \(A\) use its own \(k,c\).
Dividing the comparison bound by \(s=zd\) and using
\(0<d\le1-z/2\), we obtain for \(K(m)>0\)
\[
 W+\gamma x\ge K(m)R_A(u,\xi),\qquad
 R_A(u,\xi)=u+[1-Au]_+\frac{T_c}{(1-z/2)D_c},\qquad
 u=\frac{\gamma x}{K(m)} .
\]
Here \(u\) is a scalar ratio local to this calculation.
The routine \texttt{Comparison} checks \(U_0>0\) on every interval.
Then \(a=\gamma X_0/U_0\le u\le b=\gamma X/w_\gamma(I)\),
taking \(b=\infty\) at a zero denominator. By linearity on each
side of \(1/A\) and monotonicity to its right,
\[
 W+\gamma x\ge K(m)\max_A\min_{u\in S_A}R_A(u,\xi),\qquad
 S_A=\{a,\max(a,\min(b,1/A))\}.
\]
For \(K(m)=0\) the last inequality holds directly by \(W\ge0\).
For \(\gamma=0\) use \(A=1\). The comparison then needs no child
bound or influence restriction, and the test includes \(u=0\)
even when \(w_0(I)=0\).

The mesh will need a lower bound on \(W-\xi J(m)\) throughout each
cell. At a node \(y=i/N\) take \(I=[y-1/N,y+1/N]\cap[-1,1]\).
The stored value bounds \(\max_A\min_{u\in S_A}
(K(y)R_A(u,\xi)-\xi J(y))\) from below. For each candidate
\(u\), the expression has denominator \((1-z/2)D_c\) and numerator
of degree at most three, including the term obtained from \(-\xi J(y)\).
Apply the cubic test before taking the indicated minimum and maximum.
Thus \texttt{thermal.ordinate} uses a single \(A\) throughout each
noise interval, after rounding all control ratios down.

Use these estimates on the two finest grids. Group the columns
in pairs \([k,k+2]\), with \(k\) even and
\(8\le k<16\) at \(N=384\), \(0\le k<16\) at \(N=768\).
For each pair take \([X_0,X]=[k/N,(k+2)/N]\) and all nodes
\(|i|\le N-k\). Thus \(b_0-X_0>-1\) even at the leftmost node,
so the child intervals are nonempty. Use the four noise intervals
\[
 [0,1/2],\quad[3/6,4/6],\quad[4/6,5/6],\quad[5/6,1]
\]
at every such node and every \(\gamma\). Store their minimum as the bound
on \([0,1]\), together with the three estimates on their respective
sixths.

Fix the noise and \(\gamma\). On the interval between consecutive nodes,
both estimates for the coefficient of \(K(m)\) apply, since both nodal
intervals contain it. Each estimate uses the parameters of its own
interval and is independent of the point \((m,x)\) in that interval
and column pair. Let \(c_*\) be the larger of these two nonnegative
coefficients. Then
\(W+\gamma x-\xi J(m)\ge c_*K(m)-\xi J(m)\) everywhere between the
nodes. At either endpoint the right hand side dominates the stored
value, because \(K\ge0\). It is concave between the nodes, since
\(K\) is concave and \(N\) is a multiple of \(96\), so that \(J\) is
affine there. Consequently linear interpolation of the stored values,
less \(\gamma x\), bounds \(W-\xi J(m)\) from below.

\subsection{Bounds from one restriction}\label{near:one}

We next exploit the noise in the first coordinate. Conditional on
the other observed signs, the parent has just two possible posterior
values. A linear lower bound for the sum of their square roots gives
an inequality in \(W_-=W(h_-)\), \(W_+=W(h_+)\) and the influence
\(x\). We retain the dependence on \(z\) so that the child bounds
can be evaluated at the same noise level as the parent. Throughout this subsection write
\[
 c_q=\frac1{1+\sqrt q},\qquad C_1=.500251,\qquad M_1=1.02392 .
\]
The scalar checks give \(c_q\le C_1,\ 1/d\le M_1\).

Fix the values of the observed signs after the first. Write
\(r^2=T_\rho h_-\), \(u^2=T_\rho h_+\) at this point, taking
\(0\le r\le u\le1\). In this subsection \(u\) denotes a square root
and the influence of the negative child is not needed.
If \(u>0\), set \(y=r/u,\ G=\sqrt{qy^2+p},\ H=\sqrt{q+py^2}\).
The two posterior square roots for the parent are then \(uG\) and
\(uH\). We seek a bound in terms of the two child increments
\(r-r^2,u-u^2\) and their difference of posterior means \(u^2-r^2\).
For \(0\le t\le1\), suppose the following two inequalities hold for
every \(0\le y\le1\).
\begin{equation}\label{near:twoends}
 \begin{aligned}
 G+H-1-ty&\ge\Delta,\\
 G+H-1-y+(1-t)y(1-y)&\ge L(1-y^2).
 \end{aligned}
\end{equation}
Then
\begin{equation}\label{near:onerow}
 2W(h)\ge t W_-+(1+\Delta)W_++\frac L{zd}x.
\end{equation}
Indeed,
\[
 u(G+H)-r^2-u^2\ge
 t(r-r^2)+(1+\Delta)(u-u^2)+L(u^2-r^2).
\]
After division by \(u>0\), the left side is
\(G+H-u(1+y^2)\), and the right side is
\(t(y-uy^2)+(1+\Delta)(1-u)+Lu(1-y^2)\).
At fixed \(y\) these expressions are affine in \(u\). Their endpoint
conditions are precisely~\eqref{near:twoends}. If the original upper
square root \(u\) is zero, then \(r=0\) and the undivided inequality
holds with equality. Averaging over the other observed signs gives
\eqref{near:onerow}, since \(\mathbb E(u^2-r^2)=x\).
The choice \(t=\Delta=0\), \(L=zd\) recovers
\eqref{near:baseline}, since concavity in \(y^2\) gives
\(G+H\ge 1+zd+(1-zd)y^2\).

\paragraph{A common endpoint estimate.}
Let \(0\le t\le1,\ \beta=\sqrt{1-t^2}\),
\(0<\zeta\le T\le\sqrt2 Z\), and
\(G_\zeta=\sqrt{(1-\zeta^2)y^2+\zeta^2}\). Then
\begin{equation}\label{near:sigma}
 \frac{\zeta^2}{G_\zeta+y}+(1-t)\frac y{1+y}
 \ge \zeta\beta-\zeta^2\sigma_T(t),\qquad
 \sigma_T(t)=\min\left(\frac t2,\frac{t^2}{1+t-3T/2}\right).
\end{equation}
Indeed, with \(g=G_\zeta,\ A=(g+\zeta^2)/(1+g)\) and
\(a=(1-\zeta^2)y/(g+\zeta^2)\), direct substitution gives
\[
 a^2+(\zeta/A)^2=1,\qquad
 \frac{\zeta^2}{g+y}+\frac y{1+y}=A,\qquad
 \frac y{1+y}=Aa+\zeta^2\frac y{g+y}.
\]
Thus \(A(1-ta)-\zeta\beta
=A[(t-a)^2+(\beta-\zeta/A)^2]/2\ge\zeta(t-a)^2/2\).
The first choice follows since \(y/(g+y)\le1/2\). For the other
use \(a\ge(1-\zeta)y/g\) and Young's inequality to obtain
\[
 \frac{ty}{g+y}\le\frac{ta}{1-\zeta+a}
 \le\frac{t^2+t[a-t]_+}{1-\zeta+t}
 \le\frac{t^2}{1+t-3\zeta/2}+\frac{(a-t)^2}{2\zeta}.
\]
Here the last step uses \(1/b+\zeta/(2b^2)\le1/(b-\zeta/2)\)
at \(b=1+t-\zeta\). This proves~\eqref{near:sigma}.

\paragraph{Fixed direction.}
We call a linear lower bound in the descendant values a row. Its
coefficients on those values must be nonnegative to allow substitution
of the induction hypothesis. On \(0<z\le T\le Z\), one admissible row
for each \(t\) is
\begin{equation}\label{near:fixed}
 \begin{aligned}
 2W(h)&\ge tW_-+(1+z\delta)W_+
                 +(\beta-z\eta)x,\\
 \delta&=\left[\sqrt{[\beta^2-T^2]_+}-C_1 T\right]_+,\\
 \eta&=M_1\bigl(C_1(1-\beta)+\sigma_Z(t)\bigr).
 \end{aligned}
\end{equation}
In the first test of~\eqref{near:twoends}, \(G+H\ge1+y\) by
concavity of the square root. This proves the first test with
\(\Delta=0\), sufficient whenever \(\beta<z\). For \(\beta\ge z\)
take the inner product of \((\sqrt q\,y,z)\) with the unit vector
\((t/\sqrt q,\sqrt{1-t^2/q})\). This gives
\(G-ty\ge z\sqrt{(\beta^2-z^2)/q}\), and \(1-H\le c_q z^2\).
These give \(\Delta=z\delta\) since \(z\le T\).
For \(y<1\), divide the second test by \(1-y^2\). Its left hand side is
\[
 \frac{z^2}{G+y}+(1-t)\frac{y}{1+y}-\frac{z^2}{1+H}.
\]
Use~\eqref{near:sigma} with \(\zeta=z\), \(T=Z\), and
\(1/(1+H)\le c_q\). On dividing the resulting \(L\) by \(zd\),
the loss from \(\beta\) is at most \(z\eta\).
At \(y=1\) the second test holds automatically.

\paragraph{Tangents on subintervals.}
To retain more of the negative child's lower bound at smaller noise,
we also allow its coefficient \(t\) to approach one as \(z\) decreases.
The resulting coefficients are quadratic in \(z\).
The symbol \(\lambda\) below indexes this family and is independent
of the constant in Lemma~\ref{near:poly}.
If \(\xi\in[j/n,(j+1)/n]\subset[0,1]\), write
\(T=Z(j+1)/n\), \(P_*=T^2,\ Q_*=1-P_*\),
\(G_*=\sqrt{Q_*y^2+P_*}\), \(H_*=\sqrt{Q_*+P_*y^2}\).
For \(\lambda=k^2/1024,\ 1\le k\le512\), put \(t=1-\lambda z^2\).
This lies in \([0,1]\). Choose nonnegative \(\delta,b\) with
\begin{align*}
 \delta&\le\min_{0\le y\le1}
 \left(\frac{G_*+H_*-1-y}{P_*}+\lambda y\right),\\
 b&\le\left[\min_{0\le v\le1/2}
 \left(\frac{1}{G_*+y}-\frac{1}{1+\sqrt{Q_*}}+\lambda v\right)
 \right]_+,\qquad y=\frac v{1-v}.
\end{align*}
Then
\begin{equation}\label{near:tangent}
 2W(h)\ge (1-\lambda z^2)W_-+(1+\delta z^2)W_+
                         +b\cdot(z+z^2/2)x .
\end{equation}
Indeed \(G+H-1-y\) is concave in \(p\) and vanishes at zero, so
division by \(p>0\) gives a nonincreasing function. For the second
test use \(G\le G_*,\ H\ge\sqrt{Q_*}\). Clipping at zero is allowed
because \(G+H\ge1+y\). This gives \(\Delta=p\delta,\ L=pb\)
in~\eqref{near:twoends}, and \(1/d\ge1+z/2\).

Both minimized expressions are convex in the variables displayed.
For the first use convexity of norms. For the second put \(g=G_*\).
As in~\eqref{near:sigma},
\[
 \frac{P_*}{g+y}=\frac{g+P_*}{1+g}-v,\qquad
 \frac{d}{dv}\frac{g+P_*}{1+g}
 =Q_*^2\,\frac{y}{g}\left(\frac{1+y}{1+g}\right)^2 .
\]
This derivative is nondecreasing since \(y/g\) increases,
\(g\ge y\) and \(0\le dg/dy\le1\).

The tangent line to a convex function at any trial point lies below
the graph on the entire interval. Its smaller endpoint value therefore
bounds the global minimum from below. The routine
\texttt{thermal.tangent} chooses a trial point by integer bisection. At \(x_0\in[0,a]\), a value bounded below by \(v_0\) and
a derivative in \([l,h]\) give the global lower bound
\(v_0+\min(-x_0 h,(a-x_0)l)\). For the first function the derivative is
\(\lambda+(Q_*y/G_*+P_*y/H_*-1)/P_*\). For the second it is
\(\lambda-(1+y)^2(1+Q_* y/G_*)/(G_*+y)^2\).
Squaring verifies that each root used in the enclosures lies between
successive multiples of \(2^{-92}\). The verifier rounds the clipped
lower bounds down. The tangent bounds the minimum for every choice of
trial point, so the bisection affects the size of the bound alone.

\subsection{Bounds from two restrictions}\label{near:two}

On the coarsest grid we also compare \(h\) directly to its four
grandchildren. This keeps the ordering between the two middle slices
\(h_1\le h_2\), which would be lost by bounding each child separately.
Return to the notation \(u,v\) for the largest influences of the
children. Write \(W_j=W(h_j)\), and put
\[
 \begin{aligned}
 g_0&=x-(u+v)/2,\qquad &A_0'&=x+(u+v)/2,\\
 L_0&=\sqrt2\,u+g_0,& S_0&=2u+g_0,\\
 L_1&=x+(v-u)/2,& S_1&=L_1,\\
 L_2&=v,& S_2&=L_2.
 \end{aligned}
\]
All are nonnegative by~\eqref{near:domain}. To interpret these
quantities, put \(\mu_j=\mathbb E h_j\). The three successive mean
differences are \(u,g_0,v\). Thus \(S_0\) is the sum of the increases
along the two edges from \(0\), and \(S_1,S_2\) are the increases from
\(1,2\) to \(3\), respectively. In \(L_0\) the part \(u\) shared by
the two increases has weight \(\sqrt2\), arising from a square root
when both increases contribute equally.
Use \(C_2=(1+\sqrt Q)^{-1}\) and
\[
 M_2=\frac2{(1+Q)(1-ZC_2)},\qquad V=\frac12-ZC_2.
\]
Put \(d_0=0,\ d_1=d_2=1/(1+Q),\ d_3=1\).
Choose \(d_j Z^2\le t_j\le1,\ t_3=1\). For \(j=0,1,2\) set
\[
 (n_0,n_1,n_2)=(2,1,1),\quad
 \beta_j=\sqrt{1-t_j^2},\quad
 \sigma_j=\sigma_{\sqrt{n_j}Z}(t_j),\quad
 \Delta_j=\sqrt{Q[\beta_j^2-n_jZ^2]_+}.
\]

The two estimates below differ in which increases of the posterior
they retain. The first uses the upward edges of the two-coordinate
square. The second also uses the transition from \((--)\) to \((++)\).
Both subtract a bound for all transitions that decrease a posterior
value.

\begin{lemma}\label{near:upward}
With \(P_L=\sum_{j=0}^2\beta_jL_j\) and
\(P_W=\Delta_0W_2+(\Delta_1+\Delta_2)W_3\), one has
\begin{equation}\label{near:tworow}
 \begin{aligned}
 4W(h)\ge{}&
  \sum_{j=0}^3(t_j-\xi d_jZ^2)W_j+P_L\\
 &+z\left(P_W+V P_L-
           M_2\left(A_0'+\sum_{j=0}^2\sigma_j S_j\right)\right).
 \end{aligned}
\end{equation}
A second version uses \(0\le\eta\le\beta_0\) such that
\(\Delta_*=\sqrt{2Q[\beta_0^2-\eta^2-2Z^2]_+}\ge Z\eta\).
The two simultaneous replacements are
\begin{equation}\label{near:jump}
 \beta_0 L_0\ \longmapsto\ \beta_0 S_0/\sqrt2,\qquad
 \Delta_0 W_2\ \longmapsto\
  \frac{\Delta_*-Z\eta}{2}(W_1+W_2)+\frac{\eta}{2}(L_1+L_2).
\end{equation}
\end{lemma}

\begin{proof}
We record a consequence of~\eqref{near:sigma}. For \(0\le a\le b\le1\)
and \(0<\zeta\le T\le\sqrt2 Z\),
\begin{align}
 \sqrt{a^2+\zeta^2(b^2-a^2)}
 &\ge a^2+t(a-a^2)+\zeta\sqrt{[\beta^2-\zeta^2]_+}(b-b^2)
 \notag\\
 &\hspace{12mm}+(\zeta\beta-\zeta^2\sigma_T(t))(b^2-a^2).
 \label{near:lift}
\end{align}
For \(b>0\) divide by \(b\) at fixed \(y=a/b\). As in
\eqref{near:twoends}, the left side becomes \(G_\zeta\), and the
right side is affine in \(b\). It suffices to test at \(b=0,1\).
At zero use \(G_\zeta\ge y\) if \(\beta\le\zeta\). Otherwise
Cauchy--Schwarz, as in the proof of~\eqref{near:fixed}, gives
\(G_\zeta-ty\ge\zeta\sqrt{(\beta^2-\zeta^2)/(1-\zeta^2)}\). At one use~\eqref{near:sigma} after
division by \(1-y^2\) for \(y<1\). At \(y=1\) use
\(t+\zeta\sqrt{[\beta^2-\zeta^2]_+}\le t+\beta^2/2\le1\).
At \(b=0\) both sides vanish.

For a fixed output on the remaining coordinates, let \(r_j^2\) be the noisy grandchild values and
\(D_j=r_j-r_j^2\). The order is \(r_0\le r_1\le r_2\le r_3\) by
monotonicity and left shifting. With \(w_{ji}\) the two-coordinate
noise transition probabilities, define
\[
 E_j=\sum_i w_{ji}(r_j^2-r_i^2)_+,\qquad
 G_j^2=r_j^2+pq\sum_{i\succ j}(r_i^2-r_j^2),
\]
where we take \(G_j\ge0\) and \(i\succ j\) means an immediate
upward neighbor in the square
of the first two signs, with edges \(01,02,13,23\). If the sign pairs
at \(j,i\) differ in \(k\) places, \(w_{ji}=p^kq^{2-k}\). To compare this partial sum with the full posterior, start with \(r_j^2\) and write the full posterior as
\(r_j^2+\sum_i w_{ji}(r_i^2-r_j^2)\). In \(G_j^2\) we include only
the positive changes along edges, whereas \(E_j\) accounts for all
negative changes in absolute value.
The full posterior square root at \(j\) is at least
\(\sqrt{G_j^2-E_j}\ge q r_j\), the last bound retaining only the
diagonal weight. Rationalization gives
\[
 \sqrt{G_j^2-E_j}\ge G_j-\frac{E_j}{(1+q)r_j}
 \ge G_j-\frac{E_j}{1+q}-p d_j D_j .
\]
Indeed the four upper bounds for \(E_j/r_j^2\) are \(0,p,p,1-q^2\),
respectively, by summing probabilities of transitions to lower nodes.
Use \(E_j/r_j=E_j+(E_j/r_j^2)D_j\) and \(q\ge Q\).
If \(r_j=0\), then \(E_j=0\) and the final bound still holds.
The expected total downward change is
\[
 \sum_j\mathbb E E_j=pq(2x+u+v)+2p^2x\le 2p A_0'.
\]
The four edge differences sum to \(S_0+S_1+S_2=2x+u+v\).
The differences for opposite pairs sum to
\((\mu_3-\mu_0)+(\mu_2-\mu_1)=2x\).

For \(G_1,G_2\) use~\eqref{near:lift} with \(a=r_j,\ b=r_3\),
\(\zeta=z\sqrt q,\ T=Z\). For \(G_3\) use \(G_3=r_3\).
For \(G_0\), first consider \(r_1=r_0\) and \(r_1=r_2\). Use
\(a=r_0,\ b=r_2,\ T=\sqrt2 Z\), with
\(\zeta=z\sqrt q\) and \(\zeta=z\sqrt{2q}\), respectively.
In both cases the coefficient of \(D_2\) is at least \(z\Delta_0\).
Concavity of \(G_0\) in \(r_1^2\) allows interpolation between the
two bounds. When \(r_2>r_0\), the weight on the second bound is
\((r_1^2-r_0^2)/(r_2^2-r_0^2)\). At node zero the resulting gain and
cost from the last term of~\eqref{near:lift} are
\[
 z\sqrt q\,\beta_0[(r_2^2-r_0^2)+(\sqrt2-1)(r_1^2-r_0^2)]
 -pq\sigma_0[(r_2^2-r_0^2)+(r_1^2-r_0^2)] .
\]
If \(r_0=r_2\) these terms vanish. Taking expectations and summing
over nodes gives \(z\sqrt q P_L-pq\sum_j\sigma_jS_j\) for the edge
terms, and at least \(z(zd)P_W\) from the coefficients of
\(b-b^2\), because \(\mathbb E D_j=zd\,W_j\).
Subtract the sum of the means and divide by \(zd\).
Now use \(z^2\le\xi Z^2\),
\[
 \frac{\sqrt q}d=1+\frac{zc_q(1-z)}d\ge1+Vz,\qquad
 \frac qd\le M_2,\qquad \frac2{(1+q)d}\le M_2.
\]
This proves~\eqref{near:tworow}.

For~\eqref{near:jump}, retain the transition from node \(0\) to \(3\),
which flips both signs. Put \(b^2=(r_1^2+r_2^2)/2,\ b\ge0\),
\(\zeta=z\sqrt{2q}\) and
\(\alpha=\sqrt{1-\eta^2}+(1-\sqrt{1-\eta^2})b\).
Then \(G_0^2=r_0^2+\zeta^2(b^2-r_0^2)\).
A norm support gives
\[
 \sqrt{G_0^2+p^2(r_3^2-r_0^2)}
 \ge\alpha G_0+p\sqrt{1-\alpha^2}\sqrt{r_3^2-r_0^2}
 \ge\alpha G_0+p\eta(r_3^2-b).
\]
The second inequality follows by concavity in \(r_3^2\). At \(b^2\)
the correction on the right is nonpositive, and at \(1\) use
\(1-\alpha^2\ge\eta^2(1-b)\) and \(1-r_0^2\ge1-b\).
The choice of \(\alpha\) is useful because it is affine in \(b\),
so dividing \(\alpha G_0\) by \(b>0\) at fixed \(r_0/b\) still
permits a comparison at just the two endpoints. Apply the proof of
\eqref{near:lift} to \(\alpha G_0\) with \(a=r_0\),
\(t=t_0\), replacing the coefficient of \(b-b^2\) by \(z\Delta_*\).
The test at \(1\) is unchanged. At zero, if \(\Delta_*=0\) use
\(\sqrt{1-\eta^2}\ge t_0\). Otherwise \(t_0^2\le1-\zeta^2\)
and a support of slope \(t_0\) leaves
\[
 \zeta\sqrt{1-\eta^2-t_0^2/(1-\zeta^2)}
 \ge\zeta\sqrt{1-\eta^2-t_0^2-\zeta^2}\ge z\Delta_* .
\]
Write \(r_3^2-b=(r_3^2-b^2)-(b-b^2)\). The coefficient of \(b-b^2\)
is now at least \(z(\Delta_*-Z\eta)\ge0\). Use
\(b-b^2\ge(D_1+D_2)/2\) by concavity,
\(\mathbb E(b^2-r_0^2)=S_0/2\) and
\(\mathbb E(r_3^2-b^2)=(L_1+L_2)/2\). The new positive term uses
\(1/d\ge1\). This gives exactly the two replacements.
\end{proof}

\subsection{The finite induction step}\label{near:finite}

We now reduce the induction to inequalities involving finitely many
rational numbers. The two continuous variables \(m,x\) at the parent
are handled by triangular subdivision. The two additional variables
\(u,v\) describing the children give a polytope above each triangle.
The variables for the grandchildren are eliminated by monotonicity.
For fixed supporting directions the lower bounds will be concave on
each polytope, so it will suffice to evaluate them at the vertices.
The remaining continuous variable, \(\xi\), is handled by Bernstein
coefficients. The order of these reductions matters, since a separate
choice of the best direction at each vertex would not justify an
interior bound.

\begin{proof}[Proof of Lemma~\ref{near:certificate}]
We verify the hypotheses of the induction for every admissible state,
including states on a face or a shared grid edge. The entry point is
\texttt{near/check.py}. It verifies the tables, the polynomial signs
and the hypotheses on the constants, reconstructs the bounds from the differential inequality and from supporting
tangents, and builds and runs \texttt{mesh.cpp}. Below, grid
coordinates mean
\[
 M=Nm,\qquad X=Nx,\qquad Y=Nu,\qquad V=Nv.
\]
In this geometric description \(V\) denotes a coordinate. The constant
denoted by \(V\) in~\eqref{near:tworow} is used only in that estimate.

\paragraph{Parent triangles.}
For each square with lower left corner \((i,j)\),
\(-N\le i<N,\ a_l\le j<b_l\), join the center to the corners
and the side midpoints. Generate the two triangles in each quadrant,
one for each incident side. Retain the triangles whose three vertices
satisfy \(|M|+X\le N\). Both boundary lines of the domain are grid
diagonals wherever they cross a square. Thus each full square contributes
eight distinct triangles and each half-square four, covering the closed
part of the state domain in each square. Any boundary point of a discarded square belongs to
a retained triangle of an adjacent square. There are no gaps at the
horizontal endpoints of~\eqref{near:bands}. The routine
\texttt{certify} checks each square separately and then the total
\(8(b_l-a_l)(2N-a_l-b_l)\), by area.

On each resulting triangle \(\mathcal T\), \(F_l\) is affine because
both possible diagonals are unions of edges. The numbers \(M-X,M+X\)
stay respectively in fixed intervals \([d,d+1],[e,e+1]\) with integer
endpoints, since the only interior grid lines of the forms \(M\pm X\)
equal to integers are these same diagonals. The values of \(2X\) at
its vertices are integers ranging from \(B_0\) to \(B_0+1\), where
\(B_0=\min_{\mathcal T}2X\). The routine \texttt{Cell::examine}
checks these facts. A bound obtained from the differential inequality, or \(x/2-\max(0,J(m))\)
from~\eqref{near:baseline}, suffices directly when it dominates \(F_l\)
at all three vertices. The former is affine after interpolation and
the latter concave. Here \(J\) is affine on a parent triangle since
its knots occur on grid lines, and
\(-\xi J(m)\ge-\max(0,J(m))\). For the differential bound, use the pair starting at
\(k=2\lfloor j/2\rfloor\). The triangle lies in that pair and
\(k+\max(|i|,|i+1|)\le N\), since its square contains a triangle in the state domain. Both nodal estimates are therefore available. At this step
use the full noise interval.

\paragraph{Child cells.}
For integers \(k,l'\ge0\), set \(R=Y-k,\ S=V-l'\).
The exact constraints in a pair of unit cells are
\begin{equation}\label{near:face}
 \begin{aligned}
 (M,X)&\in\mathcal T,\qquad  R+S\le 2X-k-l',\\
 0\le R&\le U=\min(1,N-|M-X|-k),\\
 0\le S&\le V_*=\min(1,N-|M+X|-l').
 \end{aligned}
\end{equation}
Use all pairs satisfying
\[
 k\le N-\max(|d|,|d+1|),\qquad
 l'\le N-\max(|e|,|e+1|),\qquad k+l'\le B_0.
\]
These ranges suffice even at an endpoint. For a positive influence
coordinate take its ceiling minus one as the cell index, and for zero
take zero. Since \(N-|M-X|\) ranges within a single interval between
successive integers, the chosen \(k\) never exceeds the first bound.
The same holds for \(l'\). Unless both coordinates are zero,
\(k+l'<Y+V\le B_0+1\). The zero case is immediate.
On the chosen triangle both upper bounds in~\eqref{near:face}
are nonnegative and affine since sign changes and changes at the
cutoff \(1\) can occur only at integer endpoints.

To list vertices, use the last two barycentric coordinates of
\(\mathcal T\) and \(2R,2S\) as four variables. There are eight
inequalities, three for the triangle and five more in~\eqref{near:face}.
The function \texttt{vertices} tries all \(\binom84\) choices of four
active constraints, solves nonsingular systems by Cramer's rule and
retains precisely the feasible solutions. A vertex requires four
independent active rows. Otherwise a common null direction allows
motion in either direction while preserving all inactive strict inequalities.
Move in both directions to the first new active constraints.
Boundedness guarantees both endpoints. The original point is a convex
combination of these two points of higher active rank. Iterating gives
a convex combination of the listed vertices, even in lower dimension. Duplicate
vertices are removed. Doubled caps for \(R,S\) are in
\(\{0,1,2\}\) at triangle vertices. The doubled cap for the sum varies
by two across the triangle and is even there. If its maximum exceeds
four its minimum is at least four, so it may be replaced by four
throughout. Thus the vertex list can be reused for the same nine
integer cap values, encoded injectively in base five. The program
checks exact divisibility when representing all barycentric coordinates,
\(R,S,M,X\) as multiples of \(1/120\), as well as the bounds defining the state domain.

\paragraph{Descendant bounds on a polytope.}
The two child estimates are
\[
 A_l(m-x,u)+\xi J(m-x),\qquad A_l(m+x,v)+\xi J(m+x).
\]
They are concave on~\eqref{near:face} for fixed \(\xi\), since the
arguments are affine and remain in their own grid cells, and \(J\)
is affine on each grid interval.
The estimate using two restrictions per path requires bounds on all
four grandchildren. It is used only at \(N=96\). Let
\(B_1=B_0+1\).
From~\eqref{near:grand}, \(Ny_i\le j_i\) with
\[
 \begin{aligned}
 j_0&=\min(N,2k+2),&
 j_3&=\min(N,2l'+2),\\
 j_1&=\min(j_0,B_1+1-k+l'),&
 j_2&=\min(j_3,B_1+1+k-l').
 \end{aligned}
\]
For an integer \(j_*\), linearly interpolate the column
\[
 B_{j_*}(i/N)=F_0\bigl(i/N,\min(j_*,N-|i|)/N\bigr).
\]
Whenever \(Ny\le j_*\), \(F_0(m',y)\ge B_{j_*}(m')\) at all
admissible states. Indeed the horizontal line \(Ny=j_*\) follows grid edges.
Below it the comparison holds at triangle corners by row monotonicity,
hence on each triangle by affinity. At \(j_*=0\) use the bottom edge.

The four signed means of the grandchildren, multiplied by \(N\),
lie in intervals of length two beginning respectively at
\[
 d-k-1,\qquad d+k,\qquad e-l'-1,\qquad e+l'.
\]
For each such interval form a concave minorant of \(B_{j_i}\)
and separately of \(J\). Given three consecutive ordinates \(a,b,c\),
retain the two linear segments if \(a+c\le2b\). Otherwise use
\(b+(c-a)(t-1)/2\) on \(0\le t\le2\), or \(b\cdot(2-t)\) when \(c=0\).
In each case comparison at the three knots proves the bound.
Outside the admissible range one extra knot can be extrapolated from
the two nearest knots. This has no effect on the original function
within the range, since the interpolation on any grid interval
inside the domain uses only its two endpoint values. The routine \texttt{Cell::bound} implements these
rules. Adding \(\xi\) times the second minorant preserves concavity.

\paragraph{Testing all noise levels.}
On the entire interval, or a specified subinterval with
\(\xi=\alpha+\tau(\beta-\alpha)\), \(0\le\tau\le1\),
the restrictions give a row
\[
 \kappa W(h)\ \ge\ \sum_j a_j(\tau) W(h_j)+C(\tau),
 \qquad \kappa=2\ \text{or}\ 4,
\]
where the \(a_j\) have nonnegative Bernstein coefficients of degree
\(r=1\) or \(2\), and each coefficient of \(C\) is affine in the
spatial variables. Write \(a_{ji},C_i\) for these coefficients.
For each child or grandchild let \(b_{j0},b_{j1}\) be the bounds
just constructed at the two endpoints. Their affine interpolation
bounds \(W(h_j)\) throughout, since the induction claim at every
noise level uses exactly the corresponding correction \(\xi J\)
or its minorant.
For \(k=0,\ldots,r+1\), test the margins
\begin{equation}\label{near:controls}
 \frac1{\kappa}\sum_{\substack{i+\nu=k\\0\le i\le r,\ 0\le\nu\le1}}
 \frac{\binom ri}{\binom{r+1}k}
 \left(\sum_j a_{ji}b_{j\nu}+C_i-\kappa\xi_\nu J(m)\right)-F_l(m,x),
 \qquad (\xi_0,\xi_1)=(\alpha,\beta).
\end{equation}
This is precisely the product rule
\(B_i^r B_\nu^1=\binom ri B_{i+\nu}^{r+1}/\binom{r+1}{i+\nu}\).
Each margin is concave on the polytope for fixed supporting directions.
Thus nonnegativity at every vertex implies the full row.

The degree-one rows~\eqref{near:fixed} and~\eqref{near:tworow} use
the endpoint values. For the one-coordinate test use
\eqref{near:fixed} on the whole interval or on an initial part.
In the latter case the program partitions \([1/32,1/2]\) in \(\xi\)
by dividing each of \([2^{-i},2^{1-i}]\), \(i=5,4,3,2\), into
24 equal intervals. It adds three equal intervals on \([1/2,1]\).
The initial part ends at a partition point at or below \(1/2\).
In \texttt{One} the initial endpoint is \(1/2\), or
\(\texttt{startAt(first)}/768\), and \texttt{readTangents} checks
the indices of all \(99\cdot512\) pairs of generated bounds.
For each selected row, \texttt{One} also compares the right endpoint
of each interval to the left endpoint of the next by integer cross
multiplication, and requires the last endpoint to equal one.
Use~\eqref{near:tangent} on every remaining interval.
For an interval with endpoints \(z_0,z_1\), take
\((u,v)=(z_0,z_0),(z_0,z_1),(z_1,z_1)\). Its three controls of
the coefficients of \(W_-,W_+,x\) are
\[
 (1-\lambda uv,\ 1+\delta uv,\ b\cdot(u+v+uv)/2).
\]
The two-coordinate rows use \([0,1]\) in \(\xi\), including the
limiting control at zero. This never requires defining \(W\) at \(p=0\).

Two restrictions can give complementary estimates on the same
polytope. To combine them, take lower bounds
\(a_i,b_i\) for their least margins at each vertex \(i\), minimizing
over all their controls and tested noise intervals. The function
\texttt{mixture} requires a \emph{single} \(\theta\in[0,1]\)
with \((1-\theta)a_i+\theta b_i\ge0\) for every \(i\).
It rejects a pair of negative margins at the same vertex. For
\(a_i<0,\ b_j<0\) the remaining conditions are exactly
\(a_i b_j\le b_i a_j\), by comparison of all lower and upper bounds
on \(\theta\). Indeed, the two inequalities require
\[
 \frac{-a_i}{b_i-a_i}\le\theta\le \frac{a_j}{a_j-b_j},
\]
where the denominators are positive after excluding two negative
margins at one vertex. Taking the greatest lower bound and least
upper bound, with \(0,1\) as defaults, proves simultaneous feasibility.
At any fixed noise level the two margin functions are concave
in the spatial variables and dominate \(a_i,b_i\) at vertex \(i\).
Their convex combination with this same \(\theta\) is therefore
nonnegative throughout the polytope at every noise level. In
particular the two rows need not have the same degree or partition
of the noise interval.

\paragraph{Two reductions of the vertex list.}
The routine \texttt{Cell::sweep} fixes \(k\) and visits \(l'\) in
decreasing order. If one common one-coordinate row suffices at the
three triangle vertices with \(R=U,\ S=V_*\), it suffices on their
affine graph by concavity. Even if this graph exceeds the allowed sum,
the check merely evaluates a lower expression at the two individual
upper bounds. Both child bounds can only improve when either
influence decreases. For fixed \(k\), lowering \(l'\) decreases the
upper endpoint of \(V\) or leaves it unchanged, and the parent
triangle and the upper endpoint of \(Y\) stay fixed. This covers all remaining \(l'\) at this \(k\).

For \(N>96\), when both individual upper bounds allow the entire interval
up to \(B_1\), the routine \texttt{Cell::saturated} first tries
\(Y+V=2X\), which suffices by monotonicity. In a pair of cells
the feasible interval for \(Y\) is
\[
 [\max(k,2X-l'-1),\ \min(k+1,2X-l')].
\]
Its endpoints are affine between consecutive integer values of \(2X\).
The interval is feasible exactly when \(k+l'\le2X\le k+l'+2\).
It therefore exists on the entire triangle, on an extremal face,
or nowhere. The two graphs of its endpoints are affine on the
applicable triangle or face. Every point between them is a convex
combination of points on the two graphs above parent vertices, where
both coordinates are integers. Thus it suffices to test all integer
pairs summing to \(2X\) at the parent vertices.
Use one fixed row and the worst margin among these pairs at each
vertex. One may combine with the differential bound or~\eqref{near:baseline}
using the preceding common-weight test. If the row uses the partition
into sixths on \([1/2,1]\), one may first discharge each such sixth
using a differential bound that holds at all three vertices. The common-weight
test then covers every remaining interval.
If this reduction fails the ordinary sweep is required.

\paragraph{Directed arithmetic and results.}
The code uses rational arithmetic in Python. The C++ verifier uses
scale \(2^{46}\), lifting each original ordinate exactly by a factor
of four. In \texttt{arithmetic.hpp}, division of a signed integer by
a positive integer is corrected for a nonzero remainder to obtain
the floor or ceiling. Products use signed 128-bit temporaries wherever
needed. The integer square root starts at a power of two and checks
the two bounding squares. Shift counts are bounded by the tested bit
length. Narrowing is checked and the executable is built with
nonrecovering undefined-behavior checks.

For clarity, in \texttt{angular.hpp}, \texttt{One} and \texttt{Two}
propose dyadic directions from parent and descendant heights and
lengths. Their selection does not establish any signs. For each fixed
choice, costs are rounded up and gains down. In~\eqref{near:sigma},
\(T\) is rounded up, \(1+t-3T/2\) down and both contributions
to the minimum up. The positive factor \(\beta\) is rounded down.
For~\eqref{near:fixed} the subinterval endpoint \(T\)
is rounded up in the calculation of \(\delta\). For~\eqref{near:tworow}
the positive
lengths \(L_i\) and \(S_0/\sqrt2\) are rounded down, the costs \(S_i\)
and \(A_0'\) up. The proposed \(\eta\) in~\eqref{near:jump} is at
most \(.61\beta_0\), with fallback to zero if its condition fails.

A lower bound \(b\le W(h_j)\) may be negative. We first round the
coefficient \(a\) down to \(\tilde a\in[0,a]\). Since \(W(h_j)\ge0\),
\[
 aW(h_j)\ge\tilde a W(h_j)\ge\tilde a b.
\]
The Bernstein product test uses this weaker row with coefficients
fixed on the whole spatial polytope. Parent heights and the subtracted
\(J(m)\) are rounded up, descendant heights and their \(J\)'s down.
A negative coefficient of \(x\) requires the upper endpoint for \(x\).
For a signed slope times \(Z\) we use the endpoint giving the lower
product. Concavity applies to the exact expressions before rounding.

The direct and saturated tests count parent triangles. The last two columns
count the enumerated polytopes and those among them using the
two-coordinate estimate. The verifier recomputes all entries.
\[
\begin{array}{r|r|rr|rr}
 N & \text{Triangles} & \text{Direct} & \text{Saturated}
   & \text{Enumerated} & \text{Two coordinates}\\ \hline
 96 & 61\,952 & 0 & 0 & 4\,118\,634 & 4\,085\,139\\
 192 & 23\,040 & 0 & 19\,904 & 4\,240 & 0\\
 384 & 47\,616 & 1\,025 & 43\,455 & 1\,183 & 0\\
 768 & 194\,560 & 155\,535 & 37\,136 & 121 & 0
\end{array}
\]
These checks exhaust the parent triangles and their child polytopes.
On each, at least one estimate, or one common convex combination,
proves~\eqref{near:ind} throughout the noise interval, completing the induction.
\end{proof}

\section{Proof of Theorem~\ref{ts:theorem} on Tsallis mutual information}\label{ts:appendix}

The proof for arbitrary means uses the reductions of
Section~\ref{cube} but does not assume Theorem~\ref{main}.
The induction keeps track of the prior through a polynomial in the
signed mean. A stronger estimate at one correlation then serves as
the initial condition for a differential comparison.
All file names in this appendix are relative to \texttt{anc/tsallis/}.

We use the notation of Section~\ref{contributions}. Dividing
\eqref{ts:information} by two gives the equivalent comparison
\begin{equation}\label{ts:bound}
 \underbrace{\mathcal S(\mu)-\mathbb E\mathcal S(T_\rho f)}_{D_f(\rho)}
 \ \le\
 \underbrace{\sqrt2-\mathcal S(p)}_{\Delta_\rho},
 \qquad p=(1-\rho)/2 .
\end{equation}
For \(9/10\le\rho\le1\) we invoke \cite[Theorem~3.10]{jmw},
including its equality statement. The proof below treats
\(0<\rho<9/10\), the range in \cite[Conjecture~3.11]{jmw}.
Reflection extends the result to negative correlations since
\(T_{-\rho}f(x)=T_\rho f(-x)\) and \(\mathcal S(1-p)=\mathcal S(p)\).

The induction in Appendix~\ref{ts:profiles} covers the range
\(16/25\le\rho\le9/10\) and gives the stronger bound at \(\rho_0=16/25\). Appendices~\ref{ts:energy}--\ref{ts:sides}
provide the estimates needed to continue it to smaller correlations.
We complete the proof in Appendix~\ref{ts:assembly} and describe the
finite checks in Appendix~\ref{ts:checks}.

\subsection{An induction that retains the cost of the prior}\label{ts:profiles}

Throughout this subsection \(m=2\mu-1\) is signed. For \(0<\rho<1\) set
\[
 c=\mathcal S(p)-1,\qquad
 s=2\sqrt{p(1-p)}=c(2+c)=\sqrt{1-\rho^2}.
\]
We follow the induction in
\cite[Proposition~4.16 and Appendix~E.1]{jmw}.
We retain their two-point inequality, choose new profiles and
compare the even part of each profile with the loss of prior entropy.
The last comparison strengthens the criterion in
\cite[Proposition~A.1, eq.~(90)]{jmw} by a bias-dependent term.
\begin{proposition}\label{ts:prop:profiles}
For \(.155\le c\le .330\) one has \(D_f(\rho)\le\Delta_\rho\).
At \(\rho=16/25\) one has the stronger bound
\begin{equation}\label{ts:eq:profile-anchor}
 D_f(16/25)\le \Delta_{16/25}
       \bigl(1-.04m^2-.10m^8-.30m^{16}\bigr).
\end{equation}
Equality in either bound holds exactly for dictator functions.
\end{proposition}

The range of the first assertion is
\([\sqrt{1-.7689^2},\sqrt{1-.334025^2}]\) in \(\rho\).
In particular it contains \([16/25,9/10]\).

\subsubsection{The two-point inequality}
For this range we use a different kernel from the one in
Section~\ref{ts:oldkernel}. Following~\cite[eqs.~(44)--(45)]{jmw},
we write \(G_{\rm mid}\) for the intermediate-correlation kernel.
Set \(L=.654\), \(\lambda(z)=L-.240z+.113z^2\) and
\(h(t)=2\sqrt{t(1-t)}\). Then
\[
 G_{\rm mid}(t)=(\mathcal S(t)-1)
 \left(1+\frac{2t-1}{1+h(t)\lambda(h(t))}\right).
\]
Since \(\lambda(z)\ge .414\) for \(0\le z\le1\), the kernel is
nonnegative, vanishes at \(0,1\) and satisfies
\(G_{\rm mid}(t)+G_{\rm mid}(1-t)=2(\mathcal S(t)-1)\). Given \(0\le u<v\le1\), write \(z=v-u\) and
\begin{align*}
 J&=\tfrac12\bigl(G_{\rm mid}(u+pz)+G_{\rm mid}(v-pz)-G_{\rm mid}(u)-G_{\rm mid}(v)\bigr),\\
 W&=z-\frac{G_{\rm mid}(v)-G_{\rm mid}(u)}{2L},\qquad
 M=\alpha G_{\rm mid}(v)+(1-\alpha)G_{\rm mid}(u).
\end{align*}
For the parameters in the table below,
\cite[Lemma~4.15(2), condition (S1), and Table~2]{jmw} gives
\begin{equation}\label{ts:eq:profile-pair}
 J>0,\qquad J(M+\Lambda J)>\beta s^2 W^2 .
\end{equation}
The parameters \((c,p,\beta)\) correspond to \((r-1,d,\mu)\) in
\cite[Table~2]{jmw}. We use the following rows.
\[
\begin{array}{c|c|ccc|c}
 \text{cell}&c&\alpha&\Lambda&\beta&4096p\\ \hline
 2&[.155,.200]&.634&1.248&.20755&[117,209]\\
 3&[.200,.260]&.609&1.227&.20877&[208,391]\\
 4&[.260,.305]&.577&1.226&.20991&[390,592]\\
 5&[.305,.330]&.559&1.207&.21050&[591,759]
\end{array}
\]
The last column encloses all crossover probabilities in the indicated
range, in units of \(1/4096\). We restrict cell 5 to the displayed range.

\subsubsection{Choosing the split}
Apply Lemma~\ref{cap} to an increasing indicator with at least \(r\)
active coordinates. With \(\tau=1-|m|\), the two bounds needed here are
\[
 \begin{aligned}
 C_4(m)&=\min\{\tau,\,\tau/2+1/16,\,3/8\},\\
 C_5(m)&=\min\{\tau,\,3\tau/5+1/40,\,\tau/5+7/40\}.
 \end{aligned}
\]
In particular we can choose an active coordinate with influence
\(0<x\le C_r(m)\le1-|m|\). The two signed means are \(m-x\) and \(m+x\).

\subsubsection{Induction with a prescribed profile}
Fix a band \([a,b]\) of \(c\) inside one cell. Let \(B\) be a nonnegative
polynomial on \([-1,1]\) with \(B(0)=1\) and \(B(\pm1)=0\).
The goal for increasing \(f\) is
\begin{equation}\label{ts:eq:profile-ind}
 \mathbb E G_{\rm mid}(T_\rho f)\ge c B(m).
\end{equation}
We will specify \(B\) and verify the finite conditions below. Use \(r=4\)
for the main bands and \(r=5\) for the additional band containing \(16/25\)
in the correlation variable. For fewer than \(r\) active coordinates,
pad the input with inactive coordinates to reach \(r-1\) after deleting
unused bits. The finite check on \(r-1\) bits proves strict inequality
except at constants and increasing dictators. These give equality by the
identities for \(G_{\rm mid}\).

In the induction step, take a split as above. Set \(u=T_\rho f_-\) and
\(v=T_\rho f_+\) on the remaining cube. The positive noise kernel and
activity imply \(u<v\) at every point. The signed means of \(f_\pm\)
are \(m\pm x\), and each has fewer active coordinates than \(f\).
Write
\[
 y_-=\mathbb E G_{\rm mid}(u)/c,\qquad y_+=\mathbb E G_{\rm mid}(v)/c,\qquad
 e=\mathbb E J/c,
\]
\[
 Q=\alpha y_++(1-\alpha)y_-,\qquad k=c/L,\qquad
 K=\beta(2+c)^2,\qquad \xi=x-\tfrac{k}{2}(y_+-y_-)=\mathbb E W .
\]
By Cauchy--Schwarz and \eqref{ts:eq:profile-pair},
\[
 (\mathbb E J)\,\mathbb E(M+\Lambda J)
 \ \ge\ \left(\mathbb E\sqrt{J(M+\Lambda J)}\right)^2
 \ >\ \beta s^2(\mathbb E |W|)^2
 \ \ge\ \beta s^2(\mathbb E W)^2 .
\]
Consequently \(e(Q+\Lambda e)>K\xi^2\). By Section~\ref{ts:split} the normalized cost of the
parent is \((y_++y_-)/2+e\) and strictly exceeds
\[
 R_x(y_+,y_-)=\frac{y_++y_-}{2}
       +\frac{\sqrt{Q^2+4\Lambda K\xi^2}-Q}{2\Lambda}.
\]
This is increasing in both variables on the nonnegative quadrant.
Indeed the square root is positive since \(x>0\), and each partial
derivative is at least
\[
 \frac12\left(1-\frac{\alpha}{\Lambda}
                -k\sqrt{\frac K\Lambda}\right)>0 .
\]
Here we used \(\alpha\ge1/2\) and bounded the contribution of the
derivative through \(\xi\) by using
\(\sqrt{Q^2+4\Lambda K\xi^2}\ge2\sqrt{\Lambda K}|\xi|\).
The strict sign is checked at \(c=b\), where the lower bound is smallest.

We may now substitute \(y_\pm=B(m\pm x)\) by induction. Introduce the
polynomial divided differences
\[
 A=\frac{2B(m)-B(m+x)-B(m-x)}{2x^2},\qquad
 C=\frac{B(m+x)-B(m-x)}{2x}.
\]
The arithmetic mean is \(B(m)-x^2 A\) and \(\xi=x(1-kC)\).
If \(A\le0\) the mean already suffices. If \(A>0\), the nonnegative root
of \(t(Q+\Lambda t)=K\xi^2\) is at least \(x^2 A\) provided that
\begin{equation}\label{ts:eq:profile-close}
 A\bigl[B(m)+(2\alpha-1)x C+(\Lambda-1)x^2 A\bigr]
 \le \beta(2+c)^2(1-cC/L)^2 .
\end{equation}
We check this on \(|m|\le1\), \(0\le x\le C_r(m)\) at both band endpoints.
To see why these suffice, the verifier also checks \(B'<L/b\) throughout
\([-1,1]\). The mean value theorem then gives \(1-cC/L>0\).
If \(C\ge0\), the function \((2+c)(1-cC/L)\) is concave in \(c\).
If \(C<0\) it is increasing. In either case it attains a minimum at a band
endpoint. This completes the induction, with strict inequality in every
inductive step.

\subsubsection{Returning to arbitrary Boolean functions}
For increasing \(f\), apply \eqref{ts:eq:profile-ind} also to
\(f^*(x)=1-f(-x)\). It is increasing with signed mean \(-m\), and
\(T_\rho f^*(x)=1-T_\rho f(-x)\). Averaging yields
\begin{equation}\label{ts:eq:profile-sym}
 \mathbb E \mathcal S(T_\rho f)\ge 1+cB_{\rm ev}(m),\qquad
 B_{\rm ev}(m)=\tfrac12\bigl(B(m)+B(-m)\bigr).
\end{equation}

For arbitrary \(f\), Lemma~\ref{sort} applied to the strictly concave
function \(\mathcal S\) preserves the mean and can only decrease the
left side of \eqref{ts:eq:profile-sym}. Thus \eqref{ts:eq:profile-sym}
holds in general. At \(m=0\) equality forces the sorted function to be
a dictator by the strictness in \eqref{ts:eq:profile-ind}. Equality in
the sorting step then forces the original function to be a dictator.

It remains to check
\begin{equation}\label{ts:eq:profile-even}
 c(1-B_{\rm ev}(m))+\Delta_\rho\Gamma(m)
 \le \sqrt2-\sqrt{1+\sqrt{1-m^2}},
\end{equation}
strictly for \(m\ne0\). Here the main check uses \(\Gamma(m)=.001m^2\),
which suffices even after dropping the correction. At the additional
band it uses \(\Gamma(m)=.04m^2+.10m^8+.30m^{16}\).
Indeed \(\mathcal S(\mu)=\sqrt{1+\sqrt{1-m^2}}\), so
\eqref{ts:eq:profile-sym} and \eqref{ts:eq:profile-even} give
\(D_f(\rho)\le(1-\Gamma(m))\Delta_\rho\).

For the finite check put \(y=m^2\), \(g(y)=(1-B_{\rm ev}(m))/y\)
by polynomial continuation and \(R=1.414214>\sqrt2\). Define
\[
 U=b\,g+(R-1-a)\Gamma(m)/y,\qquad V=2RU-yU^2.
\]
The verifier proves \(g>0\) and, throughout \(0\le y\le1\),
\[
 1-yU>0,\qquad 1-yV>0,\qquad 1-2V+yV^2>0 .
\]
The left side of \eqref{ts:eq:profile-even} is at most \(yU\).
For \(y>0\), the last two tests yield \(1-yV>\sqrt{1-y}\), hence
\((\sqrt2-yU)^2\ge 2-yV>1+\sqrt{1-y}\). The first test ensures
\(\sqrt2-yU>0\). This proves \eqref{ts:eq:profile-even} with the stated
strictness. At \(m=0\) it is an identity.

\subsubsection{Certifying the induction and the prior comparison}
The two input files in \texttt{profiles/} specify rows
\([i,10^6a,10^6b,(v_1,\ldots,v_d),r]\) with cell index \(i\) and \(r=4\)
if omitted. For the Chebyshev polynomials \(T_j\) of the first kind, use
\[
 B(m)=(1-m^2)\left[1+10^{-11}
      \sum_{j=1}^{d}v_j\bigl(T_j(m)-T_j(0)\bigr)\right].
\]
The thirteen consecutive bands of \texttt{bands.json} have endpoints
\[
 .155,\ .200,\ .230,\ .260,\ .284,\ .295,\ .305,\ .314,\
 .320,\ .324,\ .326,\ .328,\ .329,\ .330 .
\]
The row in \texttt{anchor.json} uses \(r=5\) and
\([.329802,.329803]\). Its \(p\) interval contains \(9/50\), as checked
by enclosing \(p(c)=(1-\sqrt{1-c^2(2+c)^2})/2\) at both endpoints.

For each row, \texttt{verify.py} checks strict positivity of the bracket
defining \(B\), the upper bound on \(B'\), the derivative test for \(R_x\),
the comparison with \(\Gamma=.001m^2\), the induction base and
\eqref{ts:eq:profile-close}. The script \texttt{verify\_anchor.py}
also checks the stronger comparison on its own band.
Here are details of the arithmetic.

\paragraph{Polynomial tests.}
On each affine piece \([u,v]\) of \(C_r\), write
\(m=(u+vs)/(1+s)\) and \(x=C_r(m)t/(1+t)\) with \(s,t\ge0\), using
local variables and including their limits at infinity. The program
clears the positive denominators using total degree in the first
variable and degree in \(x\) in the second. An array with strictly
positive coefficients certifies positivity on the full closed piece
after division by the corresponding powers of \(1+s,1+t\).
If needed, it subdivides a variable by replacing a polynomial \(P\)
of degree at most \(N\) by
\((2+s)^N P(s/(2+s))\) and \(P(1+2s)\). These two substitutions cover
\([0,1]\) and \([1,\infty]\). The univariate tests use the same rule.

\paragraph{Small cubes.}
Starting with the constant functions on zero bits, recursively join
every ordered pair of increasing sections \(f_-\le f_+\). This gives
20 functions on three bits and 168 on four bits. After removing
constants and increasing dictators, one may group tables by the number
of ones and the multiset of vectors \((a_0,\ldots,a_\ell)\) over vertices,
where \(a_j\) counts ones at Hamming distance \(j\) on \(\ell=r-1\) bits.
There are 7 and 27 classes, respectively. The posterior at that vertex
is \(\sum_j a_j p^j(1-p)^{\ell-j}\). On a subinterval of \(p\), lower
and upper bounds follow by bounding \(p\) and \(1-p\) separately.
For a posterior in \([l,h]\), enclose \(\mathcal S\) and \(2\sqrt{t(1-t)}\) by
the same rule, then bound \(\lambda\) term by term. For a positive
denominator interval \([d_-,d_+]\), use \((2l-1)/d_-\) as a lower bound
for the quotient in \(G_{\rm mid}\) when \(2l<1\) and \((2l-1)/d_+\) otherwise.
A trivial lower bound of zero is always available. All bounds round
outwards on a mesh of \(10^{-18}\) using integer square roots and
directed integer division. A subinterval passes when the lower cost
bound exceeds the upper bound for \(c B(m)\) in every class. Otherwise
the program bisects it and requires both halves to pass.

For the thirteen bands, the verifier accepts 325 terminal regions for
\eqref{ts:eq:profile-close} and 2,596 for the induction base.
The additional band requires 150 and 1, respectively. Together with \eqref{ts:eq:profile-pair}
this proves Proposition~\ref{ts:prop:profiles}.

\subsection{Entropy production and the first Fourier level}\label{ts:energy}
For the rest of the proof we may complement \(f\) so that
\(g=2f-1\) has mean \(m\ge0\). The objective is invariant under this
change. Thus \(m=|2\mu-1|\) in estimates for the original indicator.
Use the following functions in the signed variable.
\[
 \psi(x)=1-\frac{\sqrt{1+x}+\sqrt{1-x}}{2},\qquad
 F(x)=\int_0^x\sqrt{\psi''(v)}\,dv,\qquad z=T_\rho g .
\]
Since \(\mathcal S((1+x)/2)=\sqrt2(1-\psi(x))\), our target is
\begin{equation}\label{ts:eq:target}
 d(\rho):=\mathbb E\psi(z)-\psi(m)=D_f(\rho)/\sqrt2
 \ \le\ \delta(\rho):=\psi(\rho)=\Delta_\rho/\sqrt2.
\end{equation}
We use the Walsh projections of Section~\ref{spectral}. Put
\[
 \mathcal N=\sum_{k=1}^n k\Pi_k,\qquad W_k=\|\Pi_k g\|_2^2,
 \qquad s=\rho^2 .
\]
From here on \(s\) denotes squared correlation. Parseval gives
\(\sum_{k\ge1}W_k=1-m^2\). The next inequality is a version of
\eqref{eq:half-entropy-production} for the sum over both labels.
The parameter \(b\) allows us to use the Fourier weights of \(g\)
in the derivative estimate.

\begin{lemma}\label{ts:lem:energy}
For nonconstant \(g\), \(0<\rho<1\) and \(b>0\),
\begin{align}
 \rho d'(\rho)&=\mathbb E[\psi'(z)\mathcal N z]\ge \mathbb E[F(z)\mathcal N F(z)]\notag\\
 &\ge 2b\,\mathbb E[(z-m)(F(z)-F(m))]
      - b^2\sum_{k\ge1}s^k W_k/k.                    \label{ts:eq:walsh}
\end{align}
\end{lemma}
\begin{proof}
Full support gives \(-1<z<1\) pointwise. The Walsh expansion gives
\(\rho\partial_\rho z=\mathcal N z\). If \(x^{(i)}\) denotes a flip of bit \(i\),
then
\[
 \mathbb E[v\mathcal N w]=\tfrac14\sum_i\mathbb E[(v(x)-v(x^{(i)}))(w(x)-w(x^{(i)}))].
\]
This follows by testing the bilinear identity on Walsh characters.
For two endpoint values \(a,t\) of \(z\), Cauchy--Schwarz on the segment
joining them gives
\[
 (\psi'(a)-\psi'(t))(a-t)\ge (F(a)-F(t))^2.
\]
Finally sum \(\|\sqrt{k}\Pi_k F(z)-b\,\Pi_k z/\sqrt{k}\|_2^2\ge0\)
over \(k\ge1\), using \(\|\Pi_k z\|_2^2=s^k W_k\).
\end{proof}

\subsubsection{A characteristic-function bound on the first Fourier level}
\label{ts:sec:characteristic}
The weight \(W_1\) enters \eqref{ts:eq:walsh} with the largest multiplier.
We bound it in terms of the mean. Write \(\tau=1-m\) and
\(W_1=\sum_i\widehat g(\{i\})^2\).
Set \(M=10^6\). Each of the fifteen integer rows in
\texttt{contact/w1\_data.json} has the form
\((k,y,l,z,b,[(t_j,c_j)]_j)\). Define
\begin{equation}\label{ts:eq:wl-envelope}
 A(m)=\min\left\{\tau,\ \min_{\rm rows}
    \frac{\max\{k\tau,y+l\tau\}^2}{M^2}\right\}.
\end{equation}
All \(k,y,l,b\) are positive. Thus \(A\) is continuous and nonincreasing on \([0,1]\).

\begin{lemma}\label{ts:lem:wl-envelope}
For every \(g\) as above, \(W_1\le A(m)\).
\end{lemma}
\begin{proof}
Put \(u(x)=(g(x)-g(-x))/2\). Then \(|u|\le1\) and
\(\mathbb E|u|=\mathbb E u^2\le 2\Pr(g=-1)=\tau\).
All degree-one coefficients of \(g\) are those of \(u\), so \(W_1\le \tau\)
and \(|\widehat g(\{i\})|\le\tau\).
Fix a row and suppose \(\sqrt{W_1}>k\tau/M\). Define
\[
 X=\sum_i a_i x_i,\qquad a_i=\frac{\widehat g(\{i\})}{\sqrt{W_1}}.
\]
We have \(\sum_i a_i^2=1\) and \(|a_i|<M/k\). For any \(\lambda\ge0\),
\begin{equation}\label{ts:eq:wl-stop}
 \sqrt{W_1}=\mathbb E[uX]
 \le\lambda\tau+\mathbb E(|X|-\lambda)_+.
\end{equation}
For \(|v|\le1.74\), \(|\cos v|\le e^{-v^2/2}\). On \([0,\pi/2)\) this
follows by integrating \(\tan v\ge v\), and on \([\pi/2,1.74]\) it suffices
to check \(\cos(1.74)+e^{-1.74^2/2}>0\). The lower Taylor sums of
degrees 14 and 11 for the cosine and exponential, respectively,
already prove this last inequality.

For \(T_j=t_j/1000\) all rows have \(T_j M\le 1.74 k\). Independence yields
\[
 |\mathbb E\cos(T_jX)|=\prod_i|\cos(T_ja_i)|\le e^{-T_j^2/2}.
\]
If \(T_jM\le1.57 k\), the expectation is also nonnegative.
Let \(d_j=0\) when \(c_j<0\) and \(T_jM\le1.57 k\), and
\(d_j=|c_j|e^{-T_j^2/2}\) otherwise. The certificate below verifies
\begin{align}
 z+b x^2+\sum_j c_j\cos(T_jx)&\ge(Mx-l)_+ \quad(x\ge0),
 \label{ts:eq:wl-majorant}\\
 z+b+\sum_j d_j&\le y.\label{ts:eq:wl-average}
\end{align}
Apply \eqref{ts:eq:wl-majorant} at \(x=|X|\) and take expectations.
Since \(\mathbb E X^2=1\), \eqref{ts:eq:wl-average} implies
\(M\mathbb E(|X|-l/M)_+\le y\).
Choosing \(\lambda=l/M\) in \eqref{ts:eq:wl-stop} proves
\(\sqrt{W_1}\le(y+l\tau)/M\), as required.
\end{proof}

\paragraph{Finite verification.}
The file \texttt{contact/w1\_check.py} reads the exact rows and uses only
integer and rational arithmetic. For \eqref{ts:eq:wl-average} it uses
\(e^{-v}\le(\sum_{i=0}^{60}v^i/i!)^{-1}\) for \(v\ge0\).
For \eqref{ts:eq:wl-majorant} on \(x\ge10\), it replaces each cosine term
by \(-|c_j|\) and checks the two quadratic inequalities by monotonicity.
On \([0,10]\) it checks both smooth inequalities separately at mesh
\(1/512\) with a deduction
\[
 \frac{2b+\sum_j|c_j|T_j^2}{8\cdot512^2}
\]
for the linear interpolation error. To enclose \(\cos v\) at a mesh
point, it first encloses \(\cos(v/64)\), where \(0\le v/64\le1\), by
the alternating Taylor sums of degrees 18 and 20. It applies the
double-angle formula six times with interval squaring and outward
rounding at scale \(10^{18}\). The resulting checks of all fifteen rows
cover \(5120\) subintervals each. More explicitly, before rounding the
cosines outwards, the grid expression at node \(i\) is
\[
 512^2\left[z+b\cdot(i/512)^2+\sum_j c_j\cos(T_j i/512)
          -(M i/512-l)_+\right].
\]
The routine \texttt{check\_row} uses the lower end of each cosine interval
for \(c_j>0\) and the upper end for \(c_j<0\). Its final test applies the
interpolation deduction after accounting for the factor \(512^2\).
Since each of the two smooth functions dominates their minimum at
each node, the same deduction works for both.

\subsection{Excluding contact at intermediate bias}\label{ts:middle}

At the initial correlation \(\rho_0\) we have the full correction in
\eqref{ts:eq:profile-anchor}. For smaller \(\rho\) we keep \(m^2/1000\)
and scale the remaining correction by \((\rho/\rho_0)^4\).
The exponent four gives a positive coefficient \(4-\alpha\) in the
derivative comparison below. We retain the notation of
\eqref{ts:eq:target} and the bound \(W_1\le A(m)\) of
Lemma~\ref{ts:lem:wl-envelope}.

\begin{lemma}\label{ts:lem:middle-contact}
Suppose \(.07\le m\le .90\) and \(0<\rho\le\rho_0=16/25\). Define
\begin{align*}
 P_0(m)&=m^2/1000,\qquad P(m)=.04m^2+.10m^8+.30m^{16},\\
 \theta(m,\rho)&=P_0(m)+(P(m)-P_0(m))(\rho/\rho_0)^4,\qquad
 H_m(\rho)=\delta(\rho)\bigl[1-\theta(m,\rho)\bigr].
\end{align*}
At every point where \(d(\rho)=H_m(\rho)\) one has
\(\rho d'(\rho)>\rho H_m'(\rho)\).
\end{lemma}

\begin{proof}
For \(-1\le x\le1\) set
\begin{align*}
 V(m,x)&=\psi(x)-\psi(m)-\psi'(m)(x-m),\\
 J(m,x)&=\frac{V(m,x)}{(x-m)^2},\qquad
 Q(m,x)=\frac{F(x)-F(m)}{x-m}.
\end{align*}
Use continuous values on the diagonal. On each of 105 closed intervals
\([\ell,h]\) covering \([.07,.90]\) the certificate below supplies constants
\(b,c,\alpha,\eta\) satisfying \(b>0\), \(b^2/2+c\ge0\), \(0<\alpha<4\) and \(\eta\ge0\).
Here \(c\) is a local coefficient, independent of the channel. The first test is
\begin{equation}\label{ts:eq:middle-point}
 2b Q(m,x)+c>\alpha J(m,x)+\eta (x-m)^2J(m,x)^2
 \qquad (\ell\le m\le h,\ -1\le x\le1).
\end{equation}
Multiplying by \((x-m)^2\), substituting \(z\) for \(x\), and taking expectations
gives a lower bound for the mixed term in the Walsh completion of squares.
Indeed \(\mathbb E z=m\), so \(\mathbb E V(m,z)=d\) and
\(\mathbb E V(m,z)^2\ge d^2\). Since
\(\mathbb E(z-m)^2=\sum_{k\ge1}s^k W_k\), the term involving \(c\)
can be combined with the spectral sum. Thus
\begin{align*}
 \rho d'(\rho)
 &\ge 2b\,\mathbb E[(z-m)(F(z)-F(m))]
               -b^2\sum_{k\ge1}s^kW_k/k\\
 &\ge \alpha d+\eta d^2-\sum_{k\ge1}(b^2/k+c)s^kW_k\\
 &\ge \alpha d+\eta d^2-s\,B_\ell(s),\\
 B_\ell(s)&=(b^2+c)A(\ell)+s(b^2/2+c)(1-\ell^2-A(\ell)).
\end{align*}
For the last step, at degrees \(k\ge2\) first replace \(b^2/k+c\) by
\(b^2/2+c\ge0\), then replace \(s^k\) by \(s^2\). Use
\(\sum_{k\ge1} W_k=1-m^2\le1-\ell^2\) and
\(W_1\le A(m)\le A(\ell)\), since the remaining coefficient of \(W_1\)
in the penalty after division by \(s\) is \((b^2+c)-s(b^2/2+c)>0\).

Put \(u=1-\delta\) and write
\[
 U=2u^2-1=\sqrt{1-s},\qquad v=u(1+u),\qquad
 s=4u^2(1-u^2),\qquad \sigma=4u^2(1+u)=s/\delta .
\]
Abbreviate \(\theta=\theta(m,\rho)\). Differentiation of
\(s=4u^2(1-u^2)\) gives \(\rho\delta'=s/(4uU)\), hence
\(\rho\delta'/\delta=v/U\). Also
\(\rho\,\partial_\rho \theta=4(\theta-P_0)\).
At contact, after multiplication by \(U/\delta>0\), the bound just obtained yields
\begin{align*}
 \frac U\delta(\rho d'-\rho H_m')
 &\ge U\big[\alpha+(4-\alpha)\theta-4P_0(m)
       +\eta(1-u)(1-\theta)^2-\sigma B_\ell(s)\big]-v(1-\theta).
\end{align*}
Write \(\theta_a=\theta(a,\rho)\) for \(a=\ell,h\). Both \(P_0\) and \(P-P_0\)
are increasing, so \(\theta_\ell\le \theta\le \theta_h\le P(1)<1\).
The second test is the strict positivity of the lower bound
\begin{equation}\label{ts:eq:middle-energy}
 U\big[\alpha+(4-\alpha)\theta_\ell-4P_0(h)
       +\eta(1-u)(1-\theta_h)^2-\sigma B_\ell(s)\big]-v(1-\theta_\ell)>0 .
\end{equation}
The two finite checks detailed next therefore imply the lemma.
\end{proof}

\subsubsection{Verifying the pointwise and energy bounds}
The program \texttt{contact/verify\_contact.py} uses exact integer arithmetic.
In each row of \texttt{params.json} divide the first two entries by
\(M=10^6\) to obtain \(\ell,h\), and the last four by \(C=10^7\) to obtain
\(b,c,\alpha,\eta\). The program checks the sign constraints and that consecutive
intervals meet. It evaluates \(M^4 A(\ell)\) as an integer from
\texttt{w1\_data.json}.

\paragraph{The energy polynomial.}
With \(\theta_a=P_0(a)+(P(a)-P_0(a))(625s/256)^2\),
the left side of \eqref{ts:eq:middle-energy} is a polynomial in \(u\).
The routine \texttt{energy} multiplies it by
\(2 C^2 M^4(1000 M^{16}\,256^2)^2\).
For \(u_* = 9403124/10^7\) we have
\(0<2u_*^2-1<\sqrt{369/625}\) by squaring.
Thus \(u_*\le u<1\) throughout the required correlation range.
For a polynomial \(p\) stored through degree \(k\), the routine
\texttt{positive\_on\_u} checks strict positivity of every coefficient of
\[
 [10^7(1+t)]^k\,p\!\left(\frac{u_*+t}{1+t}\right).
\]
This suffices for all \(t\ge0\). All 105 polynomials pass without
further subdivision of the bias intervals.

\paragraph{The rectangle test.}
Both \(Q\) and \(J\) are jointly convex in \((m,x)\), by the representations
\[
 Q=\int_0^1 F'((1-t)m+tx)\,dt,\qquad
 J=\int_0^1(1-t)\psi''((1-t)m+tx)\,dt.
\]
Indeed \(\psi''(x)=\sum_{\pm}(1\pm x)^{-3/2}/8\) is convex and
\(F'\) is the Euclidean norm of the two nonnegative convex functions
\((1\pm x)^{-3/4}/\sqrt8\). At \(x=\pm1\) the integral formulas hold by dominated convergence.
Indeed \(1-|(1-t)m+tx|\ge .10(1-t)\), so the respective integrands
are bounded by constants times \((1-t)^{-3/4}\) and \((1-t)^{-1/2}\).

On a rectangle of widths \(a_1,a_2\), write a point \(y=(m,x)\) as a convex
combination of its four vertices \(y_i\) with weights \(\lambda_i\).
Denote the center by \(o\) and the opposite vertex to \(y_i\) by \(y_i^*\).
Superscripts \(-\) and \(+\) indicate lower and upper bounds. Set
\[
 \begin{gathered}
 \widetilde Q_i=2Q^-(o)-Q^+(y_i^*),\qquad j_i=J^+(y_i),\qquad
 r_i=|x_i-m_i|,\\
 e=\frac{(a_1+a_2)(\max_i j_i-\min_i J^-(y_i))}{4}.
 \end{gathered}
\]
Convexity applied at \(o\) to \(y\) and \(2o-y\), and then at \(2o-y\), gives
\(Q(y)\ge\sum_i\lambda_i \widetilde Q_i\). Also \(J(y)\le\sum_i\lambda_i j_i\).
For the product we use
\[
 |x-m|J(y)\le
 \left(\sum_i\lambda_i r_i\right)\left(\sum_i\lambda_i j_i\right)
 \le \sum_i\lambda_i (r_i j_i+e).
\]
The last inequality bounds the absolute covariance under the weights
\(\lambda_i\) by one quarter the product of the ranges, by Cauchy--Schwarz
and the variance bound by the squared half-range.
Squaring and applying Jensen gives an upper bound by
\(\sum_i\lambda_i(r_i j_i+e)^2\).
Consequently the four strict tests \(2b \widetilde Q_i+c>\alpha j_i+\eta(r_i j_i+e)^2\)
certify \eqref{ts:eq:middle-point} on the entire rectangle.

\paragraph{Enclosing the divided differences.}
The fixed-point scale is \(D=10^6\,2^{42}\). Integer square roots round down,
and adding one gives a valid upper bound. Rationalization gives
\[
 J(m,x)=\sum_{\epsilon=\pm1}
 \frac{1}{4\sqrt{1+\epsilon m}
   \big(\sqrt{1+\epsilon m}+\sqrt{1+\epsilon x}\big)^2}.
\]
Each reciprocal is bounded with the opposite bounds on its denominator.
For \(0\le x\le1\) the substitution \(w=(1-x)^{1/4}\) in the primitive yields
\[
 F(x)=\int_{(1-x)^{1/4}}^1
 \sqrt{2+\frac{2w^6}{(2-w^4)^{3/2}}}\,dw,
 \qquad F(-x)=-F(x).
\]
The integrand is increasing and convex. It is \(\sqrt{2+2y^2}\) at
\(y=w^3(2-w^4)^{-3/4}\), a product of nonnegative increasing convex functions.
The lower limit is enclosed by two nested integer square roots at the
appropriate scale. On the resulting intervals use a uniform mesh of
\(2^{15}\) pieces on \([0,1]\) and include a partial first piece when necessary.
Midpoints give lower integral bounds, with the midpoint rounded down if
necessary. Trapezoids give upper bounds. The integrand uses scale \(D\)
and the integrals scale \(2D^2\).

The routine \texttt{sec} subtracts enclosures for the primitive and divides
by the positive distance after ordering the arguments. On intervals shorter
than \(.01\) it also uses the midpoint and endpoint-average bounds for \(F'\),
which is even and increasing in absolute argument. These intervals lie
strictly inside \((-1,1)\). On the diagonal it uses \(F'\) directly.
The routine \texttt{phi} bounds the two summands of \(8D^2\psi''\)
by dividing by rounded denominators. In the upper estimate it adds two
to compensate the two integer divisions before dividing by eight and taking
a square root. All further products in the rectangle tests are rounded
outward. Bisection along a longer side gives \(20\,231\) accepted rectangles
in the 105 strips. The same method also checks
the scalar bound for small bias in Appendix~\ref{ts:small}
after rescaling.

\subsection{Small and large biases}\label{ts:sides}
Two uses of hypercontractivity will finish the proof. At small bias
we need an upper bound on higher moments of a rare perturbation of
a dictator. At large bias we need a lower bound on the square-root
moment of the rarer label.

\subsubsection{The two directions of hypercontractivity}
\label{ts:sec:both-hc}

The forward inequality is the Bonami--Beckner
inequality~\cite{Bonami1970,Beckner1975}.
For the reverse inequality of Borell~\cite{Borell1982}, see
also~\cite[eq.~(1.2)]{MOS2013}. For completeness, we give the logarithmic
Sobolev semigroup proof~\cite{Gross1975} in the normalization used here.
For \(h\ge0\) on the cube and \(p>0\) write
\(\|h\|_p=(\mathbb E h^p)^{1/p}\), including \(0<p<1\).
For \(0<\rho<1\) and \(a=1+(b-1)\rho^2\) we use
\begin{equation}\label{ts:eq:both-hc}
 \|T_\rho h\|_b\le\|h\|_a \quad(b>1),\qquad
 \|T_\rho h\|_b\ge\|h\|_a \quad(0<b<1).
\end{equation}

\begin{proof}
Put \(\operatorname{Ent}(U)=\mathbb E[U\log U]-
(\mathbb E U)\log(\mathbb E U)\) for \(U\ge0\), with \(0\log0=0\).
For \(v\ge0\) we first have
\[
 \operatorname{Ent}(v^2)\le2\mathbb E[v\mathcal N v].
\]
On one bit with values \(u,w\) of \(v\), divide by \((u^2+w^2)/2\)
if positive. Writing \(x=|u^2-w^2|/(u^2+w^2)\) gives the equivalent
inequality
\[
 \tfrac12[(1+x)\log(1+x)+(1-x)\log(1-x)]
 \le 1-\sqrt{1-x^2}.
\]
Both sides and first derivatives agree at zero, and the second derivatives
are \((1-x^2)^{-1}\) and \((1-x^2)^{-3/2}\) for \(0\le x<1\).
The endpoint follows by continuity. For a product measure with independent factors use
\[
 \operatorname{Ent}_{X,Y}U
 =\mathbb E_X\operatorname{Ent}_Y U+\operatorname{Ent}_X(\mathbb E_Y U)
 \le\mathbb E_X\operatorname{Ent}_Y U+\mathbb E_Y\operatorname{Ent}_X U .
\]
Indeed \(\operatorname{Ent}_X\) is convex since \(s\log(s/t)\) is jointly
convex for \(s,t>0\). Iterate and sum the one-bit forms, using
\(\mathcal N=\sum_i(I-\mathbb E_i)\) with \(\mathbb E_i\) averaging bit \(i\).

For \(h>0\) set \(v=T_{e^{-t}}h\) and \(p=1+(a-1)e^{2t}\), for
\(0\le t\le-\log\rho\). Then \(v'=-\mathcal N v\) and
\[
 \mathbb E[v^p]\frac{d}{dt}\log\|v\|_p
 = (p-1)\left[\frac{2}{p^2}\operatorname{Ent}(v^p)
 -\frac{\mathbb E[v^{p-1}\mathcal N v]}{p-1}\right].
\]
For any \(u,w>0\), \(p>0\), \(p\ne1\), Cauchy--Schwarz on the interval
between \(u\) and \(w\) gives
\[
 \frac{(u-w)(u^{p-1}-w^{p-1})}{p-1}
 \ge \frac4{p^2}(u^{p/2}-w^{p/2})^2 .
\]
Sum over edges and apply the entropy estimate to \(v^{p/2}\).
The bracket is nonpositive for either range of \(p\). Integrating and
then approximating \(h\ge0\) by \(h+\varepsilon\) proves
\eqref{ts:eq:both-hc}.
\end{proof}

\subsubsection{Small bias and proximity to a dictator}
\label{ts:small}

In the small-bias argument we use the rescaled functions
\[
 \Psi(t)=4\psi(t)=4-2\big(\sqrt{1+t}+\sqrt{1-t}\big),\qquad
 H(t)=\int_0^t\sqrt{\Psi''(v)}\,dv=2F(t),
\]
with \(F(0)=0\). Here we allow either sign of \(m=\mathbb E g\). Write
\(z=T_\rho g\), \(r=\rho^2\), \(\delta=\Psi(\rho)\), \(K=\rho\Psi'(\rho)\) and
\(\mathcal E=\mathbb E[(\mathcal N z)\Psi'(z)]\), where \(\mathcal N\)
is the Walsh number operator. Thus \(\delta\) here is four times its value
in \eqref{ts:eq:target}. The two contact conditions below are the
value and derivative tests for \(d(\rho)-\psi(\rho)\).

\begin{lemma}\label{ts:lem:central-exclusion}
Suppose \(|m|\le .07\) and \(0<\rho\le .64\). If
\[
   \mathbb E\Psi(z)-\Psi(m)=\delta,\qquad \mathcal E\le K ,
\]
then \(g\) is a signed coordinate.
\end{lemma}

\begin{proof}
\emph{The first Fourier level.}
Let \(\Pi_k\) project onto Walsh degree \(k\) and put
\(W_1(g)=\|\Pi_1g\|_2^2\). For any \(b>0\), Cauchy--Schwarz on each edge
and completion of squares in the Walsh decomposition give
\begin{align*}
 \mathcal E&\ge \mathbb E[H(z)\mathcal N H(z)]\\
 &\ge 2b\mathbb E[(z-m)(H(z)-H(m))]
   -b^2\sum_{k\ge1}\frac{\|\Pi_k z\|_2^2}{k}\\
 &\ge 2b\mathbb E[(z-m)(H(z)-H(m))]
   -\tfrac{b^2}2\operatorname{Var}(z)-\tfrac{b^2}2 rW_1(g).
\end{align*}
Put \(V(x)=\Psi(x)-\Psi(m)-\Psi'(m)(x-m)\). For \(b=6/5\)
the scalar verification below gives, for \(|x|\le1\), \(|m|\le .07\),
\begin{equation}\label{ts:eq:central-scalar}
 2b\cdot(x-m)(H(x)-H(m))-\tfrac{b^2}2(x-m)^2
 \ge 3.344 V(x)+.75 V(x)^2 .
\end{equation}
Since \(\mathbb E V(z)=\delta\), Jensen's inequality and the energy bound imply
\[
 \tfrac{b^2}2 r W_1(g)\ge 3.344\delta+.75\delta^2-K>.666r.
\]
Indeed \(u=\sqrt{(1+\sqrt{1-r})/2}\in[.94,1)\), since
\((2\cdot .94^2-1)^2<1-.64^2\). Then \(\delta=4(1-u)\),
\(r=4u^2(1-u^2)\) and \(K=r/[u(2u^2-1)]\). Dividing by \(\delta\) reduces
the strict inequality to
\[
 3.344+3(1-u)-\frac{u(1+u)}{2u^2-1}-.666u^2(1+u)>0 .
\]
The left side is concave because
\((u+u^2)/(2u^2-1)=(1+u^{-1})\sum_{j\ge0}u^{-2j}/2^{j+1}\)
is convex. The two endpoint values of the displayed difference
are \(323560269/59937500000\) and \(3/250\), both greater than \(.005\).
Thus \(W_1(g)>.925\).
The passage from first-level Fourier concentration to proximity to a
dictator is an instance of the phenomenon described by the
Friedgut--Kalai--Naor theorem~\cite{FKN2002}.
We give the explicit estimates needed below.

\emph{A large individual coefficient.}
Set \(L=\Pi_1g/\sqrt{W_1(g)}=\sum_i a_i x_i\), \(v=\sum_i a_i^4\).
In the expansion of \(L^6\), only multiplicities \(6\), \(4+2\)
and \(2+2+2\) survive averaging. Thus
\(\mathbb E L^6=15-30v+16\sum_i a_i^6\). Combining this with
\(\mathbb E L^4=3-2v\) and \(\sum_i a_i^6\le v\) gives
\[
 D=\mathbb E(L^2-1)^2=2-2v,\qquad
 \mathbb E[L^2(L^2-1)^2]=10-26v+16\sum_i a_i^6\le 5D .
\]
Cauchy--Schwarz followed by the \(L^2\) triangle inequality yields
\[
 D=\mathbb E[(|L|-1)(|L|+1)(L^2-1)]
 \le\sqrt{2(1-\mathbb E|L|)}(1+\sqrt5)\sqrt D .
\]
Since \(\mathbb E|L|\ge\mathbb E[gL]=\sqrt{W_1(g)}>.96\),
it follows that \(v\ge1-(1-\mathbb E|L|)(1+\sqrt5)^2>.58\),
also when \(D=0\). Thus
\(\beta^2:=\max_i|\widehat g(\{i\})|^2\ge vW_1(g)>.49\).

Split on a coordinate attaining \(\beta\) and put
\(h_0=(g_++g_-)/2\), \(k_0=(g_+-g_-)/2\), so \(g=h_0+x_i k_0\).
Let \(\epsilon=\mathbb E|h_0|\) and \(e=1-\beta\).
As \(|h_0|+|k_0|=1\) and \(|\mathbb E k_0|=\beta\),
\(|m|\le\epsilon\le e<.3\). The remaining first coefficients are those
of \(h_0\), so
\(W_1(g)\le(1-e)^2+\mathbb E h_0^2\le(1-e)^2+e\).
The bound \((1-e)^2+e\) decreases on \([0,.3]\) and is \(.91\)
at \(e=.1\), so \(e<.1\). For each linear form \(L'\) of \(L^2\) norm one
on the remaining bits, the fourth-moment case of the Khintchine
inequality~\cite{Haagerup1981} gives \(\mathbb E(L')^4\le3\),
also by the fourth-moment identity above.
H\"older's inequality gives
\(|\mathbb E h_0 L'|\le\epsilon^{3/4}3^{1/4}\).
Consequently \(\|\Pi_1 h_0\|_2^2\le\sqrt3\,\epsilon^{3/2}\) and
\[
 W_1(g)\le(1-e)^2+\sqrt3\,e^{3/2}.
\]
The right side decreases on \([0,.1]\) and is below \(.925\) at \(.05\).
We conclude \(\epsilon\le e<.05\).

\emph{Exclusion near a coordinate.}
If \(\epsilon=0\), then \(z=\rho x_i T_\rho k_0\) and \(m=0\).
Unless \(k_0\) is constant, the positive noise kernel gives
\(|T_\rho k_0|<1\) everywhere, contradicting contact.
Suppose \(0<\epsilon<.05\). Write \(h=T_\rho h_0\), \(w=T_\rho|h_0|\)
on the remaining bits. We have \(|h|\le w<1\) and \(|T_\rho k_0|\le1-w\).
The average of \(\Psi(a+b)\) and \(\Psi(a-b)\) is convex and even in
each argument, hence nondecreasing in each absolute value. Therefore
\[
 \mathbb E_{x_i}\Psi(z)\le
 R(h,w):=\tfrac12\big[\Psi(h+\rho(1-w))+\Psi(h-\rho(1-w))\big]
 \le R(w,w)=:T(w).
\]

For \(0<\rho\le1/4\), expansion around \(h\) gives
\begin{align*}
 R(h,w)&\le\Psi(h)+\delta B(w),\\
 B(w)&=\tfrac12\big[\sqrt{1-w}+(1-w)^2(1+w)^{-3/2}\big]
 \le1-2w+3w^2 .
\end{align*}
Indeed \(\rho(1-w)<1-|h|\), all even derivatives \(\Psi^{(2j)}\) for
\(j\ge1\) are positive and increase with \(|h|\), and
\[
 (1-w)^{2j}\frac{\Psi^{(2j)}(w)}{\Psi^{(2j)}(0)}
 =\frac{\sqrt{1-w}}{2}
 \left[1+\left(\frac{1-w}{1+w}\right)^{2j-1/2}\right]\le B(w).
\]
The polynomial bound uses \(B(0)=1\), \(B'(0)=-2\) and
\(B''(w)\le(2+6+15/4)/2<6\) on \([0,1)\).

We also have \(V(x)\le1.3(x-m)^2\) for \(|m|\le.05\), \(|x|\le1\).
The quotient \(V(x)/(x-m)^2=\int_0^1(1-t)\Psi''((1-t)m+tx)\,dt\)
extends continuously and is jointly convex. Its values at the four
corners are below \(1.3\). For example the explicit expression for \(J\)
below bounds each by
\(.97^{-3}+[.97(.97+1.41)^2]^{-1}<1.3\).
The first-level estimate for \(h_0\) and Parseval give
\[
 \operatorname{Var}h\le r\epsilon(\sqrt{3\epsilon}+r),\qquad
 \mathbb E w^2\le\epsilon(\epsilon+r).
\]
Indeed, the degrees above one contribute at most
\(r^2\mathbb E h_0^2=r^2\epsilon\) to \(\operatorname{Var}h\), and
\(\operatorname{Var}w\le r\epsilon(1-\epsilon)\).
Since \(\mathbb E h=m\), \(\mathbb E w=\epsilon\) and
\(-2+3(\epsilon+r)<0\), we may use \(\delta\ge r/2\)
from \(\Psi''\ge1\) to conclude
\[
 \mathbb E\Psi(z)-\Psi(m)-\delta
 \le r\epsilon\big[1.3(\sqrt{3\epsilon}+r)
 -1+\tfrac32(\epsilon+r)\big]<0 .
\]
In the last step the bracket increases in both variables and is
less than \(-.24\) at \((\epsilon,r)=(1/20,1/16)\).
This contradicts contact.

For \(1/4\le\rho\le .64\), set \(A=(1+r)\Psi''(\rho)/2\) and
\(B=\Psi(1)-\delta+K\). Then \(T(0)=\delta\), \(T'(0)=-K\) and
\(T''(0)=2A\). The function \(T''\) is convex on \([0,1)\) since
\(\Psi^{(4)}>0\). Consequently
\[
 \frac{T(t)-T(0)-tT'(0)}{t^2}=\int_0^1(1-v)T''(vt)\,dv
\]
is convex, extending to \([0,1]\) with endpoint values \(A\) and \(B\).
Its chord yields \(T(t)\le\delta-Kt+At^2+(B-A)t^3\).
Bonami--Beckner hypercontractivity \eqref{ts:eq:both-hc} applied to \(|h_0|\) gives
\(\mathbb E w^j\le\epsilon^{j/(1+(j-1)r)}\) for \(j=2,3\).
As \(\epsilon<1/20\) we obtain
\[
 \mathbb E\Psi(z)-\delta\le
 \epsilon\left[-K+A\,20^{-(1-r)/(1+r)}
 +(B-A)_+\,20^{-2(1-r)/(1+2r)}\right]<0 ,
\]
where the last sign is verified below. Since \(\Psi(m)\ge0\), this again
contradicts contact.
\end{proof}

\paragraph{Verification of the scalar bounds.}
The script \texttt{contact/central\_check.py} uses integers and rational
numbers. For \eqref{ts:eq:central-scalar} symmetry permits \(0\le m\le.07\).
Divide off \((x-m)^2\) and extend continuously using
\begin{align*}
 J=\frac{V(x)}{(x-m)^2}
 &=\sum_{\sigma=\pm1}\frac{1}{\sqrt{1+\sigma m}
 (\sqrt{1+\sigma m}+\sqrt{1+\sigma x})^2},\\
 \frac{H(x)-H(m)}{x-m}&=\int_0^1\sqrt{\Psi''((1-t)m+tx)}\,dt .
\end{align*}
The integrand is convex in \(t\) since \(\sqrt{\Psi''(z)}\) is the
Euclidean norm of the two positive convex functions
\((1\pm z)^{-3/4}/\sqrt2\). Composite midpoint quadrature on
\(t_j=1-(1-j/32)^4\), \(0\le j\le32\), gives a lower bound, valid also
for the integrable endpoint singularities. On each rectangle in
\((x,m)\) the verifier takes the minimum absolute argument possible at
each midpoint, bounds both terms of \(J\) above separately, and bounds
\(|x-m|\) by its largest corner value. For the resulting bounds \(f_-\)
on the secant from below, \(J_+\) and \(d_+\) on \(J\) and \(|x-m|\) from above,
its test is
\[
 2400 f_- -720-3344 J_+>750(d_+J_+)^2.
\]
All fixed-point bounds round outward at scale \(100\cdot2^{60}\), using
integer square roots. Bisection of the longer side terminates with
\(16\,565\) rectangles and maximum depth \(21\).

The large-coefficient test partitions \([.25,.64]\) into \(390\) intervals
\([l,h]\) of length \(.001\). Monotonicity gives \(K\ge K(l)\) and
\(B\le\Psi(1)-\Psi(l)+K(h)\). The three factors \(1+\rho^2\),
\((1-\rho)^{-3/2}\) and \((1+\rho)^{-3/2}\) in the expression for \(A\)
are bounded separately. Both exponents \(\nu\) in the powers \(20^{-\nu}\)
decrease with \(\rho\). The script replaces each by its value at \(h\)
rounded down to a multiple of \(1/512\), then rounds the power up to a
multiple of \(10^{-6}\) by integer comparison after raising to power \(512\).
The resulting upper bound on the bracket is below \(-.018\) throughout.
The script also tests a variant of the endpoint comparison
with a relative correction. The proof uses only the two exact
endpoint values given above.

\subsubsection{Large bias and the rarer label}
\label{ts:sec:extreme}

\begin{lemma}\label{ts:lem:extreme}
Suppose \(f\) is Boolean and \(|2\mathbb E f-1|\ge.90\).
For \(0<\rho\le\sqrt{8/9}\),
\[
 \mathcal S(\mathbb E f)-\mathbb E \mathcal S(T_\rho f)
 <\sqrt2-\sqrt{1+\sqrt{1-\rho^2}} .
\]
\end{lemma}
\begin{proof}
Complement \(f\) if necessary so that \(a=\mathbb E f\le1/20\).
Put \(\bar a=1-a\) and \(Z=T_\rho f\). If \(a=0\), the indicator is constant and the entropy drop is zero.
For \(a>0\) set \(r=\rho^2\) and \(t=r/(4-2r)\in(0,2/5]\).
The reverse inequality in \eqref{ts:eq:both-hc} with input exponent
\(1-r/2\) and output exponent \(1/2\) gives
\(\mathbb E\sqrt Z\ge a^{1/(2-r)}=a^{1/2+t}\).
The function \(x\mapsto\sqrt x(1-x^t)\) increases on \((0,1/20]\)
since \(x^{-t}\ge1+t\log(1/x)>1+2t\). Hence
\[
 \sqrt a-\mathbb E\sqrt Z
 \le\frac{1-20^{-t}}{\sqrt{20}}
 <.224\,(3t-9t^2/2+9t^3/2).
\]
Here \(2<\log20<3\), and the degree-three Taylor polynomial of \(e^{-3t}\)
is a lower bound for \(t\ge0\).

Write \(W_1(f)=\sum_j\widehat f(\{j\})^2\) in the indicator normalization.
To bound this quantity, take a uniform \(X\) on the cube and let
\(v=\mathbb E[X\mid f(X)=1]\). Conditional Jensen's inequality gives
\[
 a\exp(\|v\|_2^2)\le\mathbb E\exp\langle v,X\rangle
 =\prod_j\cosh v_j\le\exp(\|v\|_2^2/2).
\]
Thus \(W_1(f)=a^2\|v\|_2^2\le2a^2\log(1/a)\le.015\) by monotonicity
on \((0,1/20]\). By Parseval and \(a\bar a\le.0475\) we have
\[
 \operatorname{Var} Z\le r\big((1-r)W_1(f)+r a\bar a\big)\le r(.015+.0325r).
\]
Using \(\mathbb E Z=a\), \({\bar a}^{3/2}>.92\) and \(r=4t/(1+2t)\), we obtain
\begin{align*}
 \sqrt{\bar a}-\mathbb E\sqrt{1-Z}
 &=\frac1{2\sqrt{\bar a}}\mathbb E\frac{(Z-a)^2}{(\sqrt{\bar a}+\sqrt{1-Z})^2}\\
 &\le\frac{\operatorname{Var}Z}{2{\bar a}^{3/2}}
 \le t\,\frac{.03+.32t}{.92(1+2t)^2}.
\end{align*}
The sum of the two bounds divided by \(t\) is smaller than \(.707/(1+t)\).
Indeed, multiplying the difference by \(92000(1+t)(1+2t)^2\) gives
\[
 220+8792t+104528t^2+30912t^3-370944t^4(1+t)>0
\]
since \(370944t^2(1+t)<104528\) for \(0\le t\le2/5\).
Finally \(R=\sqrt{1-r}=\sqrt{1-4t^2}/(1+2t)\le1/(1+2t)\), so
\[
 \sqrt2-\sqrt{1+R}\ge\frac{1-R}{2\sqrt2}
 =\frac{r}{2\sqrt2(1+R)}\ge\frac{t}{\sqrt2(1+t)}
 > \frac{.707t}{1+t}.
\]
This proves the claim.
\end{proof}

\subsection{Joining the correlation ranges and determining equality}\label{ts:assembly}

The sign convention here is the reverse of that in
Corollary~\ref{contact:transfer}. If \(L\) is differentiable on
\((0,t_0]\), \(L(t_0)<0\) and \(L'(t)>0\) at every zero in \((0,t_0)\),
then \(L<0\) throughout. Indeed, if \(L(t_1)\ge0\) at some \(t_1<t_0\),
the largest zero in \([t_1,t_0]\) has a nonpositive right derivative.

\begin{proof}[Proof of Theorem~\ref{ts:theorem}]
Work first on \(0<\rho<1\). A constant has \(D_f=0\) and a dictator has \(D_f=\Delta_\rho\) by direct evaluation. Fix any other
function, take the orientation in \eqref{ts:eq:target}, and put
\(\rho_0=16/25\). For \(\rho\ge\rho_0\) the strict assertion follows from
Proposition~\ref{ts:prop:profiles} and \cite[Theorem 3.10]{jmw}.

For \(0<\rho\le\rho_0\) return to the normalization
\(d=D_f/\sqrt2\), \(\delta=\Delta_\rho/\sqrt2\).
These functions are differentiable at positive correlations below one.
In particular \eqref{ts:eq:profile-anchor} gives
\[
 d(\rho_0)<\delta(\rho_0)(1-P(m)),\qquad
 P(m)=.04m^2+.10m^8+.30m^{16}.
\]
We use this inequality separately for each fixed \(f\).

\paragraph{Small bias, \(0\le m\le.07\).}
Use \(L=d-\delta\). If \(L(\rho)=0\) and \(L'(\rho)\le0\) then,
after multiplying the two conditions by \(4\) and \(4\rho\), respectively,
the hypotheses of Lemma~\ref{ts:lem:central-exclusion} hold by
Lemma~\ref{ts:lem:energy}. The conclusion contradicts the choice of \(f\).
Since \(L(\rho_0)<0\), the last-zero argument gives \(L<0\).

\paragraph{Intermediate bias, \(.07\le m\le.90\).}
Now take \(L=d-H_m\) from Lemma~\ref{ts:lem:middle-contact}.
Here \(H_m(\rho_0)=\delta(\rho_0)(1-P(m))\) exactly, so
\(L(\rho_0)<0\). That lemma gives \(L'(\rho)>0\) at each zero.
Consequently \(d<H_m\le\delta\) on the whole interval.

\paragraph{Large bias, \(.90\le m\le1\).}
Lemma~\ref{ts:lem:extreme} gives strict inequality directly.

This covers every absolute bias, with overlaps at the two cuts.
Negative correlations follow by reflection. At \(\rho=0\) the posterior
is constant. At \(|\rho|=1\) it is Boolean, so \(D_f=\mathcal S(\mu)-1\),
which reaches \(\sqrt2-1\) exactly at \(\mu=1/2\).
\end{proof}

\paragraph{Quantitative scope.}
For \(.07\le m\le.90\) and \(0<|\rho|\le.64\) the proof retains
\(D_f\le(1-\theta(m,|\rho|))\Delta_\rho\). Appendix~\ref{ts:profiles} also
retains the correction \(.001m^2\) on its full interval. This argument
does not identify the optimal uniform coefficient of \(m^2\).

\subsection{Finite verification for Theorem~\ref{ts:theorem}}\label{ts:checks}
The polynomial
and trigonometric data are supplied as integers. Section~\ref{reproduction}
gives the replay commands. The five primary checks cover the following
domains.
\begin{center}
\small
\begin{tabular}{@{}ll@{}}
\toprule
Verifier & Domain or count checked\\
\midrule
\texttt{profiles/verify.py} & 13 intervals of \(c\), with no gaps\\
\texttt{profiles/verify\_anchor.py} & Additional profile at \(\rho=16/25\)\\
\texttt{contact/w1\_check.py} & 15 majorants, 5,120 intervals each and the tails\\
\texttt{contact/verify\_contact.py} & 105 bias intervals, 20,231 pointwise rectangles\\
\texttt{contact/central\_check.py} & 16,565 rectangles and 390 intervals of \(\rho\)\\
\bottomrule
\end{tabular}
\end{center}
The floating-point displays in diagnostic messages have no role in
acceptance. Every interval is closed. The local subdivision tests
require both children to pass and terminate with an error if the
allowed depth is exhausted. Zero-width boundary cases, including the
diagonal in the divided differences, use continuous extensions.

\subsubsection{Profile verification by band}
The table gives the number of terminal regions for the induction
step \eqref{ts:eq:profile-close} and for the finite base. The last row is
an additional computation inside the thirteenth band, with four bits
at the base. The \(c\) endpoints are scaled by \(10^6\). Counts are
reported for reproducibility. The acceptance conditions are the
inequalities in Appendix~\ref{ts:profiles}.
\begin{center}
\small
\begin{tabular}{@{}rrrrrr@{}}
\toprule
Cell & Left & Right & Degree of \(B\) & Induction step & Base\\
\midrule
2 & 155000 & 200000 & 14 & 16 & 1844\\
3 & 200000 & 230000 & 14 & 13 & 390\\
3 & 230000 & 260000 & 14 & 13 & 192\\
4 & 260000 & 284000 & 16 & 19 & 87\\
4 & 284000 & 295000 & 16 & 18 & 32\\
4 & 295000 & 305000 & 16 & 22 & 16\\
5 & 305000 & 314000 & 20 & 20 & 16\\
5 & 314000 & 320000 & 20 & 26 & 8\\
5 & 320000 & 324000 & 20 & 29 & 5\\
5 & 324000 & 326000 & 20 & 30 & 2\\
5 & 326000 & 328000 & 20 & 36 & 2\\
5 & 328000 & 329000 & 20 & 38 & 1\\
5 & 329000 & 330000 & 20 & 45 & 1\\
\midrule
5 & 329802 & 329803 & 24 & 150 & 1\\
\bottomrule
\end{tabular}
\end{center}
\subsubsection{Additional checks}
The option \verb|--cross| tests the same witnesses by alternative computations.
\begin{itemize}
\item The second profile implementation recovers Bernstein coefficients
by interpolation at rational nodes. For \(d=\deg B\), the difference
between the two sides of \eqref{ts:eq:profile-close} has total
degree at most \(2d-2\). Affine parametrization of \(m\) on each
piece and substitution of \(x=C_r(m)t\) give degree at most
\(2d-2\) in each variable, so \(2d-1\) nodes per axis suffice. Its
base cases use an enumeration by truth tables and Walsh transforms.
It also checks the stronger comparison at the anchor.
\item A second implementation of \eqref{ts:eq:middle-point} uses
\(285\,631\) rectangles. It integrates \(F'\) directly by lower midpoint
sums on a mesh refined towards \(1\). For \(m\in[\ell,h]\) and \(x\in[a,b]\) with \(b\le0\),
one may use the lower bound
\[
 Q(m,x)\ge\tfrac12+
 \frac{\int_0^\ell(F'(y)-1/2)\,dy}{\ell-a}
 +\frac{\int_0^{-b}(F'(y)-1/2)\,dy}{h-b}.
\]
Indeed, for the positive and negative contributions respectively,
the absolute value of \((1-t)m+tx\) is bounded below by
\(((1-t)\ell+ta)_+\) and \((-(1-t)h-tb)_+\) on disjoint regions
of \([0,1]\). When \(a\ge0\), the minimum secant occurs at \((\ell,a)\).
\item A rational evaluation of \eqref{ts:eq:middle-energy} uses its
degree bound \(19\). The largest possible degree comes from
\(U(1-u)(1-\theta_h)^2\), since \(\deg_u\theta_h\le8\).
Twenty values determine the polynomial on
\([.9403124,1]\). Exact Newton interpolation followed by conversion to
Bernstein form gives coefficients greater than \(0.0004173369\)
on every strip. A separate
comparison tests the integer scaling of all 105 original polynomials.
\item A separate check of the \(390\) hypercontractivity intervals in
Appendix~\ref{ts:small} uses \(A(\ell)\le A(\rho)\le A(h)\)
since \(\Psi''\) is increasing for \(\rho\ge0\). It bounds \(20^{-\nu}\) by
\(1/\sum_{j=0}^{31}(2.9957\nu)^j/j!\) for \(\nu\ge0\).
To check \(e^{2.9957}<20\), the tail beginning at degree \(30\) is
bounded by its first term divided by \(1-2.9957/31\).
\item For \eqref{ts:eq:wl-majorant} a second check uses a \(1/1024\) mesh.
With \(D=10^{18}\) it rounds \(\cos(T_j/1024)\) to \(a\in[-1,1]\)
with error at most \(2/D\) and iterates the Chebyshev recurrence
\(R_{i+1}=2aR_i-R_{i-1}\) starting at \(1,a\), rounding down after
each step to a multiple of \(1/D\). The error at node \(i\) is at most
\(3i^2/D\). Indeed \(|T_i'|\le i^2\) for the Chebyshev polynomial of
the first kind on \([-1,1]\). A rounding error at step \(k\ge2\)
is amplified by the second-kind polynomial \(U_{i-k}(a)\), whose
absolute value is at most \(i-k+1\). Both bounds follow from
\(|\sin(jt)|\le j|\sin t|\). The expectation check uses the degree-\(18\)
Taylor upper bound for \(e^{-T_j^2/16}\) raised to the eighth power.
\end{itemize}
The optional C++20 interval verifier checks \eqref{ts:eq:profile-pair}
on the four required cells, using \(172\,816\) terminal boxes.
The divided-difference formulas, coordinate changes and instructions
are in \texttt{checks/pair.md}. The proof uses
\cite[Lemma~4.15(2)]{jmw} for this input. The separate result
for \(9/10\le\rho\le1\) is invoked in Appendix~\ref{ts:assembly}.

\section{From Tsallis entropy to the Hellinger inequality}\label{app:hellinger}

\begin{proof}[Proof of Corollary~\ref{cor:hellinger}]
Fix \(f\) and \(\rho\). Put \(d=(1-|\rho|)/2\),
\(a=\mathcal S(\mu)\), \(s=\mathbb E\mathcal S(Z)\) and
\(\delta=\Delta_\rho=\sqrt2-\mathcal S(d)\).
Reflection of the output preserves the law of the posterior, so
Theorem~\ref{ts:theorem} with crossover probability \(d\) gives
\[
 a-s\le\delta.
\]
Since \(1\le a\le\sqrt2\) and \(0\le\delta\le\sqrt2-1\),
we have \(s\ge a-\delta\ge 2-\sqrt2>0\).

The identity \(\mathcal S(t)^2=1+h_{\mathrm H}(t)\) gives
\[
 h_{\mathrm H}(\mu)-\mathbb E h_{\mathrm H}(Z)
 =a^2-s^2-\operatorname{Var}\!\bigl(\mathcal S(Z)\bigr).
\]
The variance is the gap in Jensen's inequality for the square.
Equivalently, it is \(\tfrac14\operatorname{Var}(b(Z))\).
Also, \(h_{\mathrm H}(d)=\sqrt{1-\rho^2}\), whence
\[
 1-\sqrt{1-\rho^2}=2-\mathcal S(d)^2
 =2\sqrt2\,\delta-\delta^2.
\]
Subtracting the preceding identities and completing the square yields
\[
 \begin{aligned}
 &1-\sqrt{1-\rho^2}
   -\bigl[h_{\mathrm H}(\mu)-\mathbb E h_{\mathrm H}(Z)\bigr]\\
 &\quad=2\delta(\sqrt2-a)
        +\operatorname{Var}\!\bigl(\mathcal S(Z)\bigr)
        +(s-a+\delta)(s+a-\delta).
 \end{aligned}
\]
The last product is nonnegative, and its second factor is positive.
This proves \eqref{eq:hellinger-deficit} and hence
\eqref{eq:hellinger}. No conditioning on a null event is needed
when \(\mu=0\) or \(1\).

Equality in \eqref{eq:hellinger-deficit} is equivalent to
\(a-s=\delta\), precisely the equality condition in
\eqref{ts:information} at crossover probability \(d\).
For \(0<|\rho|<1\), Theorem~\ref{ts:theorem} therefore forces a
dictator, for which \(\mu=1/2\) and \(\mathcal S(Z)=\mathcal S(d)\)
almost surely. At \(\rho=0\), \(Z=\mu\) almost surely.
At \(|\rho|=1\), \(Z\) is Boolean, so \(h_{\mathrm H}(Z)=0\)
and \(\mathcal S(Z)=1\). These observations give the stated equality
cases in both bounds.
\end{proof}

To recover the signed formulation of~\cite[Conjecture~2]{ABCN},
put \(g=2f-1\) and \(m=\mathbb E g\). Since
\(T_\rho g=2T_\rho f-1\), inequality~\eqref{eq:hellinger} becomes
\[
 \sqrt{1-m^2}-\mathbb E\sqrt{1-(T_\rho g)^2}
 \le 1-\sqrt{1-\rho^2}.
\]

\pdfbookmark[1]{References}{bibliography}
\bibliographystyle{plain}
\begingroup
\raggedright
\bibliography{HalfStab}
\endgroup

\end{document}